\documentclass[11pt]{article}
\usepackage[commenters={SL,RR,DJM}]{shortex} 
\hypersetup{hypertexnames=false}
\usepackage{authblk}
\usepackage[round]{natbib}
\usepackage[margin=2.5cm]{geometry}
\usepackage{amsthm}
\usepackage{algorithm}
\usepackage{algpseudocode}
\usepackage{placeins}
\usepackage[normalem]{ulem}

\let\argmin\relax\DeclareMathOperator*{\argmin}{argmin}

\renewcommand{\top}{\mathsf{T}}
\renewcommand{\d}{\mathsf{d}}
\renewcommand{\th}{\textsuperscript{th}}
\renewcommand{\hat}{\widehat}
\usepackage{nicefrac}
\graphicspath{{fig/}}

\title{Fast Total Variation Denoising for Point Process Intensity Estimation}
\author[a]{Xuan Li}
\author[b]{Reza Ramezan}
\author[a]{Daniel J.\ McDonald}

\affil[a]{Department of Statistics, The University of British Columbia}
\affil[b]{Department of Statistics and Actuarial Science, University of Waterloo}
\date{}

\begin{document}

\maketitle

\begin{abstract}
We propose a total-variation regularized estimator for point-process intensities
that avoids the typical time-binning. For the zeroth-order case,
we obtain a weighted one-dimensional TV denoising
formulation, enabling efficient computation with
existing algorithms. The method performs well across a
range of simulated intensity functions, particularly those with both abrupt changes and smooth sections.
For the general $k$\th-order case, we establish convergence guarantees under the normalized Kullback--Leibler divergence and derive a
minimax lower bound of order $n^{-(2k+2)/(2k+3)}$ over higher-order
bounded-variation classes, matching the polynomial exponent of the upper bound.
Comparisons with standard procedures illustrate favorable empirical and
computational performance, while additional experiments examine limitations
under highly oscillatory signals and non-Poisson model misspecification. We also
apply the method to repeated neural spike-train data, considering both
trial-wise averaging and pooled estimation, and illustrate the first-order
extension.

\end{abstract}

\section{Introduction}

Many scientific studies record data as the times at which discrete events occur
in continuous time, for which point processes are the natural statistical
framework. A central quantity of interest in point processes, and estimated from
observed event times, is the conditional intensity function, $\lambda(t \mid \mathcal
H_t)$, which characterizes the instantaneous rate at which events occur, given
the observed history $\mathcal H_t$ \citep{Daley2003, Kass2014}. In point
processes, the intensity is latent, and all information about it is carried by
the number and locations of the events. Inference therefore rests on when events
occur rather than on measured values. Inhomogeneous Poisson processes are among
the most widely used point-process models, in which the conditional intensity is
only a deterministic function of time, i.e. $\lambda(t \mid \mathcal
H_t)=\lambda(t)$, allowing the event rate to vary over the observation period
while maintaining independence of increments over disjoint intervals.


Neural spike trains are commonly modelled within point process frameworks, which
provide a motivating application for this manuscript \citep{Segundo2010,
Ramezan2016, Chen2023}. Neurons communicate through time-localized
electrochemical waves, which are referred to as spikes. A neuron's activity is
observed as a sequence of consecutive spikes, i.e.\ discrete events in time,
known as a spike train \citep{Dayan2001}. Among other point processes, the
inhomogeneous Poisson process has been employed to model neural spike trains
\citep{Sanger2002, Ramezan2013, Kass2014}. In this setting, $\lambda(t)$ is the
instantaneous firing rate of the neuron, which may vary gradually or abruptly in
response to a stimulus or a change in internal state. Accurate estimation of
$\lambda(t)$ is central to characterizing neural response properties; therefore,
an estimator should accommodate both gradual variation and abrupt transitions,
and preferably avoid imposing a restrictive functional form.

Some of the common existing parametric and nonparametric methods to estimate the
intensity function are histogram-based approaches \citep{KoyamaShinomoto2004,
BaraudBirge2009}, GLMs \citep{Paninski2004b, Truccolo2005}, kernel smoothing
\citep{DiggleMarron1988, Helmers2005}, splines \citep{DiMatteo2001, Morgan2024},
penalized likelihood, and multiscale methods \citep{Kolaczyk2004}. Each class
uses a different form of regularization and involves different characteristic
limitations \citep{Cunningham2009}. For example, while histogram-based methods
are easy to implement, they suffer from time discretization. As a remedy,
multiscale penalized methods improve adaptivity by combining information across
resolutions, but they still operate on discretized counts (the number of events
within a fixed bin), and more flexible versions require computationally
intensive optimization \citep{WillettNowak2007, Ramezan2013}.  Kernel smoothing
methods are generally designed to recover smooth intensity functions, and with a
global bandwidth or smoothing level, they tend to blur sharp transitions. In
short, these methods have been successful in many applications, but each strikes
a different balance between statistical accuracy, adaptivity, and computational
efficiency. In particular, they typically give up at least one of four desirable
properties: direct estimation from the event times without binning, adaptive
recovery of abrupt changes, computational scalability, and statistical
guarantees.
A satisfactory estimator should therefore avoid time discretization, adapt to abrupt structural changes, have well-understood statistical properties, and remain computationally feasible when the number of events or the number of replicated realizations is large.

Total variation (TV) regularization can provide all of these desirable
properties. Penalizing the total variation of a function favours
piecewise-constant estimates, as with the histogram or multiscale methods above.
Higher-order extensions, known as trend filtering for the Gaussian sequence
model, allow for piecewise-polynomial estimates by penalizing variation in
derivatives \citep{Tibshirani2014}. In contrast to alternatives, however, the
number and locations of knots are determined adaptively from the data rather
than fixed. TV regularization underlies classical methods in signal and image
processing \citep{Rudin1992}, the fused lasso \citep{Tibshirani2005} and
taut-string methods \citep{davies2001local}. For the zeroth-order case,
TV-penalized estimators in nonparametric regression with Gaussian errors are
locally adaptive and attain the minimax rate of $n^{-2/3}$ over classes of
functions of bounded variation \citep{Mammen1997, Tibshirani2014,
Guntuboyina2020}. These properties, however, do not carry over directly to point
processes. For example, the Poisson log-likelihood is not quadratic and includes
the integral of the intensity over the whole observation interval, with the
intensity defined in continuous time rather than only at event times. As a
result, the continuous-time problem does not obviously reduce to standard TV
denoising. While a potential solution could be binning the data, applying TV
regularization after binning would bring back time discretization and the
resolution choice which the method is meant to avoid, while applying generic
convex solvers to a fine discretization of time sacrifices the computational
advantages of the one-dimensional problem. 

Related work on fused density estimation shows that TV-penalized likelihood
problems can admit finite-dimensional solutions with knots restricted to the
observed locations \citep{BassettSharpnack2019}. 
This work provides an important
conceptual precedent, but the density-estimation formulation is distinct from
continuous-time point-process intensity estimation, and
our computational reduction follows a different technique
and permits direct use of existing weighted one-dimensional
TV denoising algorithms. Our theoretical analysis also
extends to the general $k$\th-order case.

Point processes have lacked an
estimator that applies TV regularization to a continuous-time likelihood (e.g.,
Poisson process), uses exact event times, runs as efficiently as Gaussian TV
denoising, and provides convergence guarantees for intensity estimation. 
This paper develops such an estimator for the intensity function of
inhomogeneous Poisson processes.  To our knowledge, this is the first time TV
regularization is applied directly to a continuous-time point-process likelihood
using exact event times, while retaining the computational efficiency of
Gaussian TV denoising and providing theoretical guarantees for convergence. Our
central result connects the continuous-time TV-penalized Poisson process
likelihood with a weighted one-dimensional TV denoising problem. This connection
reduces the infinite-dimensional optimization problem to a finite-dimensional
one, which existing algorithms solve exactly in linear time \citep{Johnson2013,
Condat2013}. The resulting TV (or zeroth-order trend filter) estimator is
piecewise constant, with the number and locations of its jumps determined
adaptively. Furthermore, since the estimator is based on the observed event
times and does not require time discretization (binning), it preserves
potentially abrupt changes in the intensity of event occurrences. 

Beyond the zeroth-order estimator, we develop a theoretical framework for
general $k$\th-order trend filtering, penalizing the total variation of the
$k$\th\ derivative of the log-intensity for any fixed integer $k\ge0$. We
establish convergence guarantees under the normalized Kullback--Leibler loss and
derive a matching lower bound on the possible estimation accuracy over this
class. 

We also formulate and demonstrate the first-order extension, which yields
piecewise-linear estimates, in \cref{sec:discussion}. Our main implementation
and empirical comparisons focus on the zeroth-order case, for which the weighted
TV reformulation permits fast computation using existing one-dimensional
algorithms.

\begin{figure}[H]
    \centering
    \includegraphics[width=0.85\textwidth]{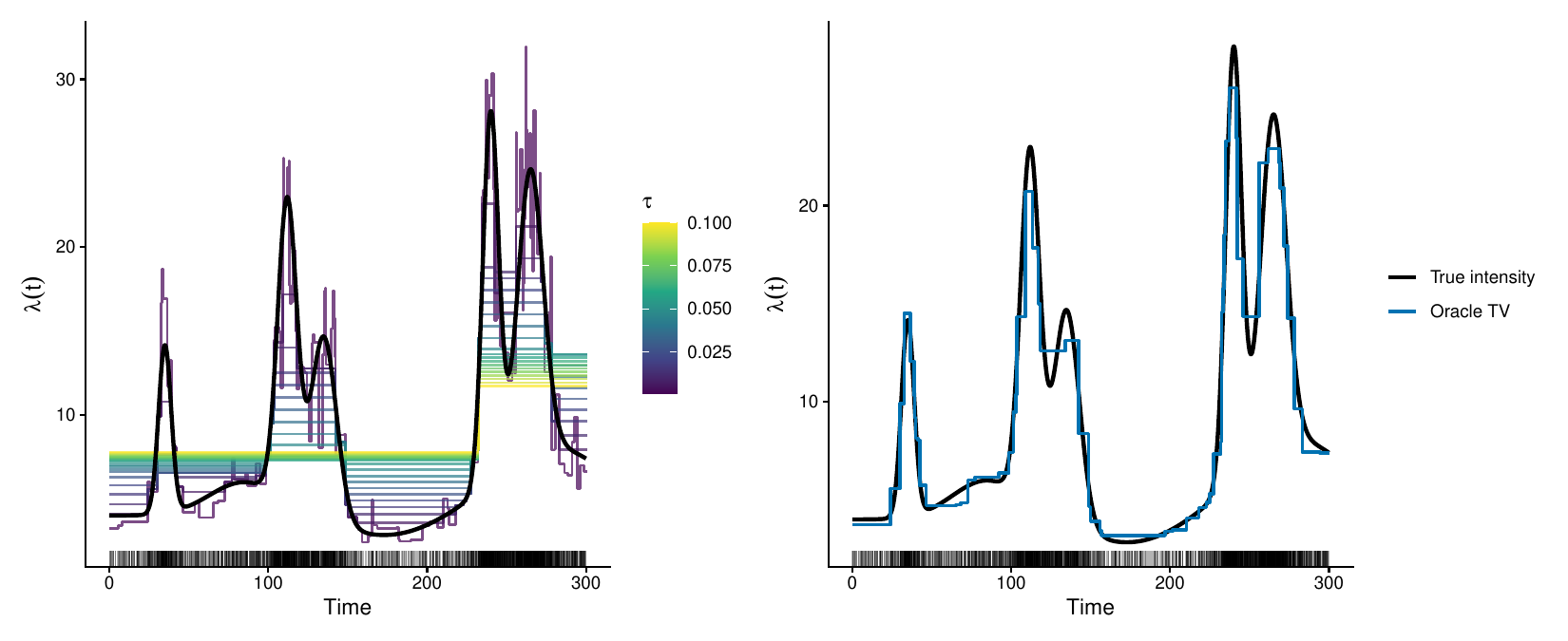}
    \caption{The TV fit based on synthetic data from an inhomogeneous Poisson process where the rug marks indicate the observed event times. While the panel on the left shows the fit for different penalty values, the oracle TV fit on the right panel is calculated with the tuning parameter set to minimize the log-transformed mean squared error between the estimated and true intensities, evaluated on the simulation grid.}
    \label{fig:teaser_fits}
\end{figure}

\Cref{fig:teaser_fits} shows simulated data from a Poisson process with a
nonlinear intensity function $\lambda(t)$. The left panel shows estimates of
$\lambda(t)$ over a range of values of the regularization parameter $\tau$,
which controls smoothness. The right panel shows the oracle estimate, in which
$\tau$ is chosen to minimize the estimation error relative to the true
intensity. 

The remainder of the manuscript is organized as follows.
\Cref{sec:methodology} introduces the TV-regularized estimator
for the inhomogeneous Poisson process, establishes the
computational equivalence between the zeroth-order
TV-penalized Poisson likelihood and weighted one-dimensional
TV denoising, develops convergence guarantees for general
$k$\th-order trend filtering, and presents cross-validation
procedures for tuning-parameter selection.
\Cref{sec:experiments} evaluates the estimation accuracy,
computational efficiency, and robustness to model
misspecification of the zeroth-order estimator through
simulation studies.
\Cref{sec:neuron-application} applies the zeroth-order
estimator to real neural spike-train data.
\Cref{sec:discussion} discusses the results, illustrates
the first-order extension, and outlines directions for
future work.

\section{Methodology and theoretical guarantees}
\label{sec:methodology}

Let the observed event times be realizations of a point process, i.e. a
probabilistic framework for describing the occurrence of discrete events $\{t_1,
t_2, \ldots, t_n\}$ over continuous time \citep{Snyder1991,Daley2003,
Daley2008}.  
Unlike a conventional time series, which records signal magnitudes at fixed time
points, a point process focuses solely on the timing of individual events.  
The behaviour of such a process is fully characterized by its conditional
intensity function, 
\[
\lambda(t \mid \mathcal{H}_t) =
\lim_{\Delta t \downarrow 0}
\frac{P\{\text{event in } (t,t+\Delta t]
\mid \mathcal{H}_t\}}{\Delta t},
\]
where $\mathcal{H}_t$ denotes the event history up to
and including time $t$. The Poisson process is a popular model that provides a
simple yet powerful framework for describing such event data.  Due to its
independent increments assumption, the conditional intensity function of an
inhomogeneous Poisson process depends only on the clock time $t$ but not the
history of the process, i.e. $\lambda(t \mid \mathcal{H}_t) = \lambda(t)$. 
The negative log-likelihood function of a Poisson process based on observed event times $\{t_1, \ldots, t_n\}$ during the observation window $[A,B]$ is 
\begin{equation}
\mathcal{L}(\lambda)
= \int_A^B \lambda(t)\,\d t
  - \sum_{i=1}^{n}\log\lambda(t_i).
\label{eq:negloglikelihoodPP}
\end{equation}

\subsection{TV-regularized Poisson intensity estimator}
Considering the Poisson process negative log-likelihood in
\cref{eq:negloglikelihoodPP}, total variation regularization penalizes the total
amount of change in the log-intensity function. Writing $g(t)=\log \lambda(t)$
for the log-intensity where $\lambda(t)>0,\ \forall t$, we estimate $g(t)$ by
solving the convex optimization problem
\begin{equation}
\underset{g}{\operatorname{minimize}}
\quad
\left\{
\int_A^B e^{g(t)}\,\d t
-
\sum_{i=1}^n g(t_i)
+
\tau \operatorname{TV}(g)
\right\},
\label{eq:tv_continuous}
\end{equation}
 where $\operatorname{TV}(g) =  \sup_{\mathcal
 P}\sum_{k=1}^{m}\left|g(s_k)-g(s_{k-1})\right|$ is the total variation of the
 function $g$, the supremum is taken over all finite partitions $\mathcal
 P=\{A=s_0<\cdots<s_m=B\}$ of $[A,B]$. The first two terms in
 \cref{eq:tv_continuous} are the negative Poisson process log-likelihood, while
 the final term is the total variation penalty. The regularization parameter
 $\tau$ balances data fidelity against smoothness, with larger values of $\tau$
 leading to smoother estimates. We will show that the structure of the objective
 function in \cref{eq:tv_continuous} implies that the minimizer is
 piecewise constant with potential discontinuities occurring only at the
 observed event times. 


\begin{theorem}
\label{thm:piecewise_constant}
Let $t_1,\ldots,t_n$ denote the observed event times on
$[A,B]$, and write $t_0=A$ and $t_{n+1}=B$.
These event times partition $[A,B]$ into $n+1$ consecutive
intervals. If $\hat g_\tau(t)$ is a minimizer of \cref{eq:tv_continuous}, then
$\hat g_\tau(t)$ is piecewise constant on $[A,B]$, with
all of its change points (knots) occurring on the set $\{t_1,\ldots,t_n\}$.
In particular, $\hat g_\tau(t)$ is constant between
consecutive event times. Denoting the value of $\hat g_\tau$
on the $i^{\text{th}}$ interval by $\hat z_i$, the total
variation of $\hat g_\tau$ is given by
\[
    \operatorname{TV}(\hat g_\tau)
    =
    \sum_{i=1}^{n}|\hat z_{i+1}-\hat z_i|.
\]
\end{theorem}
\noindent
The proof of \cref{thm:piecewise_constant} is provided in \cref{proof:piecewise_constant}. \cref{thm:piecewise_constant} allows the continuous
optimization problem to be reformulated on a discrete grid defined by the event
times. Consequently, estimating $g(t)$ reduces to estimating a
finite-dimensional vector of constant segment values. A closely related
representer result was established by \citet{BassettSharpnack2019} for fused density estimation. Both results reduce
the infinite-dimensional problem to a piecewise-constant representation with knots restricted to observed locations. We note that our proof is different from that of \citet{BassettSharpnack2019}, who describe their proof as analogous to
that of \citet{Mammen1997} for locally adaptive regression splines.


Before proceeding, we establish some notation that will be used throughout the paper.
For a fixed observation window $[A,B]$, the observed event times are denoted by
$
A<t_1<\cdots<t_n<B
$, where $n$ is the total number of events. The
underlying intensity function is denoted by $\lambda_0(t)$, with log-intensity
$g_0(t)=\log\lambda_0(t)$.  
For a function $g$, we write $g^{(k)}$ for its
$k$\th\ weak derivative, with $g^{(0)}=g$.
The notation $\operatorname{TV}(g^{(k)})$ denotes
the total variation of this derivative on $[A,B]$;
for $k=0$, it reduces to $\operatorname{TV}(g)$.
The expected total number of events on $[A,B]$ is given by
\[
\Lambda_0
=
\int_A^B \lambda_0(t)\,\d t.
\]
For repeated-trial data, as is common with spike-trains, let $J$ denote the number of trials and
$N_j=\{t_{j1},\ldots,t_{jn_j}\}$,
$j=1,\ldots,J,$
denote the set of event times in trial $j$, where $n_j$ is the number of observed
events in that trial. 
%
The $\ell_p$-norm of a vector $\mathbf{x}$ is written $\|\mathbf{x}\|_p$, and the $\lambda_0$-weighted $L^2$ norm of the function $g$ is defined as 
\[
\|g\|_{L^2(\lambda_0)}^2
=
\int_A^B g(t)^2\lambda_0(t)\,\d t.
\]
For positive sequences $a_n$ and $b_n$, we write
$a_n\lesssim b_n$, or equivalently $b_n\gtrsim a_n$, if there exists a constant $C>0$, independent of $n$,
such that for $n$ large enough $a_n\le Cb_n$. We write $a_n\asymp b_n$ when both
$a_n\lesssim b_n$ and $a_n\gtrsim b_n$ hold.
The notation $a_n=O(b_n)$ has its usual meaning that $a_n\lesssim b_n$.


Because \cref{thm:piecewise_constant} represents the
log-intensity with a finite vector of segment values, the optimization in \cref{eq:tv_continuous} can be formulated as a discrete problem.
Furthermore, we will show that the resulting
discrete problem is equivalent to a standard, weighted,
one-dimensional total-variation denoising problem, which can be solved in linear
time using existing algorithms
\citep{Johnson2013,Condat2013}. 

\subsection{Reformulation of the objective}
Considering that any solution $\hat g(t)$ of \cref{eq:tv_continuous} is piecewise constant, it can be represented with a finite vector of
log-intensity values $z_1,z_2,\ldots,z_{n+1}$. 
 Define $s_i = t_i - t_{i-1}$, $i=1,\ldots,n+1$ to be the $i$\th\ segment length, i.e. observed interarrival time, where $t_0 = A$ and $t_{n+1} = B$. \cref{thm:piecewise_constant} implies that
\begin{equation}
\label{eq:tv_discrete}
    \argmin_g\ \lt\{\int_A^B e^{g(t)}\,\d t - \sum_{i=1}^n g(t_i) + \tau \TV(g)\rt\}
 = \argmin_{\mathbf{z}}\ \lt\{\sum_{i=1}^{n+1}s_i e^{z_i} - \sum_{i=1}^n z_i + \tau \sum_{i=1}^{n}|z_{i+1}-z_i|\rt\}.
\end{equation}
While this reduces the problem to a finite-dimensional convex optimization, the
exponential term makes this objective nonlinear. However,
as \cref{thm:tv_reformulation} shows, through a sequence of transformations,
the nonlinear objective can be expressed in the form of a one-dimensional
weighted TV denoising objective.

\begin{theorem}
\label{thm:tv_reformulation}
Let $(y_1, \dots, y_{n+1}) = (1/s_1,\dots,1/s_n, 0)$ and $w_i = s_i/2$ for $i\in \{1,\dots,n+1\}$.
Define
\begin{equation}
\label{eq:weighted-tv}
\hat{\boldsymbol\theta}
=
\argmin_{\boldsymbol\theta\in\reals^{n+1}}
\left\{
\sum_{i=1}^{n+1}
w_i(\theta_i-y_i)^2
+
\tau\sum_{i=1}^{n}
|\theta_{i+1}-\theta_i|
\right\}.
\end{equation}
Then, the solution to the optimization problem in
\cref{eq:tv_continuous} is given by
$\hat g(t)=\log\hat\lambda(t)$, where we adopt
a left-continuous convention for evaluating
the estimated intensity at any time $t\in[A,B]$.
Specifically,
\[
\hat{\lambda}(t)=\hat{\theta}_i,
\qquad t\in(t_{i-1},t_i],
\quad i=1,\ldots,n+1,
\]
with $\hat{\lambda}(A)=\hat{\theta}_1$.
\end{theorem}
\noindent
\cref{thm:tv_reformulation} follows directly from
\cref{prop:equivalence,prop:tv_standard} in \cref{proof:tv_standard}.
The significance of \cref{thm:tv_reformulation}
is that the original continuous optimization problem in
\cref{eq:tv_continuous} can be solved using any standard
weighted one-dimensional TV dynamic programming algorithm
\citep[e.g.,][]{davies2001local,dumbgen2009extensions,Condat2013,Johnson2013}
on the transformed data $(\mathbf{y},\mathbf{w})$.

\subsection{Theoretical guarantees}
While the preceding results focus on the computational reformulation of the
optimization problem, we now investigate the statistical properties of the
resulting estimator. Under the assumption that the normalized true intensity
$f_0 = \lambda_0 / \Lambda_0$ is bounded away from zero, we establish
convergence guarantees for general $k$\th-order trend filtering. 

Our analysis follows the general M-estimation strategy,
combining a basic inequality with localized empirical-process
bounds and bracketing entropy bounds for function classes with
bounded total variation of their $k$\th\ weak derivatives.
For the zeroth-order case, this is similar to the approach
taken by \citet{BassettSharpnack2019} for fused density
estimation. The point-process setting, however, leads to
a different stochastic term and loss geometry. Whereas
the stochastic term in density estimation arises from an
empirical process based on a fixed-size i.i.d.\ sample,
our analysis controls the random fluctuation of the observed
counting process around its expectation. For higher-order
regularization, we obtain bracketing entropy bounds by
relating the corresponding function classes to Besov spaces.

We consider a fixed-domain asymptotic regime in which
the observation interval $[A,B]$ and the normalized intensity
shape $f_0$ remain fixed, while the expected number of events
$\Lambda_0$ increases. Estimation error is measured by the normalized
Kullback--Leibler (KL)
divergence induced by the Poisson likelihood, expressed in terms
of the true and estimated log-intensity functions.
Because the number of observed events is random, the
convergence rates are first established in terms of $\Lambda_0$
and then translated to the number of observed events $n := N(B)-N(A)$ using
Poisson concentration.

Concretely, let $f_0$ be a fixed
normalized intensity shape satisfying
\[
\int_A^B f_0(t)\,\d t = 1,
\qquad
f_0(t)\ge m>0,
\quad t\in[A,B].
\]
For any $\Lambda_0>0$, define the true intensity by
\[
\lambda_0(t)=\Lambda_0 f_0(t),
\]
so that
$\Lambda_0=\int_A^B \lambda_0(t)\,\d t$
is the expected number of events on $[A,B]$. We consider the asymptotic
regime $\Lambda_0\to\infty$. The corresponding
log-intensity is
\[
g_0(t)
=
\log\lambda_0(t)
=
\log\Lambda_0+\log f_0(t).
\]
Since total variation is invariant to additive constants,
for any fixed integer $k\geq 0$,
\[
\operatorname{TV}(g_0^{(k)})
=
\operatorname{TV}\big((\log f_0)^{(k)}\big).
\]
Thus, as $\Lambda_0$ increases, the expected number of events increases
while the normalized shape of the intensity remains unchanged.
For a fixed integer $k\geq 0$, we consider the general
$k$\th-order trend filtering estimator
\begin{equation}
\label{eq:general_tf_estimator}
\widehat g_\tau
=
\argmin_{g\in\mathcal G_k}
\left\{
\int_A^B e^{g(t)}\,\d t
-
\sum_{i=1}^n g(t_i)
+
\tau\operatorname{TV}(g^{(k)})
\right\},
\end{equation}
where $\mathcal G_k$ denotes the class of functions whose
$k$\th\ weak derivatives have bounded total variation on $[A,B]$,
with the convention that $g^{(0)}=g$.
For $k=0$, this reduces to the TV-regularized estimator
defined in \cref{eq:tv_continuous}.

To measure estimation error, we use the normalized integrated
KL divergence induced by the Poisson process likelihood,
defined as
\[
\mathcal E(\widehat g_\tau-g_0)
:=
\frac{1}{\Lambda_0}
\int_A^B
\left\{
e^{\widehat g_\tau(t)}
-
e^{g_0(t)}
-
e^{g_0(t)}
\big(\widehat g_\tau(t)-g_0(t)\big)
\right\}
\,\d t.
\]
Equivalently, since $e^{g_0(t)}=\Lambda_0 f_0(t)$,
\[
\mathcal E(\widehat g_\tau-g_0)
=
\int_A^B
\left\{
e^{\widehat g_\tau(t)-g_0(t)}
-1
-\big(\widehat g_\tau(t)-g_0(t)\big)
\right\}
f_0(t)\,\d t.
\]
The following theorem establishes convergence guarantees
for the estimator in \cref{eq:general_tf_estimator}.


\begin{theorem}[General convergence bound]
\label{thm:convergence}
For a fixed integer $k\ge0$, let $\widehat g_\tau$
be the estimator in \cref{eq:general_tf_estimator}.
Assume $f_0(t)\ge m>0$ on $[A,B]$,
and that $\operatorname{TV}(g_0^{(k)})<\infty$.
Then, for any $\delta\in(0,1)$, there exists
$A_\delta>0$ such that, whenever
\[
\tau=A_0\Lambda_0^{1/(2k+3)}
\]
with fixed $A_0\ge A_\delta$, the following bound
holds for some constant $C_{\delta,A_0}>0$
and all sufficiently large $\Lambda_0$:
\[
P\left(
\mathcal E(\widehat g_\tau-g_0)
\le
C_{\delta,A_0}
\Lambda_0^{-(2k+2)/(2k+3)}
\left\{1+\operatorname{TV}(g_0^{(k)})\right\}
\right)
\ge1-\delta.
\]
\end{theorem}
\noindent
The proof of \cref{thm:convergence} is provided in \cref{proof:convergence}. For
the zeroth-order case, the regularization parameter is
$\tau=A_0\Lambda_0^{1/3}$, and the convergence bound reduces to
\[
P\left(
\mathcal E(\widehat g_\tau-g_0)
\le
C_{\delta,A_0}\Lambda_0^{-2/3}
\left\{1+\operatorname{TV}(g_0)\right\}
\right)
\geq 1-\delta.
\] 
In this case, the convergence bound depends explicitly on the
total variation of the true log-intensity, which is naturally
related to that of $f_0$: since $f_0(t)\ge m>0$ on $[A,B]$,
\[
\TV(g_0)
=
\TV(\log f_0)
\le
\frac{1}{m}\TV(f_0),
\]
or, equivalently,
\[
\TV(g_0)
\le
\frac{1}{m\Lambda_0}\TV(\lambda_0).
\]
Thus, \Cref{thm:convergence} also implies convergence in terms of the total
variation of the normalized intensity shape.

We next investigate the relationship between the expected number of events $\Lambda_0$ and the observed event
count $n$, allowing the rate in \cref{thm:convergence} to be interpreted in
terms of the observed event count.

\begin{lemma}[Concentration of the event count]
\label{lem:Lambda0-as-n}
Let \(n:=N(B)-N(A)\) be the total number of observed events on \([A,B]\).
Under the Poisson process model described in 
\cref{sec:methodology} we have
\(n\sim\mathrm{Poisson}(\Lambda_0)\). Then, there
exists a universal constant \(c>0\) such that, for all \(\Lambda_0\ge 1\),
\[
P \left(\frac12\le \frac{n}{\Lambda_0}\le 2\right)
\ge
1-2e^{-c\Lambda_0}.
\]
\end{lemma}
\noindent
The proof is provided in \cref{proof:Lambda0-as-n}. 
\cref{lem:Lambda0-as-n} establishes that $n$ and $\Lambda_0$ are of the same asymptotic order with probability approaching one exponentially as $\Lambda_0\to\infty$.

\begin{corollary}[Convergence under bounded higher-order variation]
\label{cor:bounded_tv_rate}
Suppose that the assumptions of \cref{thm:convergence} hold,
and, in addition, that
\[
\operatorname{TV}(g_0^{(k)})\le C
\]
for some constant $C<\infty$. Then, for any $\delta\in(0,1)$,
there exists $A_\delta>0$ such that, whenever
$\tau=A_0\Lambda_0^{1/(2k+3)}$ with fixed $A_0\ge A_\delta$,
the following bound holds for some constant $C_{\delta,A_0}>0$
and all sufficiently large $\Lambda_0$:
\[
P\left(
\mathcal E(\widehat g_\tau-g_0)
\le
C_{\delta,A_0} n^{-(2k+2)/(2k+3)}
\right)
\geq 1-\delta.
\]
\end{corollary}
\noindent
The proof follows from \cref{thm:convergence,lem:Lambda0-as-n}
and is provided in \cref{proof:bounded_tv_rate}. 
Since $g_0=\log\lambda_0=\log\Lambda_0+\log f_0$,
we have
$\operatorname{TV}(g_0^{(k)})
=\operatorname{TV}((\log f_0)^{(k)})$
for every $k\ge0$.
Thus, the bounded-variation assumption restricts
the higher-order variation of the log-intensity
shape, while allowing the total intensity
$\Lambda_0$ to increase.
In particular, for the zeroth-order case ($k=0$), the
convergence rate reduces to $n^{-2/3}$. We next establish
a minimax lower bound for general $k\ge0$.

\begin{theorem}[Lower bound over higher-order
bounded-variation classes]
\label{thm:lower-bound}
For a fixed integer $k\ge0$, $C>0$, and $0<m<1/(B-A)$, define
\[
\mathcal F_{\Lambda_0,k}(C,m)
=
\left\{
g\in\mathcal G_k:
\operatorname{TV}(g^{(k)})\le C,\quad
\int_A^B e^{g(t)}\,\d t=\Lambda_0,\quad
\frac{e^{g(t)}}{\Lambda_0}\ge m
\text{ on }[A,B]
\right\}.
\]
Then there exists a constant $c_0>0$, depending only on
$k$, $C$, $m$, and $[A,B]$, such that, for $\Lambda_0$
sufficiently large,
\[
\inf_{\widetilde g}
\sup_{g_0\in\mathcal F_{\Lambda_0,k}(C,m)}
P_{g_0}\left(
\mathcal E(\widetilde g-g_0)
\ge c_0\Lambda_0^{-(2k+2)/(2k+3)}
\right)
\ge\frac12,
\]
and, consequently,
\[
\inf_{\widetilde g}
\sup_{g_0\in\mathcal F_{\Lambda_0,k}(C,m)}
\mathbb E_{g_0}
\left[
\mathcal E(\widetilde g-g_0)
\right]
\ge\frac{c_0}{2}\Lambda_0^{-(2k+2)/(2k+3)},
\]
where the infima are taken over all estimators $\widetilde g$.
\end{theorem}
\noindent
The proof is provided in \cref{proof:lower-bound}. It uses Fano's
inequality with an explicit local packing of the class; the resulting
exponent agrees with the entropy-based characterization of minimax
rates of \citet{YangBarron1999}.
The class $\mathcal F_{\Lambda_0,k}(C,m)$ consists of log-intensities
satisfying the assumptions of \cref{cor:bounded_tv_rate}, and every
$g_0$ in it has total intensity $\Lambda_0$. By
\cref{lem:Lambda0-as-n}, $n\ge\Lambda_0/2$ with probability at least
$1-2e^{-c\Lambda_0}$ under every such $g_0$, so the first bound also
holds in terms of the observed event count: for every estimator
$\widetilde g$,
\[
\sup_{g_0\in\mathcal F_{\Lambda_0,k}(C,m)}
P_{g_0}\left(
\mathcal E(\widetilde g-g_0)
\ge c_0(2n)^{-(2k+2)/(2k+3)}
\right)
\ge\frac12-2e^{-c\Lambda_0}.
\]
Thus, the upper bound established in \cref{cor:bounded_tv_rate}
has the same polynomial exponent as the lower bounds in
\cref{thm:lower-bound}.
For $k=0$, the computational reformulation developed
in the previous section enables efficient optimization
while retaining favorable statistical convergence guarantees.


\subsection{Computational implementation}
\label{sec:implementation}

\Cref{thm:tv_reformulation} reduces the original TV-regularized Poisson
likelihood to a standard one-dimensional TV-penalized weighted least-squares optimization problem.
Consequently, estimation can be carried out using existing algorithms for one-dimensional TV regularization, including 
taut-string methods \citep{davies2001local,dumbgen2009extensions}, 
direct algorithms for one-dimensional TV denoising \citep{Condat2013}, and 
dynamic programming approaches \citep{Johnson2013}, 
without requiring a solver tailored specifically to the Poisson likelihood.
In our implementation, we employ the \texttt{tvdenoising} package
in \textsf{R} \citep{tibshirani2022divided}, which uses the dynamic programming algorithm of
\citet{Johnson2013} to efficiently solve the weighted TV problem.

To determine the upper endpoint of the regularization path,
we seek the smallest value of $\tau$ that is sufficiently
large to yield a constant estimate. We denote this value
by $\tau_{\max}$, since any further increase in $\tau$
leaves the solution unchanged. 
To derive $\tau_{\max}$,
consider the KKT conditions for a constant solution
of the weighted TV problem in \cref{eq:weighted-tv},
\begin{equation}
\label{eq:KKT}
2W(\boldsymbol{\theta}-\mathbf{y})+D^\top\mathbf{v}=0,
\qquad
\|\mathbf{v}\|_\infty\leq\tau,
\end{equation}
where $W=\operatorname{diag}(w_1,\ldots,w_{n+1})$.
As $\tau\to\infty$, the solution becomes constant,
with $\|D\boldsymbol{\theta}\|_\infty=0$,
and is equal to the weighted mean
\[
\boldsymbol{\theta}=\overline{y}_W\mathbf{1},
\qquad
\overline{y}_W=
\frac{\mathbf{1}^\top W\mathbf{y}}
{\mathbf{1}^\top W\mathbf{1}}.
\]
Substituting this expression into the KKT condition
in \cref{eq:KKT}, we get
\[
D^\top\mathbf{v}
=
2W\left(
\mathbf{y}-\overline{y}_W\mathbf{1}
\right).
\]
Since the first-order difference matrix
$D\in\mathbb{R}^{n\times(n+1)}$ has full row rank,
$D^\top$ has full column rank and its Moore--Penrose
inverse is given by the left inverse
\[
(D^\top)^\dagger=(DD^\top)^{-1}D.
\]
Therefore,
\[
\mathbf{v}
=
2(DD^\top)^{-1}D
W\left(
\mathbf{y}-\overline{y}_W\mathbf{1}
\right).
\]
For a constant solution, the subgradient condition reduces
to $\|\mathbf{v}\|_\infty\leq\tau$.
Hence, the smallest regularization parameter for which
the weighted TV solution is constant is
\[
\tau_{\max}
=
2\left\|
(DD^\top)^{-1}D
W\left(
\mathbf{y}-\overline{y}_W\mathbf{1}
\right)
\right\|_\infty.
\]
Since $DD^\top$ is tridiagonal, $\tau_{\max}$ can be computed in $O(n)$ time
without explicitly forming the matrix inverse. Therefore, the candidate
regularization path is initialized at $\tau_{\max}$. We recommend using a
logarithmic scale to generate a decreasing sequence of candidate values between
$\tau_{\max}$ and $\tau_{\min}=\epsilon\tau_{\max}$, where $\epsilon\in(0,1)$ is
a small, problem-dependent constant. The complete estimation procedure is
summarized in \cref{alg:tvpp}.

%
%
%
%
%
%
%

\begin{algorithm}[tb]
\caption{TV-regularized point-process intensity estimation}
\label{alg:tvpp}
\begin{algorithmic}[1]
\Require Event times $A=t_0<t_1<\cdots<t_n<t_{n+1}=B$,
grid ratio $\epsilon\in(0,1)$, and grid size $Q\ge2$.

\For{$i=1,\ldots,n+1$}
    \State $s_i\gets t_i-t_{i-1}$
    \State $w_i\gets s_i/2$
\EndFor
\State $\mathbf y\gets(1/s_1,\ldots,1/s_n,0)^\top$, $W\gets\operatorname{diag}(w_1,\ldots,w_{n+1})$
\State $\overline y_W\gets
(\mathbf1^\top W\mathbf y)/(\mathbf1^\top W\mathbf1)$

\State $\displaystyle
\tau_{\max}\gets
2\|
(DD^\top)^{-1}D
W(\mathbf{y}-\overline{y}_W\mathbf{1})
\|_\infty$, $\tau_{\min}\gets\epsilon\tau_{\max}$

\For{$q=1,\ldots,Q$}
    \State $\displaystyle
    \tau_q\gets\tau_{\max} \times \epsilon^{
    (q-1)/(Q-1)}$
    \State Compute $\widehat{\boldsymbol\theta}^{(q)}$
    via \cref{thm:tv_reformulation} using dynamic
    programming \citep{Johnson2013}.
    \State Evaluate $\operatorname{CV}(\tau_q)$.
\EndFor

\State $\widehat q\gets
\argmin_{q\in\{1,\ldots,Q\}}\operatorname{CV}(\tau_q)$, $\widehat\tau\gets\tau_{\widehat q}$
\State \Return
$\{\widehat{\boldsymbol\theta}^{(q)}\}_{q=1}^Q$,
$\widehat\tau$, and $\widehat q$.
\end{algorithmic}
\end{algorithm}

The resulting estimator is a left-continuous, piecewise-constant
function, with change points occurring only at observed event times.
Since the underlying weighted TV optimization admits a linear-time
dynamic programming solution, the computational complexity of
obtaining the estimate for a given $\tau$ is $O(n)$, where $n$ is
the number of observed events in $[A,B]$.

\subsection{Cross-validation for tuning-parameter selection}
\label{sec:cross_validation}

In practice, the regularization parameter $\tau$ must be selected from the observed data. When multiple independent realizations of a point process are available, as in our simulation studies and neural-data application, cross-validation (CV) can be performed either within or across realizations, hereafter referred to as trials.

Across-trial CV is appropriate when the trials are independent realizations of a common point-process model with intensity function $\lambda_0(t)$. Under this assumption, evaluating an intensity estimate constructed from a subset of trials on held-out trials provides a natural measure of out-of-sample predictive performance. The same assumption motivates the aggregation of trial-specific intensity estimates. In contrast, within-trial CV
does not require a common intensity function across trials, as both training and validation are performed using the same
point-process realization. Although different criteria such as negative log-likelihood (NLL) or integrated squared error (ISE) may be considered within either a leave-one-out or a $K$-fold CV framework, we focus here on leave-one-out cross-validation (LOOCV) based on the NLL loss. Let $
N_j=\{t_{j1},\ldots,t_{jn_j}\}$, $j=1,\ldots,J,$ denote $J$ independent point-process realizations observed over $[A,B]$, where $n_j=N_j([A,B])$ is the number of observed events in trial $j$.  Next, let $\mathcal{T}=\{\tau_1,\ldots,\tau_Q\}$ denote the set of candidate regularization parameters and $\widehat{\lambda}^{(\tau)}(t;N)$ denote the TV-regularized intensity estimate obtained from realization $N$ using regularization parameter $\tau$. 
 
For a given intensity estimate $\lambda$ and a finite
validation set $V$ of held-out observed event times, define the per-event NLL loss as 
\begin{equation}
\label{eq:cv_nll_loss}
\mathcal{L}(\lambda;V) = \frac{1}{|V|} \left\{ \int_A^B \lambda(t)\,\mathrm{d}t -  \sum_{t\in V}\log\lambda(t) \right\},
\end{equation}
where $|V|>0$ denotes the number of events in $V$.
For trial-level LOOCV, $V=N_j$, whereas for
event-level LOOCV, $V=\{t_i\}$. The training intensity associated with holding out trial $j$ under across-trial CV is defined as
\begin{equation}
\label{eq:cv_trial_training}
\overline{\lambda}_{-j}^{(\tau)}(t) = \frac{1}{J-1} \sum_{\substack{k=1\\k\neq j}}^J \widehat{\lambda}^{(\tau)}(t;N_k).
\end{equation}
For within-trial CV, consider a realization $N=\{t_1,\ldots,t_n\}$ and define the training intensity associated with holding out event $t_i$ as
\begin{equation}
\label{eq:cv_event_training}
\widehat{\lambda}_{-i}^{(\tau)}(t) = \widehat{\lambda}^{(\tau)} \bigl(t;N\setminus\{t_i\}\bigr).
\end{equation}
Let $\ell\in\{\mathrm{trial},\mathrm{event}\}$ denote the level at which CV is performed. The corresponding regularization
parameter is selected according to \begin{equation}
\label{eq:cv_tau_selection}
\widehat{\tau}_{\ell} = \underset{\tau\in\mathcal{T}}{\arg\min} \operatorname{CV}_{\ell}(\tau).
\end{equation}
The complete CV procedures for across-trial and within-trial
LOOCV are summarized in
\cref{alg:cv_tvpp_trial,alg:cv_tvpp_event}, respectively.

\begin{algorithm}[tb]
\caption{Trial-level LOOCV using NLL}
\label{alg:cv_tvpp_trial}
\begin{algorithmic}[1]

\Require Realizations $\{N_j\}_{j=1}^J$ on $[A,B]$,
with $J\ge2$ and $|N_j|>0$, and candidate parameters
$\mathcal T=\{\tau_1,\ldots,\tau_Q\}$.

\For{$q=1,\ldots,Q$}
    \State Fit $\widehat\lambda^{(\tau_q)}(t;N_j)$
    separately for each trial $j=1,\ldots,J$.

    \For{$j=1,\ldots,J$}
        \State Construct
        $\overline\lambda_{-j}^{(\tau_q)}$
        using \cref{eq:cv_trial_training}.
        \State Evaluate
        $L_j^{(q)}\gets
        \mathcal L(\overline\lambda_{-j}^{(\tau_q)};N_j)$.
    \EndFor

    \State $\operatorname{CV}_{\mathrm{trial}}(\tau_q)
    \gets J^{-1}\sum_{j=1}^J L_j^{(q)}$.
\EndFor

\State \Return $\widehat\tau_{\mathrm{trial}}$
selected using \cref{eq:cv_tau_selection}.

\end{algorithmic}
\end{algorithm}

\begin{algorithm}[tb]
\caption{Event-level LOOCV using NLL}
\label{alg:cv_tvpp_event}
\begin{algorithmic}[1]

\Require A realization $N=\{t_1,\ldots,t_n\}$ on $[A,B]$,
with $n\ge2$, and candidate parameters
$\mathcal T=\{\tau_1,\ldots,\tau_Q\}$.

\For{$q=1,\ldots,Q$}
    \For{$i=1,\ldots,n$}
        \State Fit $\widehat\lambda_{-i}^{(\tau_q)}$
        after removing $t_i$, using
        \cref{eq:cv_event_training}.
        \State Evaluate
        $L_i^{(q)}\gets
        \mathcal L(\widehat\lambda_{-i}^{(\tau_q)};\{t_i\})$.
    \EndFor

    \State $\operatorname{CV}_{\mathrm{event}}(\tau_q)
    \gets n^{-1}\sum_{i=1}^n L_i^{(q)}$.
\EndFor

\State \Return $\widehat\tau_{\mathrm{event}}$
selected using \cref{eq:cv_tau_selection}.

\end{algorithmic}
\end{algorithm}
Analogous cross-validation criteria based on integrated squared-error (ISE) loss can be defined at both the trial and event levels, whose details are provided in \cref{app:cv_ise}. Both trial-level and event-level cross-validation may also be implemented using $K$ folds by replacing each held-out trial or event with a held-out fold.

\section{Simulation studies}
\label{sec:experiments}

We evaluate the proposed zeroth-order TV estimator using simulations
under both correctly specified and misspecified point-process models.
Estimation accuracy is measured by mean squared error (MSE)
on the log-intensity scale. We also examine computational efficiency
and consider challenging benchmark intensity functions
to illustrate limitations of the proposed method.

For correctly specified models, we consider two intensity structures:
a piecewise-constant function with abrupt changes and a nonlinear
function with continuous variation. \Cref{fig:teaser_fits} illustrates
the proposed estimator for the nonlinear intensity function.
Additional fitted intensities for both settings across different
regularization parameters and the corresponding cross-validation
results are provided in \cref{app:simulation_fits}.

\begin{figure}[tb]
  \centering
  \includegraphics[width=0.8\textwidth]{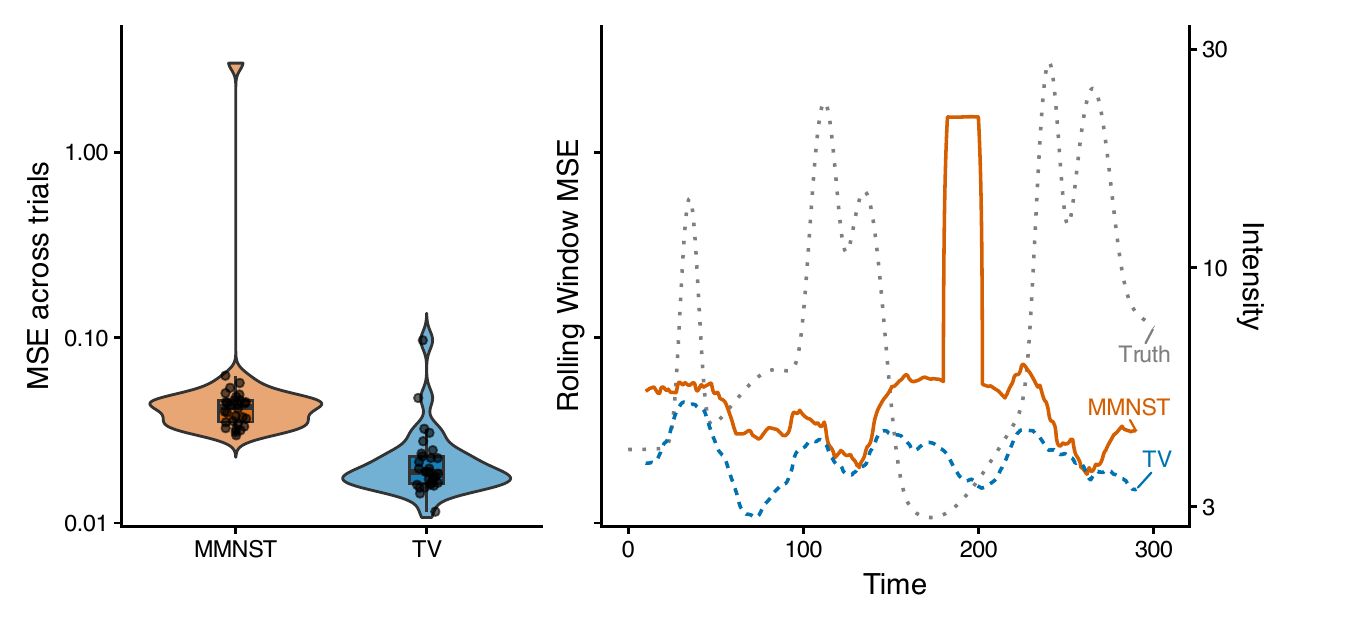}\\
  \includegraphics[width=0.8\textwidth]{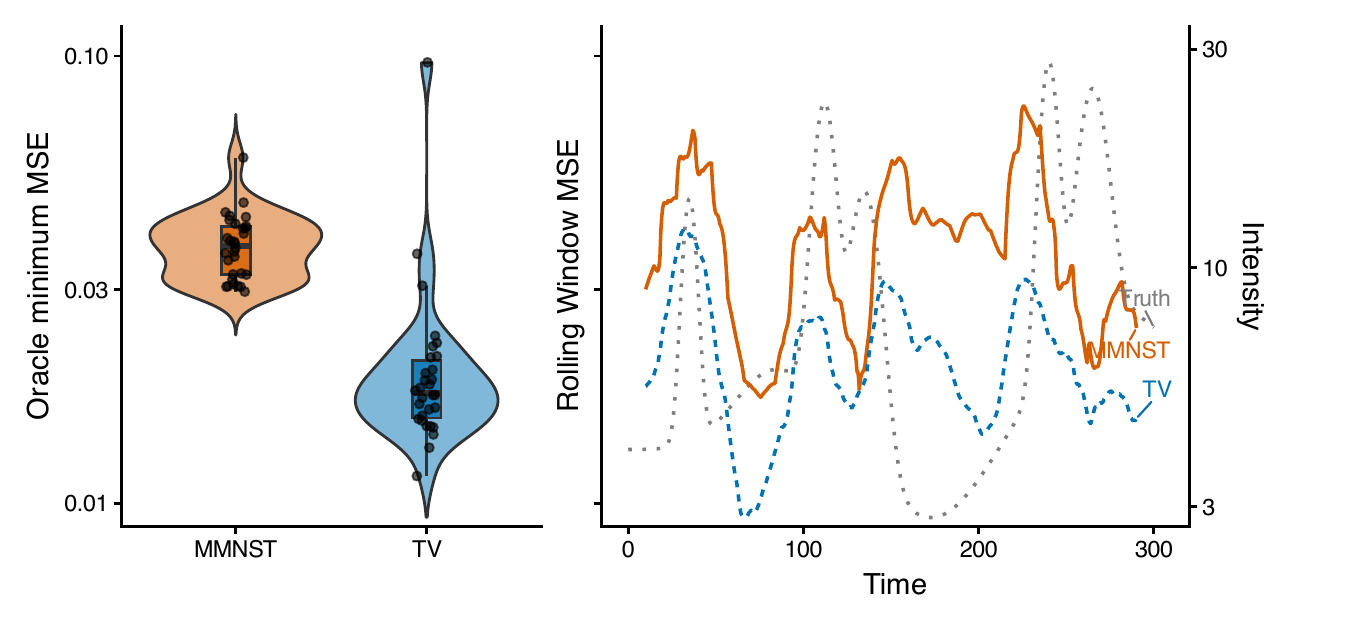}
  \caption{Mean squared log-intensity error for TV and MMNST
  under the nonlinear intensity setting across 30 simulated
  realizations. The top panel shows results using
  cross-validation-selected tuning parameters, while the
  bottom panel shows oracle results. Each panel presents
  the distribution of overall MSE and rolling-window MSE
  with window width 20, with the true intensity shape
  overlaid for reference.}
  \label{fig:mse_nonlinear}
\end{figure}

We evaluate estimation accuracy under both piecewise-constant and nonlinear
intensity settings, using 30 independent realizations for each.
\Cref{fig:mse_nonlinear} presents the results for the nonlinear intensity
function, comparing TV and MMNST \citep{Ramezan2013} under cross-validation (CV)
and oracle tuning. The CV results assess practical estimation performance, while
the oracle results separate estimation performance from the effect of
tuning-parameter selection. In addition to the overall MSE distributions,
rolling-window MSE is used to examine how estimation error varies over the
features of the true intensity. Corresponding results for the piecewise-constant
intensity function, together with details of the error criterion and
tuning-parameter selection, are provided in \cref{app:mse_constant}.

\begin{figure}[tb]
  \centering
  \includegraphics[width=1\textwidth]{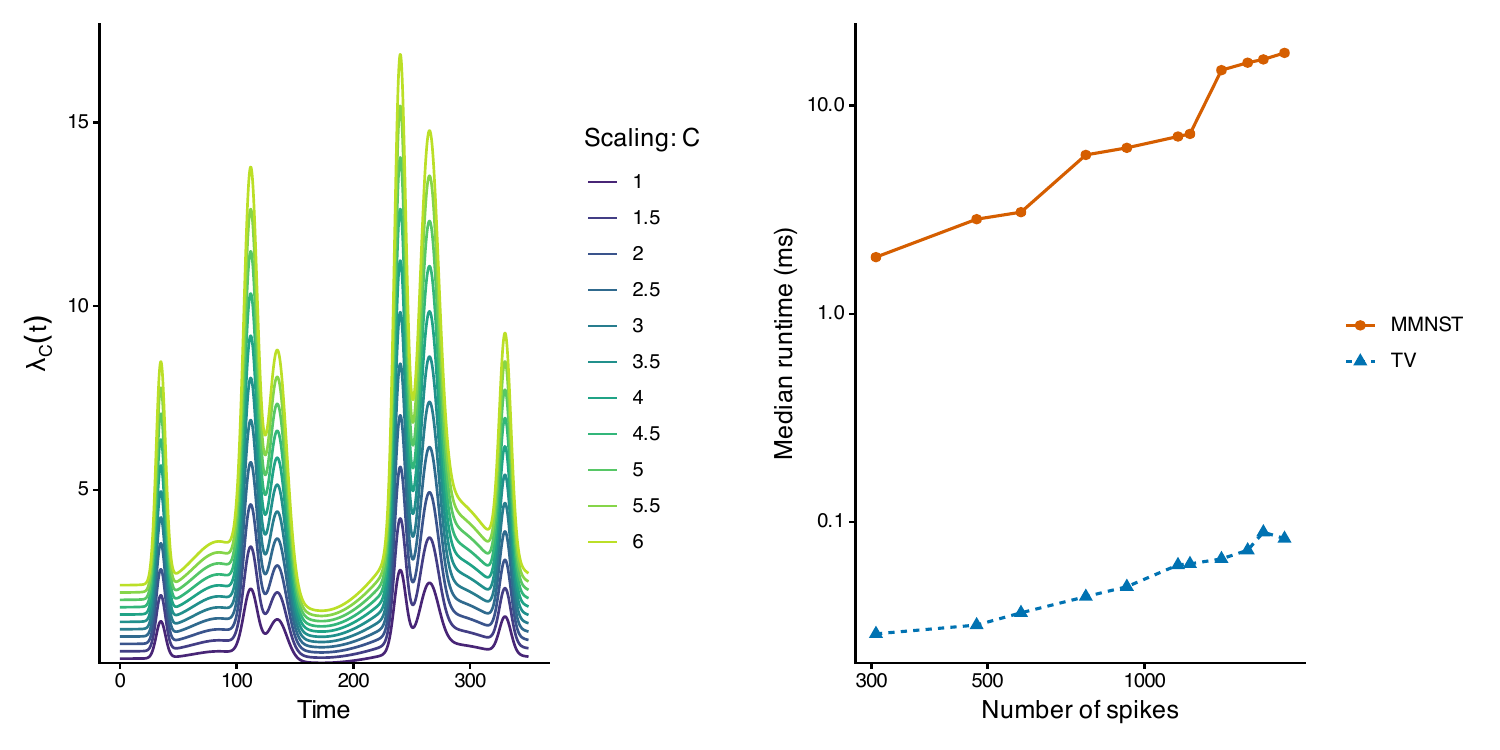}
  \caption{Computational comparison between TV and MMNST.
  Left: multiplicatively scaled intensity functions
  $\lambda_C(t)=C\lambda_0(t)$ used to generate point processes
  with increasing expected event counts.
  Right: runtime comparison between TV and MMNST on the
  same simulated realizations as a function of the observed
  event count, with both axes on logarithmic scales.}
  \label{fig:runtime-comparison} 
\end{figure}

To compare computational efficiency, we simulate point processes
with intensities $\lambda_C(t)=C\lambda_0(t)$,
where $\lambda_0$ is the baseline nonlinear intensity.
This scaling increases the expected event count while
preserving the relative intensity structure, as illustrated
in the left panel of \Cref{fig:runtime-comparison}.
For MMNST, the dyadic resolution is adjusted so that the
number of finest-scale bins grows approximately proportionally
to the observed event count.
Both methods are evaluated on the same simulated event
sequences. As shown in the right panel of
\Cref{fig:runtime-comparison}, TV is substantially faster
than MMNST across the event counts considered.
Details of the simulation design, resolution selection,
and additional runtime results are provided in
\cref{app:scaled_intensities}.

To examine the behavior of the proposed TV estimator under model
misspecification, we consider inverse Gaussian renewal, Gamma Cox, and Hawkes
processes. These settings introduce non-exponential inter-event times,
stochastic intensity variation, and self-exciting dependence, respectively,
while estimation continues to use the (misspecified) Poisson process likelihood.
Across these settings, the TV estimator generally captures the main structure of
the reference intensity, despite departures from the Poisson assumption. The
corresponding simulation designs and results, including regularization paths and
cross-validation-selected estimates, are provided in
\cref{app:misspecification}.

Finally, to further investigate the settings in which the proposed TV estimator performs well and those in which its performance deteriorates, we consider six canonical nonparametric intensity functions:
Blocks, Bumps, HeaviSine, Doppler, QuadChirp, and MishMash
\citep{DonohoJohnstone1994}. These functions span a range of
structures, including abrupt jumps, localized peaks, smooth
variation, and rapid oscillation.
The TV estimator captures the main features of the simpler
signals but tends to oversmooth fine-scale oscillations,
particularly in Doppler, QuadChirp, and MishMash. These
results illustrate that estimation difficulty depends not only
on the total amount of variation but also on its distribution
across temporal scales. The simulation setup and fitted
intensities are provided in \cref{app:oscillatory}.

\section{Application to the retinogeniculate synapse data}
\label{sec:neuron-application}
\begin{figure}[tb]
  \centering
  \includegraphics[width=\textwidth]{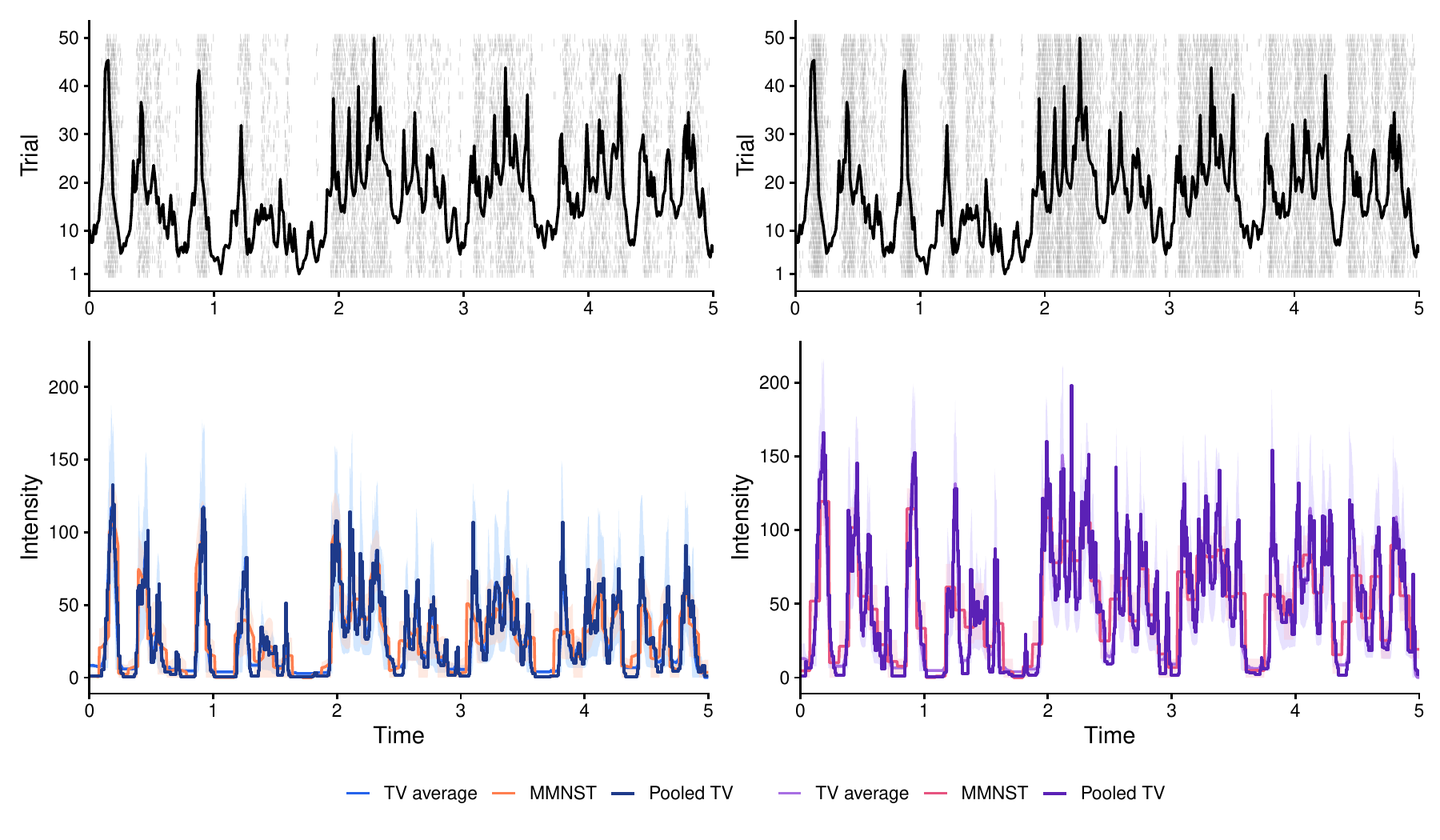}
  \caption{Raster plots and intensity estimates for the
LGN (left) and RGC (right) neurons.
Top: raster plots of the first 50 trials, with the
stimulus overlaid in black and scaled for visualization.
Bottom: trial-averaged TV, pooled TV, and MMNST estimates,
normalized to preserve the observed spike counts on
a per-trial scale. Shaded regions represent empirical
pointwise 70\% quantile intervals across trial-specific estimates
for TV and MMNST; the pooled TV estimate is shown
without quantile intervals.}
  \label{fig:comparison_3methods}
\end{figure}

We apply the proposed estimator to neural recordings from an anatomically
connected retinal ganglion cell (RGC) and lateral geniculate nucleus (LGN)
neuron in an anesthetized rhesus monkey. The LGN receives retinal input and
selectively relays visual information to the primary visual cortex (V1).
Understanding this transmission has motivated extensive investigation of
retinogeniculate spike-train dynamics
\citep{Sonoda2025,Daumail2023,Sincich2007}. The dataset considered here contains
129 repeated trials from an on-centre RGC--LGN pair, whose firing activity
increases with stimulus luminance. The top panels of
\Cref{fig:comparison_3methods} show the first 50 trials, together with the
stimulus signal overlaid. Both cells exhibit similar stimulus-locked firing
patterns, with the retinal ganglion cell presenting higher activity compared to
the connected LGN neuron, which is a known fact as it takes about two excitatory
postsynaptic potentials (EPSPs) from the RGC to initiate a spike in the LGN. For
the details of the experiments and data collection, see \citet{Carandini2007,
Sincich2007}. Previous statistical analyses of these data are described by
\citet{Ramezan2013}. Our objective is to estimate each neuron's underlying
firing-rate function from repeated presentations of the same stimulus,
corresponding to independent trials. From a neuroscientific perspective, the
fine temporal resolution of the proposed TV estimator can shed light on how
stimulus-driven firing activity is preserved or transformed during
retinogeniculate transmission. In particular, the estimated intensity functions
enable a detailed comparison of the timing, magnitude, and duration of
firing-rate fluctuations between the RGC and LGN neurons, providing insight into
which features of retinal activity are preserved or attenuated in the LGN
response.

To combine information across trials using the total variation estimator, we
consider two approaches: trial-wise estimation followed by averaging and
estimation based on pooled spike trains. In the trial-wise approach, the
regularization parameter is selected by cross-validation using 35 randomly
selected trials and subsequently used to estimate the intensity function for
each of the 129 trials. The resulting intensity estimates are then averaged
pointwise. In the pooled approach, the spike trains from all 129 trials are
superimposed over the common observation interval, and the resulting
spike train is treated as a single realization. The estimated intensity function
is then divided by the total number of trials to obtain an estimate of the
underlying per-trial firing-rate.

For comparison, MMNST is applied separately using the parameter settings recommended by
\citet{Ramezan2013}, and the resulting estimates are
averaged. Additional details and results are provided
in \cref{app:neural_results}. 
\Cref{fig:comparison_3methods} compares the trial-averaged
TV, pooled TV, and MMNST estimates for both neurons.

All three approaches yield broadly similar temporal firing-rate patterns for both neurons, capturing the timing of the major changes in firing activity. A comparison of the raster plots in the upper panels of \Cref{fig:comparison_3methods}, the stimulus signal, and the estimated firing-rate functions suggests that the activity of both neurons is strongly modulated by the stimulus signal. However, the estimators differ in the extent to which they preserve local temporal variation. The MMNST estimates exhibit narrower empirical pointwise quantile intervals than their trial-wise TV counterparts and generally yield lower estimates at the most prominent firing-rate peaks. Thus, although MMNST captures the overall temporal structure, it tends to attenuate fine-scale fluctuations in neuronal activity, yielding a comparatively smoother representation of the firing-rate function. We emphasize that the empirical pointwise quantile intervals characterize trial-to-trial variability.

The two TV estimates differ primarily in the extent of local temporal variation and the magnitude of their firing-rate peaks. In the trial-wise approach, each realization is regularized separately before averaging, which tends to emphasize temporal features that are consistent across trials. An additional advantage of this approach is that the individual intensity estimates are readily available, allowing trial-to-trial variability to be characterized through empirical pointwise quantile intervals without requiring additional computations. In contrast, the pooled approach combines events across trials before applying TV regularization, benefiting from the higher event density to estimate a common firing-rate function while preserving finer temporal features. These differences illustrate that averaging separately regularized intensity estimates is not equivalent to applying regularization to the pooled point process. Nevertheless, the temporal locations of the major firing-rate peaks and periods of reduced activity remain largely consistent across all three approaches.

\FloatBarrier
\section{Discussion}
\label{sec:discussion}
The proposed TV estimator provides a simple and computationally efficient approach to point-process intensity estimation that operates directly on event times, without requiring time discretization or aggregation of events into bins. It performs particularly well for intensities with abrupt or moderately varying structure, while remaining substantially faster than the more computationally intensive multiscale alternative, MMNST.

The simulations also highlight important limitations. Performance deteriorates for highly oscillatory intensities, where a single global TV penalty may oversmooth rapid local variation. Under renewal, Cox, and Hawkes misspecification, the estimator can still recover the main intensity structure, despite the presence of temporal dependence or variability not represented by the Poisson process model. The results of these investigations are provided in \cref{app:misspecification}.

The repeated-trial analysis further illustrates the distinction between averaging trial-specific estimates and pooling spikes across trials. Trial-wise estimation preserves information about trial-to-trial variability, whereas pooling data across trials loses information about trial-to-trial variability. This distinction can also be understood from a bias-variance perspective. While averaging trial-specific estimates reduces variance, it does not eliminate the bias introduced by trial-wise estimation. In contrast, the higher event density in pooled estimation may facilitate bias reduction, while variance is reduced through the increased effective sample size rather than averaging. Under the assumption that independent trials share a common deterministic intensity function, pooling event times preserves all the likelihood information relevant to estimating this function. Pooled estimation therefore provides a statistically natural approach that utilizes the increased event density to resolve finer temporal features. In contrast, averaging trial-specific intensity estimates reduces estimation variance but does not eliminate bias introduced by trial-wise regularization. Nevertheless, trial-wise estimation provides the additional benefit of characterizing variability across repeated observations, making the two approaches complementary in real data analyses.

We also explore higher-order extensions of the proposed
estimator using penalties of the form
$\tau\|D^{(k+1)}g\|_1$,
where $D^{(k+1)}$ denotes a higher-order difference matrix.
These extensions allow the estimated log-intensity to
vary as a piecewise polynomial of degree $k$, rather
than a piecewise-constant function.
For $k=1$, each segment's integrated intensity depends
only on its two endpoint log-intensity values.
The resulting likelihood Hessian is tridiagonal,
allowing efficient Newton updates within ADMM,
although the direct TV-denoising reduction available
for $k=0$ is lost.

For $k\ge2$, the main computational challenge is
evaluating the integrated intensity while preserving
the convexity of the likelihood.
We explored local three-point and five-point Lagrange
quadrature rules. On irregular event-time grids,
these rules can produce negative integration weights.
The resulting approximate integrated intensity may
therefore lose convexity and, in some cases,
boundedness below.
These difficulties concern the numerical approximation,
rather than the convexity of the original likelihood.
Future work could investigate positive-weight quadrature
and other integration schemes that preserve this structure.
The formulations, ADMM updates, and quadrature calculations
are provided in \cref{app:higher_order}.

\begin{figure}[tb]
    \centering
    \includegraphics[width=0.7\textwidth]{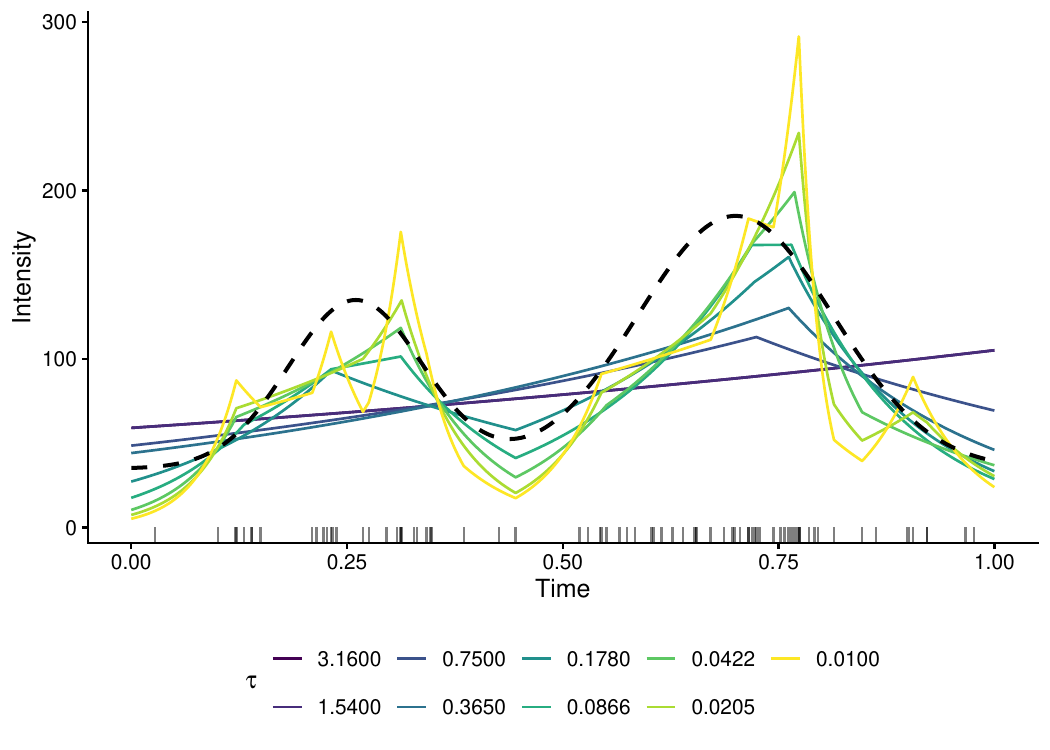}
    \caption{Illustration of the $k=1$ extension.
    Colored curves show fitted intensities for different
    regularization parameters $\tau$, the dashed black
    curve is the true intensity, and rug marks indicate
    observed event times. }
    \label{fig:k1_fits}
\end{figure}

To illustrate the $k=1$ extension, \Cref{fig:k1_fits}
shows estimates obtained by penalizing
$\operatorname{TV}(g^{(1)})$ over a range of regularization
parameters. The estimated log-intensity is piecewise
linear. Increasing the penalty suppresses changes in slope,
whereas weaker regularization allows greater local
variation. These fits are computed using ADMM, with
a Newton update for the log-intensity coefficients
and a one-dimensional TV-denoising update for the
segment slopes, as detailed
in \cref{app:higher_order}.
Although the $k=1$ extension allows for continuous variation
in the log-intensity, the additional smoothness may not
always be desirable for spike-train intensity estimation,
particularly in the presence of abrupt changes in firing rates.
The zeroth-order estimator offers a simpler representation
of such intensity structures while retaining the computational
advantage of an exact linear-time solution.

Overall, the results suggest that TV regularization offers a useful
balance between interpretability, estimation accuracy, and
computational efficiency. Its limitations become most apparent
for highly oscillatory intensities and under substantial
departures from the Poisson assumption. While higher-order
extensions provide additional flexibility for capturing smooth
intensity structures, the development of computationally efficient
algorithms for these extensions remains an interesting direction
for future work.

\section*{Acknowledgements}
We thank Prof.\ Lawrence Sincich for providing the neural spike-train data for
this study. We acknowledge the support of the Natural Sciences and Engineering
Research Council of Canada (NSERC), RGPIN-2018-04376 (RR) and RGPIN-2021-02618
(DJM). Cette recherche a été financée par le Conseil de recherches en sciences
naturelles et en génie du Canada (CRSNG), RGPIN-2018-04376 (RR) et
RGPIN-2021-02618 (DJM).

\bibliographystyle{rss}
\bibliography{references}

@misc{BrediesHoller2019,
  author        = {Bredies, Kristian and Holler, Martin},
  title         = {Higher-order total variation approaches
                   and generalisations},
  year          = {2019},
  eprint        = {1912.01587},
  archivePrefix = {arXiv},
  primaryClass  = {math.OC},
  url           = {https://arxiv.org/abs/1912.01587}
}

@article{NicklPotscher2007,
  author  = {Nickl, Richard and P{\"o}tscher, Benedikt M.},
  title   = {Bracketing Metric Entropy Rates and Empirical Central Limit
             Theorems for Function Classes of {Besov}- and {Sobolev}-Type},
  journal = {Journal of Theoretical Probability},
  year    = {2007},
  volume  = {20},
  number  = {2},
  pages   = {177--199},
  doi     = {10.1007/s10959-007-0058-1}
}

@article{BassettSharpnack2019,
  author  = {Bassett, Robert and Sharpnack, James},
  title   = {Fused Density Estimation: Theory and Methods},
  journal = {Journal of the Royal Statistical Society: Series B (Statistical Methodology)},
  year    = {2019},
  volume  = {81},
  number  = {5},
  pages   = {839--860},
  doi     = {10.1111/rssb.12338}
}

@article{Mammen1997,
  author  = {Mammen, Enno and van de Geer, Sara},
  title   = {Locally Adaptive Regression Splines},
  journal = {The Annals of Statistics},
  volume  = {25},
  number  = {1},
  pages   = {387--413},
  year    = {1997},
  doi     = {10.1214/aos/1034276635}
}

@article{YangBarron1999,
  author  = {Yang, Yuhong and Barron, Andrew R.},
  title   = {Information-Theoretic Determination of Minimax Rates of Convergence},
  journal = {The Annals of Statistics},
  year    = {1999},
  volume  = {27},
  number  = {5},
  pages   = {1564--1599}
}

@book{vandegeer2000empirical,
  author    = {van de Geer, Sara A.},
  title     = {Empirical Processes in M-Estimation},
  year      = {2000},
  publisher = {Cambridge University Press},
  address   = {Cambridge, UK},
  series    = {Cambridge Series in Statistical and Probabilistic Mathematics}
}

@article{davies2001local,
	author = {Davies, P Laurie and Kovac, Arne},
	journal = {The Annals of Statistics},
	number = {1},
	pages = {1--65},
	title = {Local extremes, runs, strings and multiresolution},
	volume = {29},
	year = {2001}}

@article{Condat2013,
  title     = {A direct algorithm for 1-{D} total variation denoising},
  author    = {Condat, Laurent},
  journal   = {IEEE Signal Processing Letters},
  volume    = {20},
  number    = {11},
  pages     = {1054--1057},
  year      = {2013},
  publisher = {IEEE}
}

@article{dumbgen2009extensions,
  title     = {Extensions of smoothing via taut strings},
  author    = {Dumbgen, Lutz and Kovac, Arne},
  journal   = {Electronic Journal of Statistics},
  volume    = {3},
  pages     = {41--75},
  year      = {2009},
  publisher = {Institute of Mathematical Statistics and Bernoulli Society}
}

@article{Daumail2023,
	author = {Daumail, L and Carlson, BM and Mitchell, BA and Cox, MA and Westerberg, JA and Johnson, C and Martin, PR and Tong, F and Maier, A and Dougherty, K},
	journal = {Journal of Neurophysiology},
	month = {June},
	number = {6},
	pages = {1447-1467},
	title = {Rapid adaptation of primate LGN neurons to drifting grating stimulation},
	volume = {129},
	year = {2023}}

@article{Sonoda2025,
	author = {Sonoda, T and Jiang, Q and Jara-Marquez, I and Radell, H and Ledesma, HA and Wei, W and Chen, C },
	journal = {Neuron},
	month = {October},
	number = {19},
	pages = {3260-3274},
	title = {Limited transmission of mixed convergent signals at the mouse retinogeniculate synapse},
	volume = {113},
	year = {2025}}

@article{Carandini2007,
	author = {Carandini, M and Horton, JC and Sincich, LC},
	journal = {Journal of Vision},
	number = {14},
	pages = {1-11},
	title = {Thalamic filtering of retinal spike trains by postsynaptic summation.},
	volume = {7},
	year = {2007}}

@article{Sincich2007,
    author = {Sincich, Lawrence C. and Adams, Daniel L. and Economides, John R. and Horton, Jonathan C.},
    journal = {The Journal of Neuroscience},
    number = {10},
    pages = {2683--2692},
    title = {Transmission of spike trains at the retinogeniculate synapse},
    volume = {27},
    year = {2007},
    doi = {10.1523/JNEUROSCI.5077-06.2007}
}

@book{Daley2003,
	address = {New York},
	author = {Daley, Daryl J. and Vere-Jones, David},
	edition = {2},
	publisher = {Springer},
	title = {An Introduction to the Theory of Point Processes, Volume I: Elementary Theory and Methods},
	year = {2003}}

@book{Daley2008,
	address = {New York},
	author = {Daley, Daryl J. and Vere-Jones, David},
	edition = {2},
	publisher = {Springer},
	title = {An Introduction to the Theory of Point Processes, Volume II: General Theory and Structure},
	year = {2008}}

@book{Snyder1991,
	address = {New York},
	author = {Snyder, Donald L. and Miller, Michael I.},
	edition = {2},
	publisher = {Springer},
	title = {Random Point Processes in Time and Space},
	year = {1991}}

@book{Dayan2001,
	address = {Cambridge, MA},
	author = {Dayan, Peter and Abbott, L. F.},
	publisher = {MIT Press},
	title = {Theoretical Neuroscience: Computational and Mathematical Modeling of Neural Systems},
	year = {2001}}

@book{Kass2014,
	address = {New York},
	author = {Kass, Robert E. and Eden, Uri T. and Brown, Emery N.},
	doi = {10.1007/978-1-4614-9602-1},
	publisher = {Springer},
	title = {Analysis of Neural Data},
	year = {2014}}

@article{Truccolo2005,
	author = {Truccolo, Wilson and Eden, Uri T. and Fellows, Matthew R. and Donoghue, John P. and Brown, Emery N.},
	doi = {10.1152/jn.00697.2004},
	journal = {Journal of Neurophysiology},
	number = {2},
	pages = {1074--1089},
	title = {A Point Process Framework for Relating Neural Spiking Activity to Spiking History, Neural Ensemble, and Extrinsic Covariate Effects},
	volume = {93},
	year = {2005}}

@article{DiMatteo2001,
	author = {DiMatteo, I. and Genovese, Christopher R. and Kass, Robert E.},
	doi = {10.1093/biomet/88.4.1055},
	journal = {Biometrika},
	number = {4},
	pages = {1055--1071},
	title = {Bayesian Curve-Fitting with Free-Knot Splines},
	volume = {88},
	year = {2001}}

@article{Kolaczyk2004,
	author = {Kolaczyk, Eric D. and Nowak, Robert D.},
	doi = {10.1214/009053604000000076},
	journal = {The Annals of Statistics},
	number = {2},
	pages = {500--527},
	title = {Multiscale Likelihood Analysis and Complexity Penalized Estimation},
	volume = {32},
	year = {2004}}

@article{Ramezan2013,
	author = {Ramezan, Reza and Marriott, Paul and Yang, Yuhong},
	doi = {10.1002/sim.5923},
	journal = {Statistics in Medicine},
	number = {14},
	pages = {2381--2401},
	title = {Multiscale Analysis of Neural Spike Trains},
	volume = {32},
	year = {2013}}

@article{Cunningham2009,
	author = {Cunningham, John P. and Gilja, Vikash and Ryu, Stephen I. and Shenoy, Krishna V.},
	doi = {10.1016/j.neunet.2009.02.004},
	journal = {Neural Networks},
	number = {9},
	pages = {1235--1246},
	title = {Methods for Estimating Neural Firing Rates, and Their Application to Brain-Machine Interfaces},
	volume = {22},
	year = {2009}}

@article{Rudin1992,
	author = {Rudin, Leonid I. and Osher, Stanley and Fatemi, Emad},
	doi = {10.1016/0167-2789(92)90242-F},
	journal = {Physica D: Nonlinear Phenomena},
	number = {1--4},
	pages = {259--268},
	title = {Nonlinear Total Variation Based Noise Removal Algorithms},
	volume = {60},
	year = {1992}}

@article{Tibshirani2005,
	author = {Tibshirani, Robert and Saunders, Michael and Rosset, Saharon and Zhu, Ji and Knight, Keith},
	doi = {10.1111/j.1467-9868.2005.00490.x},
	journal = {Journal of the Royal Statistical Society: Series B},
	number = {1},
	pages = {91--108},
	title = {Sparsity and Smoothness via the Fused Lasso},
	volume = {67},
	year = {2005}}

@article{Johnson2013,
	author = {Johnson, Nicholas A.},
	doi = {10.1080/10618600.2012.681238},
	journal = {Journal of Computational and Graphical Statistics},
	number = {2},
	pages = {246--260},
	title = {A Dynamic Programming Algorithm for the Fused Lasso and {$L_0$}-Segmentation},
	volume = {22},
	year = {2013}}

@article{Segundo2010,
  author  = {Segundo, J. P.},
  title   = {A history of spike trains as point processes in neural coding},
  journal = {Journal of Physiology - Paris},
  year    = {2010},
  volume  = {104},
  number  = {3-4},
  pages   = {156--159},
  doi     = {10.1016/j.jphysparis.2009.11.025},
  pmid    = {20004719}
}

@article{DonohoJohnstone1994,
  author  = {Donoho, David L. and Johnstone, Iain M.},
  title   = {Ideal Spatial Adaptation by Wavelet Shrinkage},
  journal = {Biometrika},
  volume  = {81},
  number  = {3},
  pages   = {425--455},
  year    = {1994}
}

@article{WillettNowak2007,
  author  = {Willett, Rebecca M. and Nowak, Robert D.},
  title   = {Multiscale {P}oisson Intensity and Density Estimation},
  journal = {IEEE Transactions on Information Theory},
  volume  = {53},
  number  = {9},
  pages   = {3171--3187},
  year    = {2007}
}

@article{Ramezan2016,
  author  = {Ramezan, Reza and Marriott, Paul and Chenouri, Shoja'eddin},
  title   = {Skellam process with resetting: a neural spike train model},
  journal = {Statistics in Medicine},
  year    = {2016},
  volume  = {35},
  number  = {30},
  pages   = {5717--5729},
  doi     = {10.1002/sim.7127},
  pmid    = {27671923}
}

@article{Tibshirani2014,
  author  = {Tibshirani, Ryan J.},
  title   = {Adaptive Piecewise Polynomial Estimation via Trend Filtering},
  journal = {The Annals of Statistics},
  volume  = {42},
  number  = {1},
  pages   = {285--323},
  year    = {2014}
}

@article{Guntuboyina2020,
  author  = {Guntuboyina, Adityanand and Lieu, Donovan and Chatterjee, Sabyasachi and Sen, Bodhisattva},
  title   = {Adaptive Risk Bounds in Univariate Total Variation Denoising and Trend Filtering},
  journal = {The Annals of Statistics},
  volume  = {48},
  number  = {1},
  pages   = {205--229},
  year    = {2020}
}

@inproceedings{Chen2023,
  author    = {Chen, Meixi and Lysy, Martin and Moorman, David and Ramezan, Reza},
  title     = {Functional Connectivity: Continuous-Time Latent Factor Models for Neural Spike Trains},
  booktitle = {Proceedings of the Cognitive Computational Neuroscience Conference},
  year      = {2023},
  address   = {Oxford, United Kingdom},
  pages     = {82--85}
}

@article{Sanger2002,
  author  = {Sanger, Terence D.},
  title   = {Decoding Neural Spike Trains: Calculating the Probability That a Spike Train and an External Signal Are Related},
  journal = {Journal of Neurophysiology},
  volume  = {87},
  number  = {3},
  pages   = {1659--1663},
  year    = {2002},
  doi     = {10.1152/jn.00121.2001}
}

@article{KoyamaShinomoto2004,
  author  = {Koyama, Shinsuke and Shinomoto, Shigeru},
  title   = {Histogram Bin Width Selection for Time-Dependent Poisson Processes},
  journal = {Journal of Physics A: Mathematical and General},
  volume  = {37},
  number  = {29},
  pages   = {7255--7265},
  year    = {2004},
  doi     = {10.1088/0305-4470/37/29/006},
  url     = {https://doi.org/10.1088/0305-4470/37/29/006}
}

@article{BaraudBirge2009,
  author  = {Baraud, Yannick and Birg{\'e}, Lucien},
  title   = {Estimating the Intensity of a Random Measure by Histogram Type Estimators},
  journal = {Probability Theory and Related Fields},
  volume  = {143},
  pages   = {239--284},
  year    = {2009},
  doi     = {10.1007/s00440-007-0126-6},
  url     = {https://doi.org/10.1007/s00440-007-0126-6}
}

@article{Paninski2004b,
  author  = {Paninski, Liam},
  title   = {Maximum Likelihood Estimation of Cascade Point-Process Neural Encoding Models},
  journal = {Network: Computation in Neural Systems},
  volume  = {15},
  number  = {4},
  pages   = {243--262},
  year    = {2004},
  doi     = {10.1088/0954-898X/15/4/002},
  url     = {https://doi.org/10.1088/0954-898X/15/4/002}
}

@article{DiggleMarron1988,
  author  = {Diggle, Peter J. and Marron, J. S.},
  title   = {Equivalence of Smoothing Parameter Selectors in Density and Intensity Estimation},
  journal = {Journal of the American Statistical Association},
  volume  = {83},
  number  = {403},
  pages   = {793--800},
  year    = {1988},
  doi     = {10.1080/01621459.1988.10478665},
  url     = {https://doi.org/10.1080/01621459.1988.10478665}
  }

@article{Helmers2005,
title = {Statistical properties of a kernel-type estimator of the intensity function of a cyclic Poisson process},
journal = {Journal of Multivariate Analysis},
volume = {92},
number = {1},
pages = {1-23},
year = {2005},
issn = {0047-259X},
doi = {https://doi.org/10.1016/S0047-259X(03)00082-4},
url = {https://www.sciencedirect.com/science/article/pii/S0047259X03000824},
author = {Roelof Helmers and I.Wayan Mangku and Ričardas Zitikis},
}

@article{Morgan2024,
  author  = {Morgan, L. E. and Nelson, B. L. and Titman, A. C. and Worthington, D. J.},
  title   = {A Spline Function Method for Modelling and Generating a Nonhomogeneous Poisson Process},
  journal = {Journal of Simulation},
  volume  = {18},
  number  = {4},
  pages   = {557--568},
  year    = {2024},
  doi     = {10.1080/17477778.2023.2224928},
  url     = {https://doi.org/10.1080/17477778.2023.2224928}
}

@article{tibshirani2022divided,
	author = {Tibshirani, Ryan J.},
	journal = {Foundations and Trends{\textsuperscript\textregistered} in Machine Learning},
	number = {6},
	pages = {694--846},
	title = {Divided Differences, Falling Factorials, and Discrete Splines: Another Look at Trend Filtering and Related Problems},
	volume = {15},
	year = {2022}}

@book{Tsybakov2009,
  author    = {Tsybakov, Alexandre B.},
  title     = {Introduction to Nonparametric Estimation},
  series    = {Springer Series in Statistics},
  publisher = {Springer},
  address   = {New York},
  year      = {2009}
}

\clearpage
\appendix
\crefalias{section}{appendix}
\crefalias{subsection}{appendix}

\section{Proofs}
\label{sec:proofs}

\subsection{Proof of \cref{thm:piecewise_constant}}
\label{proof:piecewise_constant}
For the objective function
\[
\min_{g} \quad
\left(
\int_A^B e^{g(t)}\,\d t
-
\sum_{i=1}^n g(t_i)
\right)
+
\tau \operatorname{TV}(g),
\]
any optimal solution, $g^*(t)$, must be a piecewise-constant function.
We prove this by contradiction. 
Assume that an optimal solution $g^*(t)$ is not constant on some interval
$(a,b)$ containing no observed event times.
Let us construct an alternative function, $g_{\mathrm{alt}}(t)$, which is
identical to $g^*(t)$ outside $(a,b)$ and is constant on $(a,b)$. Define
\[
C
=
\frac{1}{b-a}
\int_a^b g^*(t)\,\d t,
\]
and let
\[
g_{\mathrm{alt}}(t)
=
\begin{cases}
g^*(t), & t\notin(a,b),\\
C, & t\in(a,b).
\end{cases}
\]
Now, we compare the objective function value for the original function, $g^*$, and our new alternative, $g_{\mathrm{alt}}$.
The likelihood term $-\sum_{i=1}^n g(t_i)$ depends only on the values of
the function at the observed event times. Since $(a,b)$ contains no event
times and $g_{\mathrm{alt}}$ agrees with $g^*$ elsewhere, this term is
unchanged.
For the integral term, since $g_{\mathrm{alt}}(t)=C$ on $(a,b)$,
\[
\int_a^b e^{g_{\mathrm{alt}}(t)}\,\d t
=
(b-a)e^C
=
(b-a)
\exp\left\{
\frac{1}{b-a}
\int_a^b g^*(t)\,\d t
\right\}.
\]
Since the exponential function is convex, Jensen's inequality gives
\[
\exp\left\{
\frac{1}{b-a}
\int_a^b g^*(t)\,\d t
\right\}
\le
\frac{1}{b-a}
\int_a^b e^{g^*(t)}\,\d t.
\]
Therefore,
\[
\int_a^b e^{g_{\mathrm{alt}}(t)}\,\d t
\le
\int_a^b e^{g^*(t)}\,\d t.
\]
Moreover, since the exponential function is strictly convex, the inequality
is strict whenever $g^*$ is not constant on $(a,b)$.
For the total-variation penalty, replacing $g^*$ by a constant on $(a,b)$
introduces no additional variation and therefore cannot increase the total
variation. Hence,
\[
\operatorname{TV}(g_{\mathrm{alt}})
\leq
\operatorname{TV}(g^*).
\]
Combining these results, $g_{\mathrm{alt}}$ has the same likelihood term,
a strictly smaller integral term whenever $g^*$ is not constant on $(a,b)$,
and no larger total-variation penalty. Therefore, the objective value at
$g_{\mathrm{alt}}$ is strictly smaller than that at $g^*$, contradicting
the optimality of $g^*$. Hence, an optimal solution must be constant between
consecutive event times.

Once the problem is restricted to this piecewise-constant form, the total variation penalty can be written explicitly in terms of the jumps between adjacent fitted values. With
\[
t_0 = A,
\qquad
t_{n+1} = B,
\]
the event times partition $[A,B]$ into $n+1$ intervals. Let $g_i^*$ denote the constant value of $g^*$ on the $i$th interval, for $i=1,\ldots,n+1$. Then
\[
\operatorname{TV}(g^*)
=
\sum_{i=1}^{n}
|g_{i+1}^*-g_i^*|.
\]
Equivalently,
\[
\operatorname{TV}(g^*)
=
\|\mathbf{D}^{(1)}\mathbf{g^*}\|_1,
\]
where
\[
\mathbf{g^*}
=
(g_1^*,\ldots,g_{n+1}^*)^T,
\]
and $\mathbf{D}^{(1)}$ denotes the first-order difference operator.

\subsection{Technical details for the TV reformulation}
\label{proof:tv_standard}

\begin{proposition}[Equivalence under exponential transformation]
\label{prop:equivalence}
Consider the discrete optimization problem
\[
F(\mathbf{z}) =
\sum_{i=1}^{n+1}s_i e^{z_i}
- \sum_{i=1}^{n} z_i
+ \tau \sum_{i=1}^{n}|z_{i+1}-z_i|,
\qquad s_i > 0.
\]
Define
$\theta_i = e^{z_i}$, for $i=1,\ldots,n+1$,
and consider the quadratic objective
\[
G(\boldsymbol{\theta}) =
\sum_{i=1}^{n+1}\frac{s_i}{2} \theta_i^2
- \sum_{i=1}^{n} \theta_i
+ \tau \sum_{i=1}^{n}|\theta_{i+1}-\theta_i|.
\]
Then the two optimization problems are equivalent in the sense that
\[
\mathbf{z}^* = \argmin_{\mathbf{z}} F(\mathbf{z})
\quad \Longleftrightarrow \quad
\boldsymbol{\theta}^* = e^{\mathbf{z}^*}
= \argmin_{\boldsymbol{\theta}} G(\boldsymbol{\theta}),
\] and their first-order optimality conditions coincide under the transformation
$\theta_i=e^{z_i}$.
\end{proposition}
\begin{proof}
By letting $u=e^z$, the first-order optimality conditions can be expressed
on the $u$-scale. By the chain rule,
\[
\frac{\partial f}{\partial z}
=
\frac{\partial f}{\partial u}
\frac{\partial u}{\partial z}
=
u\frac{\partial f}{\partial u}.
\]
Since $u=e^z>0$,
\[
\frac{\partial f}{\partial z}=0
\quad\Longleftrightarrow\quad
\frac{\partial f}{\partial u}=0.
\]
Under this transformation, the corresponding first-order conditions can be
represented by the quadratic objective
\[
\min_{\mathbf{u}}
\quad
\left(
\sum_{i=1}^{n+1}\frac{s_i}{2}u_i^2
-
\sum_{i=1}^n u_i
\right)
+
\tau\sum_{i=1}^{n}|u_{i+1}-u_i|.
\]
This confirms that a critical point in the $\mathbf{u}$ domain corresponds to a critical point in the $\mathbf{z}$ domain. 
For the total-variation penalty, the exponential transformation is strictly
increasing, so
\[
\operatorname{sign}(z_{i+1}-z_i)
=
\operatorname{sign}(u_{i+1}-u_i).
\]
Therefore, the corresponding $L_1$ optimality conditions are also preserved.
Hence, the two optimization problems have equivalent first-order optimality
conditions under the transformation $u=e^z$.
\end{proof}
Thus, although the two objective functions are not related by direct
substitution, the exponential transformation preserves the ordering of
adjacent coordinates and makes their first-order optimality conditions
equivalent.

\begin{proposition}[Canonical weighted TV representation]
\label{prop:tv_standard}

The quadratic optimization problem
\[
\min_{\boldsymbol{\theta}}
\left(
\sum_{i=1}^{n+1}\frac{s_i}{2}\theta_i^2
-
\sum_{i=1}^{n}\theta_i
\right)
+
\tau\sum_{i=1}^{n}|\theta_{i+1}-\theta_i|
\]
has the same minimizer as the weighted TV problem
\[
\min_{\boldsymbol{\theta}}
\sum_{i=1}^{n+1}
w_i(\theta_i-y_i)^2
+
\tau\sum_{i=1}^{n}
|\theta_{i+1}-\theta_i|,
\]
where
\[
y_i=
\begin{cases}
\dfrac{1}{s_i}, & i=1,\ldots,n,\\[6pt]
0, & i=n+1,
\end{cases}
\qquad
w_i=\frac{s_i}{2},
\qquad
i=1,\ldots,n+1.
\]
\end{proposition}
\begin{proof}
To obtain the representation in weighted TV form, we first complete the square
on the quadratic terms. The quadratic part of the objective is
\[
\sum_{i=1}^{n+1}\frac{s_i}{2}u_i^2-\sum_{i=1}^n u_i.
\]
We complete the square for $i=1,\ldots,n$. Using
\[
ax^2-bx
=
a\left(x-\frac{b}{2a}\right)^2-\frac{b^2}{4a},
\]
with $a=s_i/2$ and $b=1$, we obtain
\[
\frac{s_i}{2}
\left(
u_i-\frac{1}{s_i}
\right)^2
-
\frac{1}{2s_i}.
\]
The constant term $-1/(2s_i)$ does not affect the location of the
minimum and can therefore be ignored. The quadratic term for $i=n+1$ is
simply
\[
\frac{s_{n+1}}{2}u_{n+1}^2
=
\frac{s_{n+1}}{2}(u_{n+1}-0)^2.
\]
The full optimization problem can therefore be rewritten, up to an additive
constant, as
\[
\min_{\mathbf{u}}
\left(
\sum_{i=1}^{n}
\frac{s_i}{2}
\left(
u_i-\frac{1}{s_i}
\right)^2
+
\frac{s_{n+1}}{2}(u_{n+1}-0)^2
\right)
+
\tau\sum_{i=1}^{n}|u_{i+1}-u_i|.
\]
Define
\[
y_i=
\begin{cases}
\dfrac{1}{s_i}, & i=1,\ldots,n,\\[6pt]
0, & i=n+1,
\end{cases}
\qquad
w_i=\frac{s_i}{2},
\qquad
i=1,\ldots,n+1.
\]
The inputs for a standard weighted TV solver are therefore:
\begin{itemize}
\item \textbf{Observations ($\mathbf{y}$):}
\[
\mathbf{y}
=
\left[
\frac{1}{s_1},
\frac{1}{s_2},
\dots,
\frac{1}{s_n},
0
\right]^T.
\]

\item \textbf{Weights ($\mathbf{w}$):}
\[
\mathbf{w}
=
\left[
\frac{s_1}{2},
\frac{s_2}{2},
\dots,
\frac{s_n}{2},
\frac{s_{n+1}}{2}
\right]^T.
\]

\item \textbf{Regularization ($\tau$):}
the total variation regularization parameter.
\end{itemize}
Thus, the optimization problem can be written as
\[
\min_{\boldsymbol{\theta}}
\sum_{i=1}^{n+1}
w_i(\theta_i-y_i)^2
+
\tau\sum_{i=1}^{n}
|\theta_{i+1}-\theta_i|,
\]
where $\theta_i$ corresponds to the transformed variable $u_i$.
Since the terms omitted when completing the square are constant with respect
to $\boldsymbol{\theta}$, they do not affect the minimizer. Hence the two
optimization problems have the same minimizer.
\end{proof}

\subsection{Proof of \cref{thm:convergence}}
\label{proof:convergence}

Let $\lambda_0(t)$ denote the true intensity and define
\[
\Lambda_0=\int_A^B \lambda_0(t)\,\d t,
\qquad
f_0(t)=\frac{\lambda_0(t)}{\Lambda_0},
\qquad
g_0(t)=\log\lambda_0(t).
\]
Thus, $\lambda_0(t)=\Lambda_0 f_0(t)$, where $f_0$ is the normalized
intensity shape.
Let $N(t)$ denote the counting process associated with the point process, defined by
$N(t) = \sum_{i=1}^{n} \mathbf{1}_{\{t_i \le t\}},$
which counts the number of events up to time $t$.
The increment $\d N(t)$ denotes the counting-process measure that places a unit point mass at each event time, so integration against
$\d N(t)$ corresponds to summation over event times. That is, for any function
$\varphi: [A,B]\to \reals$,
\[
\int_A^B \varphi(t)\,\d N(t)
=
\sum_{i=1}^n \varphi(t_i).
\]
For a Poisson process with intensity $\lambda_0(t)$,
\[
\mathbb E[\d N(t)]
=
\lambda_0(t)\,\d t.
\]
Define the Poisson negative log-likelihood
\[
\mathcal L(g)
=\int_A^B e^{g(t)}\,\d t - \sum_{i=1}^{n} g(t_i),
\]
and recall that the estimator $\widehat g_\tau$ minimizes
$\mathcal L(g) + \tau \operatorname{TV}(g^{(k)})$
over all functions whose $k$\th\ weak derivatives have bounded total variation
on $[A,B]$, for a fixed integer $k\geq 0$.
By optimality of $\widehat g_\tau$,
\[
\mathcal L(\widehat g_\tau) - \mathcal L(g_0)
+ \tau(
\operatorname{TV}(\widehat g_\tau^{(k)})
-
\operatorname{TV}(g_0^{(k)})
)
\le 0.
\]
Hence,
\begin{equation}
\label{eq:basic-ineq}
\mathcal L(\widehat g_\tau)-\mathcal L(g_0)
\;\le\;
\tau\big(
\operatorname{TV}(g_0^{(k)})
-
\operatorname{TV}(\widehat g_\tau^{(k)})
\big).
\end{equation}
Now expand the likelihood difference using the definition of $\mathcal L$:
\begin{align}
\mathcal L(\widehat g_\tau)-\mathcal L(g_0)
&= \int_A^B \!\big(e^{\widehat g_\tau(t)}-e^{g_0(t)}\big)\,\d t
   \;-\;\int_A^B \!\big(\widehat g_\tau(t)-g_0(t)\big)\,\d N(t).
\end{align}
Add and subtract $\displaystyle \int_A^B \lambda_0(t)\big(\widehat g_\tau(t)-g_0(t)\big)\,\d t$:
\begin{align}
\mathcal L(\widehat g_\tau)-\mathcal L(g_0)
&= \int_A^B \!\Big(e^{\widehat g_\tau(t)}-e^{g_0(t)}-\lambda_0(t)\big(\widehat g_\tau(t)-g_0(t)\big)\Big)\,\d t \\
&\quad\;-\;\int_A^B \!\big(\widehat g_\tau(t)-g_0(t)\big)\,\d N(t)
\;+\;\int_A^B \!\lambda_0(t)\big(\widehat g_\tau(t)-g_0(t)\big)\,\d t \\
&= \int_A^B \!\Big(e^{\widehat g_\tau(t)}-e^{g_0(t)}-\lambda_0(t)\big(\widehat g_\tau(t)-g_0(t)\big)\Big)\,\d t \\
&\quad\;-\;\int_A^B \!\big(\widehat g_\tau(t)-g_0(t)\big)\,\Big(\d N(t)-\lambda_0(t)\,\d t\Big).
\end{align}
Combining this with \cref{eq:basic-ineq} gives
\begin{align}
& \int_A^B \!\Big(e^{\widehat g_\tau(t)}-e^{g_0(t)}-\lambda_0(t)\big(\widehat g_\tau(t)-g_0(t)\big)\Big)\,\d t \\
\label{eq:key-ineq}
& \;\le\;
\int_A^B \!\big(\widehat g_\tau(t)-g_0(t)\big)\,\Big(\d N(t)-\lambda_0(t)\,\d t\Big)
\;+\;\tau\big(
\operatorname{TV}(g_0^{(k)})
-
\operatorname{TV}(\widehat g_\tau^{(k)})
\big).
\end{align}

\paragraph{Left hand side:}
We first express the left-hand side of the basic inequality
in terms of the normalized Kullback--Leibler divergence.
Factoring out $e^{g_0(t)}$ from the integrand gives
\begin{align}
& e^{\widehat g_\tau(t)} - e^{g_0(t)}
- \lambda_0(t)\big(\widehat g_\tau(t)-g_0(t)\big)
\\
& =
e^{g_0(t)}
\left\{
    e^{\widehat g_\tau(t)-g_0(t)}
    -1
    -\big(\widehat g_\tau(t)-g_0(t)\big)
\right\}
\\
& =
\Lambda_0 f_0(t)
\left\{
    e^{\widehat g_\tau(t)-g_0(t)}
    -1
    -\big(\widehat g_\tau(t)-g_0(t)\big)
\right\}.
\end{align}
Defining the normalized Kullback--Leibler divergence between
the true and candidate log-intensity functions as
\[
    \mathcal{E}(g-g_0)
    :=
    \int_A^B
    \left\{
        e^{g(t)-g_0(t)}
        -1
        -\big(g(t)-g_0(t)\big)
    \right\}
    f_0(t)\,\d t.
\]
Integrating over $[A,B]$, we obtain
\[
    \mathrm{LHS}
    =
    \Lambda_0\mathcal{E}(\widehat g_\tau-g_0).
\]
Thus, dividing the basic inequality by $\Lambda_0$
yields a bound directly on the normalized estimation
error $\mathcal{E}(\widehat g_\tau-g_0)$.

\paragraph{Right-hand side:}
Since the left-hand side of \cref{eq:key-ineq}
involves $\Lambda_0\mathcal E(\widehat g_\tau-g_0)$,
we divide both sides by $\Lambda_0$ to obtain
a bound directly on the normalized estimation error
$\mathcal E(\widehat g_\tau-g_0)$.
The normalized right-hand side is then
\[
\frac{\mathrm{RHS}}{\Lambda_0}
=
\underbrace{
\frac{1}{\Lambda_0}
\int_A^B
\big(\widehat g_\tau(t)-g_0(t)\big)
\big(\d N(t)-\lambda_0(t)\,\d t\big)
}_{\text{stochastic term}}
\nonumber
\quad+
\underbrace{
\frac{\tau}{\Lambda_0}
\big(
\operatorname{TV}(g_0^{(k)})
-
\operatorname{TV}(\widehat g_\tau^{(k)})
\big)
}_{\text{$k$\th-order TV term}}.
\]
We denote the normalized stochastic term by
\[
\mathcal M(g)
=
\frac{1}{\Lambda_0}
\int_A^B
(g(t)-g_0(t))
\big(\d N(t)-\lambda_0(t)\,\d t\big).
\]
Therefore,
\begin{equation}
\label{eq:normalized_rhs}
\frac{\mathrm{RHS}}{\Lambda_0}
=
\mathcal M(\widehat g_\tau)
+
\frac{\tau}{\Lambda_0}
\big(
\operatorname{TV}(g_0^{(k)})
-
\operatorname{TV}(\widehat g_\tau^{(k)})
\big).
\end{equation}
Combining this with $\mathrm{LHS}=\Lambda_0\mathcal E(\widehat g_\tau-g_0)$
and writing $\tilde\tau=\tau/\Lambda_0$ gives the normalized basic inequality
\begin{equation}
\label{eq:normalized-basic}
\mathcal E(\widehat g_\tau-g_0)
\le
\mathcal M(\widehat g_\tau)
+
\tilde\tau
\big(
\operatorname{TV}(g_0^{(k)})
-
\operatorname{TV}(\widehat g_\tau^{(k)})
\big).
\end{equation}
The derivation of \cref{eq:normalized-basic} used only the fact that the
penalized objective at $\widehat g_\tau$ does not exceed its value at $g_0$.
Consequently, the same inequality holds for every $g\in\mathcal G_k$
satisfying
$\mathcal L(g)+\tau\operatorname{TV}(g^{(k)})
\le
\mathcal L(g_0)+\tau\operatorname{TV}(g_0^{(k)})$:
\begin{equation}
\label{eq:normalized-basic-general}
\mathcal E(g-g_0)
\le
\mathcal M(g)
+
\tilde\tau
\big(
\operatorname{TV}(g_0^{(k)})
-
\operatorname{TV}(g^{(k)})
\big).
\end{equation}

\paragraph{Stochastic term.}
The stochastic term is controlled uniformly over classes of functions
with bounded higher-order variation and bounded Kullback--Leibler radius.

\begin{lemma}[High-probability bound for the stochastic term]
\label{lem:stoch}
Assume that $N$ is an inhomogeneous Poisson process on $[A,B]$
with intensity $\lambda_0=e^{g_0}=\Lambda_0f_0$, where
$f_0(t)\ge m>0$ on $[A,B]$ and
$\operatorname{TV}(g_0^{(k)})<\infty$ for a fixed integer $k\ge0$.
For $g\in\mathcal G_k$, let
\[
V_k(g)
:=
1+\operatorname{TV}(g^{(k)})
+\operatorname{TV}(g_0^{(k)}),
\qquad
\bar\rho(g):=\sqrt{\mathcal E(g-g_0)},
\]
and, for $V\ge1$ and $R>0$, define the localized class and the
critical radius
\[
\mathcal G_k(V,R)
=
\left\{
g\in\mathcal G_k:
V_k(g)\le V,\quad
\bar\rho(g)\le R
\right\},
\qquad
R_\ast(V)
=
\sqrt V\,\Lambda_0^{-(k+1)/(2k+3)}.
\]
Then there exist constants $c_1>0$ and $c_2\ge e$, depending only on
$k$, $m$, and $[A,B]$, such that the following holds.
For any $\delta\in(0,1)$, there exists $\Lambda_\delta\ge1$ such that,
for all $\Lambda_0\ge\Lambda_\delta$, all $V\ge1$, and all $R$ with
$R_\ast(V)\le R\le\sqrt V$,
\[
P\left(
\sup_{g\in\mathcal G_k(V,R)}
|\mathcal M(g)|
\le
c_1\Lambda_0^{-1/2}
V^{(2k+3)/(4k+4)}
R^{(2k+1)/(2k+2)}
\sqrt{\log\!\left(\frac{c_2}{\delta}\right)}
\right)
\ge1-\delta.
\]
\end{lemma}

\noindent
The proof of \cref{lem:stoch} is provided in
\cref{proof:stoch}.

\paragraph{Localization.}
Fix $\delta\in(0,1)$, and let $c_1$ and $c_2$ be the constants in
\cref{lem:stoch}. Define
\[
A_\delta
=
\max\left\{
\frac54,\;
\frac54(4c_1)^{(4k+4)/(2k+3)}
\left[\log(c_2/\delta)\right]^{(2k+2)/(2k+3)}
\right\},
\]
and let $\tau=A_0\Lambda_0^{1/(2k+3)}$ with fixed $A_0\ge A_\delta$,
so that $\tilde\tau=A_0\Lambda_0^{-(2k+2)/(2k+3)}$. Set
\[
K=4\{1+\operatorname{TV}(g_0^{(k)})\},
\qquad
V=1+K+\operatorname{TV}(g_0^{(k)})
=\frac54K,
\qquad
R=\sqrt{K\tilde\tau}
=\sqrt{KA_0}\,
\Lambda_0^{-(k+1)/(2k+3)},
\]
and consider the localized class
\[
\mathcal C
=
\mathcal G_k(V,R)
=
\left\{
g\in\mathcal G_k:\mathcal E(g-g_0)\le R^2,\quad V_k(g)\le V
\right\}.
\]
The radius satisfies
\[
\frac{R}{R_\ast(V)}
=
\sqrt{\frac{4A_0}{5}}\ge1,
\qquad
\frac{R}{\sqrt V}
=
\sqrt{\frac{4A_0}{5}}\,
\Lambda_0^{-(k+1)/(2k+3)}
\le1
\quad\text{for }
\Lambda_0\ge\left(\frac{4A_0}{5}\right)^{(2k+3)/(2k+2)}.
\]
Hence, for all sufficiently large $\Lambda_0$,
$R_\ast(V)\le R\le\sqrt V$ and \cref{lem:stoch} applies to $\mathcal C$.
Substituting the chosen $V$ and $R$ into the bound of \cref{lem:stoch}
gives, with probability at least $1-\delta$,
\[
\sup_{g\in\mathcal C}|\mathcal M(g)|
\le
c_1\left(\frac54\right)^{(2k+3)/(4k+4)}
A_0^{-(2k+3)/(4k+4)}
\sqrt{\log(c_2/\delta)}\;
K\tilde\tau
\le
\frac{K\tilde\tau}{4},
\]
where the last inequality follows from $A_0\ge A_\delta$.
We work on this event for the remainder of the proof.

For $g\in\mathcal G_k$, define
\[
T(g)=
\mathcal E(g-g_0)
+\tilde\tau
\operatorname{TV}(g^{(k)}).
\]
We claim that $T(\widehat g_\tau)\le K\tilde\tau$.
Suppose instead that $T(\widehat g_\tau)>K\tilde\tau$, and consider
the segment
\[
g_t=(1-t)g_0+t\widehat g_\tau,
\qquad t\in[0,1].
\]
Since $\widehat g_\tau-g_0$ is bounded on $[A,B]$,
$t\mapsto\mathcal E(g_t-g_0)$ is finite and continuous by dominated
convergence, and
$|\operatorname{TV}(g_t^{(k)})-\operatorname{TV}(g_s^{(k)})|
\le|t-s|\operatorname{TV}\big((\widehat g_\tau-g_0)^{(k)}\big)$,
so $t\mapsto T(g_t)$ is continuous on $[0,1]$. Because
\[
T(g_0)
=
\tilde\tau
\operatorname{TV}(g_0^{(k)})
<
K\tilde\tau
<
T(\widehat g_\tau),
\]
there exists $t\in(0,1)$ such that $T(g_t)=K\tilde\tau$.
Both terms defining $T$ are nonnegative, so
$\mathcal E(g_t-g_0)\le K\tilde\tau=R^2$ and
$\operatorname{TV}(g_t^{(k)})\le K$, whence $V_k(g_t)\le V$.
Thus, $g_t\in\mathcal C$.
Moreover, the penalized objective
$g\mapsto\mathcal L(g)+\tau\operatorname{TV}(g^{(k)})$ is convex,
so by optimality of $\widehat g_\tau$ its value at $g_t$ does not exceed
its value at $g_0$, and \cref{eq:normalized-basic-general} holds for
$g_t$. Therefore,
\[
\begin{aligned}
K\tilde\tau
=T(g_t)
&=
\mathcal E(g_t-g_0)
+\tilde\tau
\operatorname{TV}(g_t^{(k)})
\le
\mathcal M(g_t)
+\tilde\tau
\operatorname{TV}(g_0^{(k)})
\\
&\le
\sup_{g\in\mathcal C}|\mathcal M(g)|
+\tilde\tau
\left(\frac K4-1\right)
\le
\frac{K\tilde\tau}{4}
+\frac{K\tilde\tau}{4}
=
\frac{K\tilde\tau}{2},
\end{aligned}
\]
a contradiction, since $K\tilde\tau>0$.
Consequently, with probability at least $1-\delta$,
$T(\widehat g_\tau)\le K\tilde\tau$, and in particular
\[
\mathcal E(\widehat g_\tau-g_0)
\le
K\tilde\tau
=
4A_0\,
\Lambda_0^{-(2k+2)/(2k+3)}
\left\{1+\operatorname{TV}(g_0^{(k)})\right\}.
\]
This is the claimed bound with $C_{\delta,A_0}=4A_0$.
The same event also gives
$\operatorname{TV}(\widehat g_\tau^{(k)})\le K$.

\begin{remark}
The argument above uses only that $\widehat g_\tau$ is a minimizer of
\cref{eq:general_tf_estimator}, and the bound is understood on the event
that a minimizer exists. For $k=0$ and $n\ge1$, the reduced objective in
\cref{eq:tv_discrete} is continuous and coercive, so a minimizer exists;
the event $n=0$ has probability $e^{-\Lambda_0}$.
\end{remark}

\subsection{Proof of \cref{lem:stoch}}
\label{proof:stoch}
The integral $
\frac{1}{\Lambda_0}
\int_A^B (g(t)-g_0(t))
\bigl(\d N(t)-\lambda_0(t) \d t\bigr)$ defines a
martingale process, allowing us to apply the
martingale concentration framework of
Theorem~8.13 of \citet{vandegeer2000empirical}. 
After representing the compensated Poisson integral through $q=\lceil\Lambda_0\rceil$ martingale increments and appropriately rescaling their sum, we obtain a concentration bound for quantities of the form
\[
\sqrt q\,|\bar Z_g-A_g|.
\]
In our setting, the stochastic term is
\[
\mathcal M(g)
=
\frac{1}{\Lambda_0}
\int_A^B (g(t)-g_0(t))\,
\bigl(\d N(t)-\lambda_0(t)\,\d t\bigr),
\]
which matches the scaling in Theorem~8.13
\citep{vandegeer2000empirical} with
\[
\sqrt q\,(\bar Z_g-A_g)
=
\sqrt{\Lambda_0}\,\mathcal M(g),
\]
With this choice, Theorem~8.13 provides a uniform
concentration inequality of the form
\[
\mathbb P\Big(
\sup_{g\in\mathcal G}
\sqrt{\Lambda_0}|\mathcal M(g)|
\ge a
\Big)
\le
C\exp\!\left(
-\frac{a^2}{C^2(C_1+1)R^2}
\right),
\]
provided that the Bernstein-type radius is
bounded by $R$ and the generalized bracketing
entropy integral is suitably controlled.
Fix $V\ge1$ and $R>0$, and consider $g\in\mathcal G_k(V,R)$,
so that the square-root normalized Kullback--Leibler radius satisfies
\begin{equation}
\label{eq:rho-def}
\bar\rho(g)
:=
\sqrt{\mathcal E(g-g_0)}
=
\left[
\int_A^B
\left\{
e^{g(t)-g_0(t)}
-1
-\bigl(g(t)-g_0(t)\bigr)
\right\}
f_0(t)\,\d t
\right]^{1/2}
\le R,
\end{equation}
and the $k$\th-order total variation satisfies
\[
V_k(g)
:=
1+\operatorname{TV}(g^{(k)})
+\operatorname{TV}(g_0^{(k)})
\le V.
\]
Both localization conditions are needed because
higher-order total variation does not control
polynomials of degree at most $k$, whose $k$\th\ weak
derivatives are constant and therefore have zero
total variation. As shown below, the KL localization
provides $L^1$ control of $g-g_0$, which, together
with the higher-order total variation bound,
yields a uniform envelope.

\paragraph{Uniform envelope.}
Let $h=g-g_0$ and $\Phi(x)=e^x-1-x$.
We show that
$
x^2\le2(1+|x|)\Phi(x), x\in\mathbb R.
$
If $x\ge0$, then
\[
\Phi(x)
=e^x-1-x =[e^s-s]_0^x =\int_0^x(e^s-1)\,\d s \ge\int_0^x s\,\d s =\frac{x^2}{2} \ge\frac{x^2}{2(1+x)},
\]
where the first inequality follows from
$e^s\ge1+s$, and the last follows from $1+x\ge1$.
If $x<0$, write $a=-x>0$. Then
\[
\Phi(x) =\Phi(-a)
=e^{-a}-1+a
=[s+e^{-s}]_0^a
=\int_0^a(1-e^{-s})\,\d s.
\]
For $0\le s\le a$, the inequality $e^s\ge1+s$
implies
$
e^{-s}\le\frac1{1+s},
$
and hence
\[
1-e^{-s}
\ge1-\frac1{1+s}
=\frac{s}{1+s}
\ge\frac{s}{1+a}.
\]
Therefore,
\[
\Phi(x) \ge\int_0^a\frac{s}{1+a}\,\d s
=\frac1{1+a}\left[\frac{s^2}{2}\right]_0^a\\
=\frac{a^2}{2(1+a)}
=\frac{x^2}{2(1+|x|)}.
\]
Combining the two cases and multiplying by
$2(1+|x|)>0$ gives
$
x^2\le2(1+|x|)\Phi(x) 
=2\Phi(x)+2|x|\Phi(x)$.
Subtracting \(2|x|\Phi(x)\) from both sides gives
\[
x^2-2|x|\Phi(x)\le2\Phi(x).
\]
Add \(\Phi(x)^2\) to both sides:
\[
\underbrace{x^2-2|x|\Phi(x)+\Phi(x)^2}_{(|x|-\Phi(x))^2}
\le2\Phi(x)+\Phi(x)^2.
\]
Thus,
\[
|x|
\le\Phi(x)+\sqrt{2\Phi(x)+\Phi(x)^2}
\le \sqrt{2\Phi(x)} + 2\Phi(x).
\]
Integrating the preceding pointwise inequality
against $f_0(t)\,\d t$ gives
\[
\|h\|_{L^1(f_0)} =\int_A^B|h|\,f_0(t)\,\mathrm dt
\le
\sqrt2\int_A^B\sqrt{\Phi(h(t))}\,f_0(t)\,\d t
+2\mathcal E(h).
\]
By Cauchy--Schwarz,
\[
\begin{aligned}
\int_A^B\sqrt{\Phi(h(t))}\,f_0(t)\,\d t
&=
\int_A^B
\sqrt{\Phi(h(t))f_0(t)}\sqrt{f_0(t)}\,\d t\\
&\le
\left(\int_A^B\Phi(h(t))f_0(t)\,\d t\right)^{1/2}
\left(\int_A^Bf_0(t)\,\d t\right)^{1/2}
=\sqrt{\mathcal E(h)},
\end{aligned}
\]
since $\int_A^Bf_0(t)\,\d t=1$.
Thus, the KL localization
$\bar\rho(g)=\sqrt{\mathcal E(h)}\le R$ implies
\[
\|h\|_{L^1(f_0)}
\le
\sqrt{2\mathcal E(h)}+2\mathcal E(h)
\le\sqrt2R+2R^2.
\]
Using $f_0\ge m>0$, $
m|h(t)|\le |h(t)|f_0(t)$, we obtain
\[
\|h\|_{L^1([A,B])}\le C(R+R^2).
\]
On the fixed interval $[A,B]$, the higher-order BV
norm equivalence and embedding theorem
\citep[Theorems~3.19 and~3.20]{BrediesHoller2019},
applied with derivative order $k+1$, give
\[
\|h\|_\infty
\le
C\left(
\|h\|_{L^1([A,B])}
+\operatorname{TV}(h^{(k)})
\right),
\]
where $C$ depends only on $k$ and $[A,B]$.
A related decomposition separating the polynomial
null space is used in the proof of
Theorem~10 of \citet{Mammen1997}.
Since
\[
\operatorname{TV}(h^{(k)})
\le
\operatorname{TV}(g^{(k)})
+
\operatorname{TV}(g_0^{(k)})
\le V_k(g)\le V,
\]
we conclude that
\[
\|g-g_0\|_\infty\le C(V+R+R^2).
\]
The $L^1$ term controls the polynomial null space,
while the higher-order total variation controls
the remaining variation.

To control the Bernstein radius in equation~(8.42)
of \citet{vandegeer2000empirical}, let
$q=\lceil\Lambda_0\rceil$, with $\Lambda_0\ge1$,
and partition $[A,B]$ into deterministic intervals
$I_1,\ldots,I_q$ satisfying
\[
\int_{I_i}\lambda_0(t)\,\d t
=
\frac{\Lambda_0}{q}\le1.
\]
Set $c=\sqrt{q/\Lambda_0}$ and define
\[
Z_{i,g}=c\int_{I_i}h(t)\,\d N(t),
\qquad h=g-g_0.
\]
Let $\mathcal F_i$ denote the process history
through the end of $I_i$.
The Bernstein radius is
\[
\widetilde\rho_{K_B}^2(Z_g)
=
\frac{2K_B^2}{q}
\sum_{i=1}^q
\mathbb E\left[
\Phi\!\left(\frac{|Z_{i,g}|}{K_B}\right)
\middle|\mathcal F_{i-1}
\right].
\]
Choose
\[
K_B\ge\max\{1,C(V+R+R^2)\},
\]
with $C$ sufficiently large that
$c\|h\|_\infty/K_B\le1$ uniformly over the
localized class.

For each interval, write
\[
u(t)=\frac{c|h(t)|}{K_B},
\qquad
A_i=\int_{I_i}(e^{u(t)}-1)\lambda_0(t)\,\d t,
\qquad
b_i=\int_{I_i}u(t)\lambda_0(t)\,\d t.
\]
Since $\Phi$ is increasing on $[0,\infty)$,
independent Poisson increments and the Poisson
exponential-moment formula give
\[
\mathbb E\left[
\Phi\!\left(\frac{|Z_{i,g}|}{K_B}\right)
\middle|\mathcal F_{i-1}
\right]
\le
\mathbb E\left[
\Phi\!\left(\int_{I_i}u(t)\,\d N(t)\right)
\right] 
=
\mathbb E\!\left[e^{\int_{I_i}u\,\mathrm dN}\right]
-1-\mathbb E\!\left[\int_{I_i}u\,\mathrm dN\right]
= e^{A_i}-1-b_i.
\]
Because $0\le u\le1$ and
$\int_{I_i}\lambda_0\le1$,
\[
A_i\le e-1,
\qquad
A_i-b_i
\le
\frac e2\int_{I_i}u(t)^2\lambda_0(t)\,\d t,
\]
and Cauchy--Schwarz yields
\[
A_i^2
\le
e^2\int_{I_i}u(t)^2\lambda_0(t)\,\d t.
\]
By Taylor's theorem, there exists $\xi_i\in[0,A_i]$
such that
\[
e^{A_i}=1+A_i+\frac12e^{\xi_i}A_i^2.
\]
Since $0\le\xi_i\le A_i\le e-1$,
\[
e^{A_i}-1-A_i
=
\frac12e^{\xi_i}A_i^2
\le
\frac12e^{e-1}A_i^2.
\]
Combining this with the preceding bounds on
$A_i^2$ and $A_i-b_i$ gives
\[
\begin{aligned}
e^{A_i}-1-b_i
&=(e^{A_i}-1-A_i)+(A_i-b_i)\\
&\le
\frac12e^{e-1}A_i^2
+\frac e2\int_{I_i}u(t)^2\lambda_0(t)\,\d t\\
&\le
\left(\frac12e^{e-1}e^2+\frac e2\right)
\int_{I_i}u(t)^2\lambda_0(t)\,\d t\\
&=
C\int_{I_i}u(t)^2\lambda_0(t)\,\d t\\
&=
\frac{Cc^2}{K_B^2}
\int_{I_i}h(t)^2\lambda_0(t)\,\d t,
\end{aligned}
\]
where $C=\frac12e^{e-1}e^2+\frac e2$ and the last
equality follows from $u(t)=c|h(t)|/K_B$.
Substituting into the Bernstein-radius definition,
and using $c^2=q/\Lambda_0$, gives
\[
\begin{aligned}
\widetilde\rho_{K_B}^2(Z_g)
&\le
\frac{2Cc^2}{q}
\int_A^B h(t)^2\lambda_0(t)\,\d t\\
&=
2C\|h\|_{L^2(f_0)}^2.
\end{aligned}
\]
Recall that $\Phi(x)=e^x-1-x$, 
$
x^2\le2(1+|x|)\Phi(x)$,
and the uniform envelope established above,
\[
\begin{aligned}
\widetilde\rho_{K_B}^2(Z_g)
&\le
2C\int_A^B h(t)^2f_0(t)\,\mathrm dt
\le
4C\int_A^B
(1+|h(t)|)\Phi(h(t))f_0(t)\,\mathrm dt\\
&\le
4C(1+\|h\|_\infty)
\int_A^B\Phi(h(t))f_0(t)\,\mathrm dt
=
4C(1+\|h\|_\infty)\mathcal E(h).
\end{aligned}
\]
Thus,
\[
\boxed{
\widetilde\rho_{K_B}(Z_g)
\le
R_B:= C\sqrt{1+V+R+R^2}\,R.
}
\]

\paragraph{Concentration conditions and confidence bound.}
Theorem~8.13 requires that the parameter $a$
must satisfy
\begin{align}
a
&\le
\frac{C_1\sqrt{q}R_B^2}{K_B},
\label{eq:stoch-cond1}\\
a
&\le 8\sqrt{q}R_B,
\label{eq:stoch-cond2}\\
a
&\ge
C_0\left(
\int_{a/(2^6\sqrt{q})}^{R_B}
\mathcal H_{B,K_B}^{1/2}
(u,R_B, F)\,\d u
\;\vee\;
R_B
\right),
\label{eq:stoch-cond3}\\
C_0^2
&\ge C^2(C_1+1).
\label{eq:stoch-cond4}
\end{align}
Here, $K_B$ denotes the Bernstein parameter,
$\mathcal H_{B,K_B}$ is the generalized Bernstein
bracketing entropy for the localized random vectors
$Z_g$, and $F$ is the event appearing in
Theorem~8.13.
Let $\delta\in(0,1)$. Solving
\[
C\exp\!\left(
-\frac{a^2}{C^2(C_1+1)R_B^2}
\right)\le\delta
\]
for $a$ gives
\[
a\ge
C\sqrt{C_1+1}\,R_B
\sqrt{\log\!\Big(\frac{C}{\delta}\Big)}.
\]
Thus, provided that $a$ satisfies this lower bound
together with \eqref{eq:stoch-cond1}--\eqref{eq:stoch-cond4},
Theorem~8.13 yields, with probability at least $1-\delta$,
\begin{equation}
\label{eq:basic-hp}
\sup_{g\in\mathcal G_k(V,R)}
\sqrt{\Lambda_0}|\mathcal M(g)|
\le a.
\end{equation}
We next bound the Bernstein bracketing entropy
and use the resulting bound to verify the
conditions on $a$.

\paragraph{Bracketing entropy.}
Let
\[
\mathcal H_{V,R}
=
\left\{
g-g_0:g\in\mathcal G_k(V,R)
\right\}.
\]
By the uniform envelope established above,
\[
\sup_{h\in\mathcal H_{V,R}}\|h\|_\infty
\le
M_{V,R}:=C(V+R+R^2).
\]
For $k=0$, the standard bracketing entropy bound
for bounded-variation functions gives
\[
\mathcal H_B
\bigl(\varepsilon,\mathcal H_{V,R},L^2(f_0)\bigr)
\lesssim
\frac{V+R+R^2}{\varepsilon}.
\]
For $k\ge1$, bounded variation of $h^{(k)}$,
together with the $L^1$ bound obtained from
KL localization, yields
\[
\|h\|_{B^{k+1}_{1,\infty}}
\le C(V+R+R^2),
\]
and we apply the bracketing entropy results of
\citet{NicklPotscher2007} to the corresponding
Besov class; the details are given below.

These ordinary $L^2(f_0)$ brackets yield generalized Bernstein
brackets for the random vectors $Z_g$.
First, since every $h\in\mathcal H_{V,R}$ satisfies
$\|h\|_\infty\le M_{V,R}$, each bracket $[h^L,h^U]$ may be truncated
to $[-M_{V,R},M_{V,R}]$ without increasing its width, so that the
bracket gap $\Delta=h^U-h^L$ satisfies $0\le\Delta\le2M_{V,R}$.
Second, because $\d N$ is a nonnegative measure,
$h^L\le h\le h^U$ implies
\[
c\int_{I_i}h^L(t)\,\d N(t)
\le
Z_{i,g}
\le
c\int_{I_i}h^U(t)\,\d N(t),
\qquad i=1,\ldots,q,
\]
so a bracket for the functions also gives a bracket
for their Poisson integrals.
Third, enlarging the constant in the choice of $K_B$ if necessary so
that $2cM_{V,R}\le K_B$, the exponential-moment argument above
applies with $|h|$ replaced by $\Delta$ and
bounds the Bernstein width of this bracket by a constant
multiple of $\|\Delta\|_{L^2(f_0)}$.
Thus, following the approach of Lemma~5.10 of
\citet{vandegeer2000empirical}, the same entropy
rate applies to the generalized Bernstein brackets,
up to a constant rescaling of the bracket width.

\paragraph{Establishing the Besov norm bound.}
For $k\ge1$, we consider the Besov space
$B^{k+1}_{1,\infty}([A,B])$, where $k+1$ denotes the
smoothness order, $1$ specifies the $L^1$ integrability
parameter, and $\infty$ corresponds to taking a supremum
over scales.
Let $\Delta_u h(t)=h(t+u)-h(t)$ denote the finite-difference
operator. Using the finite-difference characterization of
Besov spaces, the norm is equivalent, up to constants, to
\[
\|h\|_{B^{k+1}_{1,\infty}}
\asymp
\|h\|_{L^1}
+
\sup_{0<|u|\le u_0}
\frac{\|\Delta_u^{k+2}h\|_{L^1}}{|u|^{k+1}},
\]
where the finite differences are evaluated wherever their
arguments remain in $[A,B]$.

The first term controls the overall magnitude of $h$,
while the second measures its smoothness of order $k+1$.
The finite-difference order $k+2$ is chosen because it
must be strictly greater than the smoothness order $k+1$.
To control the second term, we use the standard
translation inequality for functions of bounded variation,
\[
\|\Delta_u v\|_{L^1}
\le |u|\operatorname{TV}(v).
\]
Applying the BV translation inequality to $h^{(k)}$,
and using the triangle inequality, we obtain
\begin{align}
    \|\Delta_u^2 h^{(k)}\|_{L^1}
    &=
    \|\Delta_u h^{(k)}(\cdot+u)
    - \Delta_u h^{(k)}(\cdot)\|_{L^1}\\
    &\le
    \|\Delta_u h^{(k)}(\cdot+u)\|_{L^1}
    +
    \|\Delta_u h^{(k)}\|_{L^1}\\
    &\le
    2|u|\operatorname{TV}(h^{(k)}).
\end{align}
Moreover, by the fundamental theorem of calculus,
\[
    \Delta_u h(t)
    =
    h(t+u)-h(t)
    =
    \int_0^u h'(t+s)\,ds.
\]
Applying the second-order finite-difference operator to both sides,
we obtain
\begin{align}
    \Delta_u^3 h(t)
    &=
    \Delta_u^2\bigl(\Delta_u h\bigr)(t)\\
    &=
    \int_0^u
    \bigl[
        h'(t+s+2u)
        -2h'(t+s+u)
        +h'(t+s)
    \bigr]\,ds\\
    &=
    \int_0^u \Delta_u^2 h'(t+s)\,ds.
\end{align}
Repeating this argument $k$ times gives
\[
    \Delta_u^{k+2}h(t)
    =
    \int_0^u \cdots \int_0^u
    \Delta_u^2 h^{(k)}
    (t+s_1+\cdots+s_k)
    \,ds_1\cdots ds_k.
\]
Taking the $L^1$ norm and applying the integral triangle
inequality and Tonelli's theorem, followed by a change of
variables, we obtain,
for $u>0$,
\begin{align}
    \|\Delta_u^{k+2}h\|_{L^1}
    &\le
    \int_0^u \cdots \int_0^u
    \left\|
        \Delta_u^2 h^{(k)}
        (\cdot+s_1+\cdots+s_k)
    \right\|_{L^1}
    \,ds_1\cdots ds_k\\
    &\le
    \int_0^u \cdots \int_0^u
    \|\Delta_u^2 h^{(k)}\|_{L^1}
    \,ds_1\cdots ds_k\\
    &=
    u^k\|\Delta_u^2 h^{(k)}\|_{L^1}.
\end{align}
The same bound holds for $u<0$, with $u^k$ replaced
by $|u|^k$.
Combining this with the BV translation inequality, we conclude that
\[
    \|\Delta_u^{k+2}h\|_{L^1}
    \le
    2|u|^{k+1}\operatorname{TV}(h^{(k)}).
\]
Consequently,
\[
\sup_{0<|u|\le u_0}
\frac{\|\Delta_u^{k+2}h\|_{L^1}}{|u|^{k+1}}
\le
2\operatorname{TV}(h^{(k)}).
\]
Thus, the bounded variation of $h^{(k)}$
controls the Besov smoothness component.

The remaining $L^1$ term is controlled by the
KL localization. As established above,
\[
\|h\|_{L^1([A,B])}
\le
C\left(
\sqrt{\mathcal E(h)}+\mathcal E(h)
\right).
\]
Combining this with the bound on the Besov
smoothness component, we obtain
\[
\|h\|_{B^{k+1}_{1,\infty}([A,B])}
\le
C\left(
\sqrt{\mathcal E(h)}
+\mathcal E(h)
+\operatorname{TV}(h^{(k)})
\right).
\]
Finally, the localization conditions
$\sqrt{\mathcal E(h)}\le R$ and
$\operatorname{TV}(h^{(k)})\le V$ imply
\begin{equation}
\label{eq:localized_besov_norm_bound}
\boxed{
\|h\|_{B^{k+1}_{1,\infty}([A,B])}
\le C(R+R^2+V).
}
\end{equation}
Thus, the localized higher-order TV class has a
uniformly bounded Besov norm, providing the
required connection to the Besov bracketing
entropy results.

By \eqref{eq:localized_besov_norm_bound},
the KL-localized class $\mathcal H_{V,R}$ is
contained in a ball of
$B^{k+1}_{1,\infty}([A,B])$
with radius $C(R+R^2+V)$.
Specifically, defining
\[
\mathcal B_{V,R}
=
\left\{
h\in B^{k+1}_{1,\infty}([A,B]):
\|h\|_{B^{k+1}_{1,\infty}}
\le C(R+R^2+V)
\right\},
\]
we have
\begin{equation}
\label{eq:besov_class_inclusion}
\mathcal H_{V,R}\subseteq\mathcal B_{V,R}.
\end{equation}

\paragraph{Bracketing entropy for the Besov class.}
By the class inclusion, any collection of $\varepsilon$-brackets covering
$\mathcal B_{V,R}$ also covers $\mathcal H_{V,R}$.
Therefore, by the monotonicity of bracketing entropy
under class inclusion,
\begin{equation}
\label{eq:bracketing_entropy_monotonicity}
    \mathcal H_B(
        \varepsilon,\mathcal H_{V,R},L^2(f_0)
    )
    \le
    \mathcal H_B(
        \varepsilon,\mathcal B_{V,R},L^2(f_0)
    ).
\end{equation}
Thus, it suffices to bound the bracketing entropy
of the containing Besov ball.

We now apply a bracketing entropy result for Besov classes.
Corollary~2(2) of \citet{NicklPotscher2007} provides
bracketing entropy bounds for norm-bounded subsets of
Besov spaces under suitable smoothness and measure
conditions.
We apply that result on a domain of dimension $d=1$ to the space
$B^{k+1}_{1,\infty}$, that is, with smoothness order $s=k+1$,
integrability index $p=1$, and a supremum over difference scales,
as established above. Bracket widths are measured in $L^2(\mu)$,
where $\mu$ has density $f_0$; this measure is finite since
$f_0$ is a probability density, and it gives the weighted
$L^2(f_0)$ norm used in our analysis.
The smoothness condition is
\[
    s-\frac{d}{p}>0.
\]
Substituting our parameters gives
\[
    s-\frac{d}{p}
    =
    (k+1)-1
    =
    k>0,
\]
which holds for every $k\ge1$.
Since $I=[A,B]$ is a bounded interval, we may
apply the bounded-domain version of the Besov
bracketing entropy bound, as discussed following
Corollary~2 of \citet{NicklPotscher2007}.
In particular, Corollary~2(2) gives the entropy
rate $\varepsilon^{-d/s}$ for a fixed norm-bounded
Besov class. With $d=1$ and $s=k+1$, this becomes
$\varepsilon^{-1/(k+1)}$.
Rescaling the bound to a Besov ball of radius
$M_{V,R}=C(V+R+R^2)$ yields
\begin{equation}
\label{eq:besov_ball_bracketing_bound}
    \mathcal H_B(
        \varepsilon,\mathcal B_{V,R},L^2(f_0)
    )
    \lesssim
    \left(
        \frac{M_{V,R}}{\varepsilon}
    \right)^{1/(k+1)}.
\end{equation}
Finally, combining
\eqref{eq:bracketing_entropy_monotonicity}
and \eqref{eq:besov_ball_bracketing_bound}, we obtain
\begin{equation}
\label{eq:higher_order_tv_bracketing_entropy}
    \boxed{
    \mathcal H_B(
        \varepsilon,\mathcal H_{V,R},L^2(f_0)
    )
    \lesssim
    \left(
        \frac{V+R+R^2}{\varepsilon}
    \right)^{1/(k+1)},
    \qquad k\ge1.
    }
\end{equation}
This establishes an ordinary $L^2(f_0)$ bracketing
entropy bound for the KL-localized higher-order TV class.
Moreover, the Besov embedding implies
\[
    \sup_{h\in\mathcal H_{V,R}}\|h\|_\infty
    \lesssim V+R+R^2.
\]
As described above, these brackets yield generalized
Bernstein brackets for the Poisson-integral increment
class, with a constant rescaling of the bracket width.

\paragraph{Stochastic error bound.}
For $k\ge1$, substituting the bracketing entropy bound
into \eqref{eq:stoch-cond3} gives
\begin{align}
\int_{a/(2^6\sqrt q)}^{R_B}
\mathcal H_{B,K_B}^{1/2}(u,R_B,F)\,\d u
&\lesssim
(V+R+R^2)^{1/(2k+2)}
\int_0^{R_B}u^{-1/(2k+2)}\,\d u\\
&\lesssim
(V+R+R^2)^{1/(2k+2)}
R_B^{(2k+1)/(2k+2)}.
\end{align}
Hence, choosing
\[
a\asymp
(V+R+R^2)^{1/(2k+2)}
R_B^{(2k+1)/(2k+2)}
\vee
R_B\sqrt{\log(C/\delta)},
\]
with sufficiently large constants, satisfies the
entropy and confidence-level requirements.
Here $C>1$, so the confidence term also controls
the lower requirement proportional to $R_B$.
Provided that
\[
a\le
\min\left\{
\frac{C_1\sqrt q\,R_B^2}{K_B},
8\sqrt q\,R_B
\right\},
\]
and $C_0$ satisfies \eqref{eq:stoch-cond4},
the conditions of Theorem~8.13 hold.

We now verify the two upper constraints.
Choose $K_B\asymp V+R+R^2$, as above, and write
$L=\log(C/\delta)$, with $C\ge e$.
Since
\[
R_B\asymp\sqrt{V+R+R^2}\,R,
\]
the chosen threshold satisfies
\[
\begin{aligned}
\frac{aK_B}{\sqrt q\,R_B^2}
&\lesssim
\frac1{\sqrt q}
\left(\frac{V+R+R^2}{R^2}\right)^{
(2k+3)/(4k+4)}
\vee
\sqrt{\frac{(V+R+R^2)L}{qR^2}},
\\
\frac{a}{\sqrt q\,R_B}
&\lesssim
\frac1{\sqrt q}
\left(\frac{V+R+R^2}{R^2}\right)^{
1/(4k+4)}
\vee
\sqrt{\frac Lq}.
\end{aligned}
\]
Take
\[
R\ge R_\ast
:=
\sqrt V\,\Lambda_0^{-(k+1)/(2k+3)}.
\]
For $\Lambda_0\ge1$, $R_\ast\le\sqrt V$.
Moreover,
\[
\frac{V+R+R^2}{R^2}
=
\frac V{R^2}+\frac1R+1
\]
is decreasing in $R$.
Its value at $R_\ast$ is bounded by
\[
C\Lambda_0^{(2k+2)/(2k+3)}.
\]

Choose $C_0=B\sqrt{C_1+1}$, where $B$ is a
sufficiently large fixed constant, and take $a$ to
be a sufficiently large fixed multiple of
\[
C_0\left[
(V+R+R^2)^{1/(2k+2)}
R_B^{(2k+1)/(2k+2)}
\vee R_B\sqrt L
\right].
\]
Using $q\asymp\Lambda_0$, we obtain
\[
\begin{aligned}
\frac{aK_B}{\sqrt q\,R_B^2}
&\le
C C_0
\left[
1\vee
\Lambda_0^{-1/[2(2k+3)]}\sqrt L
\right],
\\
\frac{a}{\sqrt q\,R_B}
&\le
C C_0
\left[
\Lambda_0^{-(k+1)/(2k+3)}
\vee
\sqrt{\frac L{\Lambda_0}}
\right],
\end{aligned}
\]
where $C$ is independent of $C_0$ and $C_1$.
Choose $C_1$ sufficiently large that
\[
CB\sqrt{C_1+1}\le C_1.
\]
For fixed $\delta$ and sufficiently large
$\Lambda_0$, the first ratio is then at most
$C_1$, and the second is at most $8$.
Thus,
\[
a\le
\min\left\{
\frac{C_1\sqrt q\,R_B^2}{K_B},
8\sqrt q\,R_B
\right\}.
\]
The choice of $B$ also ensures
\eqref{eq:stoch-cond4}, so all the concentration
conditions hold.
The lower threshold on $\Lambda_0$ required here depends on
$\delta$ only through $L$, and not on $V$ or $R$.

Therefore, for $R\ge R_\ast$ and such $\Lambda_0$, \eqref{eq:basic-hp} implies
\begin{equation}
\label{eq:stoch-higher-order}
\sup_{g\in\mathcal G_k(V,R)}
|\mathcal M(g)|
\lesssim
\frac{1}{\sqrt{\Lambda_0}}
\left[
(V+R+R^2)^{1/(2k+2)}
R_B^{(2k+1)/(2k+2)}
\vee
R_B\sqrt{\log(C/\delta)}
\right]
\end{equation}
with probability at least $1-\delta$.

For $k=0$, the standard bracketing entropy bound
for one-dimensional bounded-variation functions gives
\[
\mathcal H_B
\bigl(\varepsilon,\mathcal H_{V,R},L^2(f_0)\bigr)
\lesssim
\frac{V+R+R^2}{\varepsilon}.
\]
Consequently,
\begin{align}
\int_{a/(2^6\sqrt q)}^{R_B}
\mathcal H_{B,K_B}^{1/2}(u,R_B,F)\,\d u
&\lesssim
\int_0^{R_B}
\sqrt{\frac{V+R+R^2}{u}}\,\d u\\
&\asymp
\sqrt{(V+R+R^2)R_B}.
\end{align}
The verification of the concentration conditions is unchanged, so
the stochastic bound in \eqref{eq:stoch-higher-order}
also applies when $k=0$.

\paragraph{Conclusion.}
Let $V\ge1$ and $R_\ast(V)\le R\le\sqrt V$.
Since $V\ge1$, we have $R\le\sqrt V\le V$ and $R^2\le V$, so
\[
V\le V+R+R^2\le3V,
\qquad
R_B\asymp\sqrt V\,R.
\]
Substituting into \eqref{eq:stoch-higher-order} gives,
with probability at least $1-\delta$,
\[
\sup_{g\in\mathcal G_k(V,R)}
|\mathcal M(g)|
\lesssim
\frac{1}{\sqrt{\Lambda_0}}
\left[
V^{(2k+3)/(4k+4)}
R^{(2k+1)/(2k+2)}
\vee
\sqrt V\,R\sqrt{\log(C/\delta)}
\right].
\]
The ratio of the confidence contribution to the
entropy contribution is
\[
\frac{
\sqrt V\,R\sqrt{\log(C/\delta)}
}{
V^{(2k+3)/(4k+4)}
R^{(2k+1)/(2k+2)}
}
=
\left(\frac{R}{\sqrt V}\right)^{1/(2k+2)}
\sqrt{\log(C/\delta)}
\le
\sqrt{\log(C/\delta)}.
\]
Since $C\ge e$ and $\delta<1$, we also have $\sqrt{\log(C/\delta)}\ge1$.
Both contributions are therefore bounded by
$V^{(2k+3)/(4k+4)}R^{(2k+1)/(2k+2)}\sqrt{\log(C/\delta)}$,
which gives the bound stated in \cref{lem:stoch} with $c_2=C$ and a
suitable constant $c_1$. The threshold $\Lambda_\delta$ is the one
required for the verification of the concentration conditions above;
it depends on $\delta$ but not on $V$ or $R$.

\subsection{Proof of \cref{lem:Lambda0-as-n}}
\label{proof:Lambda0-as-n}
Since $n\sim\mathrm{Poisson}(\Lambda_0)$, Chernoff bounds yield the multiplicative tail
inequalities: for $\delta\in(0,1)$,
\[
\mathbb P\!\big(n\le (1-\delta)\Lambda_0\big)
\le
\left(\frac{e^{-\delta}}{(1-\delta)^{\,1-\delta}}\right)^{\Lambda_0},
\]
and for $\delta>0$,
\[
\mathbb P\!\big(n\ge (1+\delta)\Lambda_0\big)
\le
\left(\frac{e^{\delta}}{(1+\delta)^{\,1+\delta}}\right)^{\Lambda_0}.
\]
Taking $\delta=\tfrac12$ in the lower-tail bound gives
\[
\mathbb P\!\big(n\le \tfrac12\Lambda_0\big)
\le
\left(\frac{e^{-1/2}}{(1/2)^{1/2}}\right)^{\Lambda_0}
=
\left(\sqrt{\frac{2}{e}}\right)^{\Lambda_0}
=
\exp\!\Big(-\tfrac12(\log(e/2))\,\Lambda_0\Big).
\]
Taking $\delta=1$ in the upper-tail bound gives
\[
\mathbb P\!\big(n\ge 2\Lambda_0\big)
\le
\left(\frac{e}{2^2}\right)^{\Lambda_0}
=
\left(\frac{e}{4}\right)^{\Lambda_0}
=
\exp\!\big(-(2\log 2 -1)\Lambda_0\big).
\]
Let
\[
c := \min\!\left\{\,2\log 2 -1,\ \tfrac12\log(e/2)\right\} > 0.
\]
By the union bound,
\[
\mathbb P\!\left(\tfrac12\Lambda_0 \le n \le 2\Lambda_0\right)
\ge
1-\mathbb P\!\big(n\le \tfrac12\Lambda_0\big)-\mathbb P\!\big(n\ge 2\Lambda_0\big)
\ge
1-2e^{-c\Lambda_0}.
\]

\subsection{Proof of \cref{cor:bounded_tv_rate}}
\label{proof:bounded_tv_rate}
Apply \cref{thm:convergence} with $\delta/2$ in place of $\delta$, and let
$A_\delta$ denote the resulting threshold for the tuning constant.
For $\tau=A_0\Lambda_0^{1/(2k+3)}$ with fixed $A_0\ge A_\delta$,
the bounded-variation assumption
$\operatorname{TV}(g_0^{(k)})\le C$ gives, for
$\Lambda_0$ sufficiently large,
\[
\mathcal E(\widehat g_\tau-g_0)
\le
C_{\delta/2,A_0}(1+C)\Lambda_0^{-2(k+1)/(2k+3)}
\]
with probability at least $1-\delta/2$.
By \cref{lem:Lambda0-as-n}, for $\Lambda_0$ sufficiently large,
\[
\mathbb P\left(
\frac{1}{2}\Lambda_0\le n\le 2\Lambda_0
\right)
\ge
1-\delta/2.
\]
Therefore, by a union bound, both events hold simultaneously with probability
at least $1-\delta$.
On this event, $n\le2\Lambda_0$ implies
\[
\Lambda_0^{-2(k+1)/(2k+3)}
\le
\left(\frac{2}{n}\right)^{2(k+1)/(2k+3)},
\]
and hence
\[
\mathcal E(\widehat g_\tau-g_0)
\le
C_{\delta,A_0} n^{-2(k+1)/(2k+3)},
\qquad
C_{\delta,A_0}
:=
2^{2(k+1)/(2k+3)}C_{\delta/2,A_0}(1+C).
\]

\subsection{Proof of \cref{thm:lower-bound}}
\label{proof:lower-bound}
Write $\ell=B-A$ and $r_k=(2k+2)/(2k+3)$.
The proof constructs a finite family of log-intensities in
$\mathcal F_{\Lambda_0,k}(C,m)$ that are well separated in the loss but
whose Poisson-process laws are close in Kullback--Leibler divergence,
and then applies Fano's inequality.
Throughout, $P_g$ denotes the law of the Poisson process on $[A,B]$
with intensity $e^g$, and
$H^2(f_1,f_2):=\int_A^B(\sqrt{f_1(t)}-\sqrt{f_2(t)})^2\,\d t$
denotes the squared Hellinger distance between densities on $[A,B]$.

\paragraph{Reduction to density estimation.}
For $g$ with $\int_A^B e^{g(t)}\,\d t=\Lambda_0$, define the
normalized density $f_g=e^g/\Lambda_0$. If $g$ and $g_0$ both have
total intensity $\Lambda_0$, then
$e^{g-g_0}=f_g/f_{g_0}$, and hence
\[
\begin{aligned}
\mathcal E(g-g_0)
&=
\int_A^B
\left\{
e^{g-g_0}-1-(g-g_0)
\right\}f_{g_0}\,\d t\\
&=
\int_A^B
\left\{
f_g-f_{g_0}+f_{g_0}\log\frac{f_{g_0}}{f_g}
\right\}\,\d t
=
\operatorname{KL}(f_{g_0},f_g),
\end{aligned}
\]
where the last equality follows because
$f_g$ and $f_{g_0}$ both integrate to one.

An arbitrary estimator $\widetilde g$ need not have total intensity
$\Lambda_0$. Define
\[
r=\frac1{\Lambda_0}\int_A^B e^{\widetilde g(t)}\,\d t,
\qquad
\widetilde f(t)=\frac{e^{\widetilde g(t)}}{\Lambda_0r},
\]
whenever $r<\infty$. Then
\[
\mathcal E(\widetilde g-g_0)
=
\operatorname{KL}(f_{g_0},\widetilde f)
+r-1-\log r
\ge
\operatorname{KL}(f_{g_0},\widetilde f)
\ge
H^2(f_{g_0},\widetilde f),
\]
where the last step is the standard inequality
$\operatorname{KL}(f_1,f_2)
\ge2\{1-\int\sqrt{f_1f_2}\}=H^2(f_1,f_2)$,
which follows from $-\log x\ge1-x$.
If $r=\infty$, then, since $e^x-1-x\ge e^x/2-1$ for all $x$,
$\mathcal E(\widetilde g-g_0)\ge r/2-1=\infty$,
and any lower bound holds trivially.
Thus, it suffices to bound from below the squared Hellinger error
of an arbitrary density estimator $\widetilde f$.

\paragraph{Construction of the hypotheses.}
Fix a function $\varphi\in C^\infty(\mathbb R)$, supported in $[0,1]$
and not identically zero, with $\int_0^1\varphi(x)\,\d x=0$; for
example, the derivative of a smooth bump function supported in $[0,1]$.
Let $\gamma>0$ be a constant satisfying
\begin{equation}
\label{eq:lb-gamma}
\gamma\,\ell\,\|\varphi^{(k+1)}\|_{L^1}\le C,
\qquad
\gamma\,\ell^{k+1}\|\varphi\|_\infty
\le
\beta_0
:=
\min\left\{\frac12,\;\frac12\log\frac{1}{m\ell}\right\},
\end{equation}
where $\beta_0>0$ because $m<1/\ell$.
For an integer $J\ge8$, to be chosen below, let $h=\ell/J$ and
\[
\varphi_j(t)
=
\varphi\!\left(\frac{t-A-(j-1)h}{h}\right),
\qquad j=1,\ldots,J,
\]
so that $\varphi_1,\ldots,\varphi_J$ have disjoint supports in $[A,B]$.
For $\omega\in\{0,1\}^J$, define
\[
u_\omega(t)
=
\gamma h^{k+1}\sum_{j=1}^J\omega_j\varphi_j(t),
\qquad
Z_\omega=\int_A^B e^{u_\omega(t)}\,\d t,
\qquad
f_\omega=\frac{e^{u_\omega}}{Z_\omega},
\qquad
g_\omega=\log\Lambda_0+\log f_\omega.
\]
We verify that $g_\omega\in\mathcal F_{\Lambda_0,k}(C,m)$.
By construction, $\int_A^Be^{g_\omega(t)}\,\d t=\Lambda_0$.
Since $g_\omega$ and $u_\omega$ differ by a constant and
$u_\omega$ is smooth,
\[
\operatorname{TV}(g_\omega^{(k)})
=
\int_A^B|u_\omega^{(k+1)}(t)|\,\d t
=
\gamma h\,\|\varphi^{(k+1)}\|_{L^1}\sum_{j=1}^J\omega_j
\le
\gamma\ell\|\varphi^{(k+1)}\|_{L^1}
\le C,
\]
where we used
$\int_A^B|\varphi_j^{(k+1)}(t)|\,\d t=h^{-k}\|\varphi^{(k+1)}\|_{L^1}$
and $Jh=\ell$.
Moreover, $\|u_\omega\|_\infty\le\gamma h^{k+1}\|\varphi\|_\infty
\le\beta_0$, so $\ell e^{-\beta_0}\le Z_\omega\le\ell e^{\beta_0}$ and
\begin{equation}
\label{eq:lb-density-bounds}
m
\le
\frac{e^{-2\beta_0}}{\ell}
\le
f_\omega(t)
\le
\frac{e^{2\beta_0}}{\ell}
\le
\frac{e}{\ell}
=:M,
\qquad t\in[A,B].
\end{equation}
Hence, $e^{g_\omega}/\Lambda_0=f_\omega\ge m$, and
$g_\omega\in\mathcal F_{\Lambda_0,k}(C,m)$ for every $\omega$.

For $\omega,\omega'\in\{0,1\}^J$, write
$\rho(\omega,\omega')=\sum_{j=1}^J\mathbf 1\{\omega_j\ne\omega'_j\}$
for the Hamming distance and $v=u_\omega-u_{\omega'}$.
Because the $\varphi_j$ have disjoint supports and
$\int_0^1\varphi=0$,
\begin{equation}
\label{eq:lb-v}
\int_A^Bv(t)\,\d t=0,
\qquad
\|v\|_{L^2}^2
=
\gamma^2\|\varphi\|_{L^2}^2\,h^{2k+3}\rho(\omega,\omega').
\end{equation}
Furthermore,
$\log f_\omega-\log f_{\omega'}=v-c$, where
$c=\log Z_\omega-\log Z_{\omega'}$ is a constant, and therefore
\begin{equation}
\label{eq:lb-logdiff}
\|\log f_\omega-\log f_{\omega'}\|_{L^2}^2
=
\|v\|_{L^2}^2+\ell c^2.
\end{equation}

\paragraph{Separation.}
For $a,b\ge m$, we have
$|\sqrt a-\sqrt b|\ge(\sqrt m/2)|\log a-\log b|$.
Together with \cref{eq:lb-density-bounds,eq:lb-logdiff,eq:lb-v},
this gives
\begin{equation}
\label{eq:lb-separation}
H^2(f_\omega,f_{\omega'})
\ge
\frac m4\|\log f_\omega-\log f_{\omega'}\|_{L^2}^2
\ge
\frac m4\|v\|_{L^2}^2
=
\frac{m\gamma^2\|\varphi\|_{L^2}^2}{4}\,
h^{2k+3}\rho(\omega,\omega').
\end{equation}

\paragraph{Kullback--Leibler divergence between the hypotheses.}
For two Poisson processes on $[A,B]$ with intensities
$\lambda_1=\Lambda_0f_1$ and $\lambda_2=\Lambda_0f_2$, where $f_1$ and
$f_2$ are densities,
\[
\operatorname{KL}(P_{\log\lambda_1},P_{\log\lambda_2})
=
\int_A^B
\left\{
\lambda_1\log\frac{\lambda_1}{\lambda_2}
-\lambda_1+\lambda_2
\right\}\,\d t
=
\Lambda_0\operatorname{KL}(f_1,f_2).
\]
Thus, $\Lambda_0$ plays the role of the sample size in
density estimation, and no conditioning on the random
event count is required.
To bound $\operatorname{KL}(f_\omega,f_{\omega'})$, we first control
the constant $c$ in \cref{eq:lb-logdiff}. Since
$\|u_\omega\|_\infty,\|u_{\omega'}\|_\infty\le\beta_0$,
\[
|Z_\omega-Z_{\omega'}|
\le
e^{\beta_0}\int_A^B|v(t)|\,\d t
\le
e^{\beta_0}\sqrt\ell\,\|v\|_{L^2},
\qquad
|c|
\le
\frac{|Z_\omega-Z_{\omega'}|}{\min\{Z_\omega,Z_{\omega'}\}}
\le
\frac{e^{2\beta_0}}{\sqrt\ell}\|v\|_{L^2}.
\]
Hence, by \cref{eq:lb-logdiff} and $\beta_0\le1/2$,
$\|\log f_\omega-\log f_{\omega'}\|_{L^2}^2
\le(1+e^{4\beta_0})\|v\|_{L^2}^2\le9\|v\|_{L^2}^2$.
For $0<a,b\le M$, we have $|a-b|\le M|\log a-\log b|$.
Bounding the Kullback--Leibler divergence by the
$\chi^2$-divergence and using
\cref{eq:lb-density-bounds,eq:lb-v} gives
\[
\operatorname{KL}(f_\omega,f_{\omega'})
\le
\int_A^B\frac{(f_\omega-f_{\omega'})^2}{f_{\omega'}}\,\d t
\le
\frac{M^2}{m}
\|\log f_\omega-\log f_{\omega'}\|_{L^2}^2
\le
\frac{9M^2}{m}\|v\|_{L^2}^2
\le
\frac{9M^2\gamma^2\|\varphi\|_{L^2}^2}{m}\,h^{2k+3}J.
\]
Since $h^{2k+3}J=\ell h^{2k+2}$, we conclude that, for all
$\omega,\omega'\in\{0,1\}^J$,
\begin{equation}
\label{eq:lb-kl}
\operatorname{KL}(P_{g_\omega},P_{g_{\omega'}})
\le
c_{\mathrm{KL}}\,\Lambda_0h^{2k+2},
\qquad
c_{\mathrm{KL}}
:=
\frac{9M^2\gamma^2\|\varphi\|_{L^2}^2\,\ell}{m}.
\end{equation}

\paragraph{Packing and choice of $J$.}
By the Varshamov--Gilbert bound
\citep[Lemma~2.9]{Tsybakov2009}, for $J\ge8$ there exists
$\Omega\subseteq\{0,1\}^J$ with
\[
\log|\Omega|\ge\frac{J\log2}{8},
\qquad
\rho(\omega,\omega')\ge\frac J8
\quad\text{for all distinct }\omega,\omega'\in\Omega.
\]
By \cref{eq:lb-separation}, for distinct $\omega,\omega'\in\Omega$,
\begin{equation}
\label{eq:lb-eta}
H^2(f_\omega,f_{\omega'})
\ge
\eta^2
:=
c_H\,h^{2k+2},
\qquad
c_H:=\frac{m\gamma^2\|\varphi\|_{L^2}^2\,\ell}{32}.
\end{equation}
Now choose
\[
J
=
\left\lceil
\max\left\{
32,\;
\left(
\frac{32\,c_{\mathrm{KL}}\,\ell^{2k+2}\Lambda_0}{\log2}
\right)^{1/(2k+3)}
\right\}
\right\rceil.
\]
Then $J\ge32$ gives $\log2\le J\log2/32$, and, since
$h=\ell/J$, the second term in the maximum gives
$c_{\mathrm{KL}}\Lambda_0h^{2k+2}
=c_{\mathrm{KL}}\Lambda_0\ell^{2k+2}J^{-(2k+2)}
\le J\log2/32$.
Combining these with \cref{eq:lb-kl},
\begin{equation}
\label{eq:lb-fano-cond}
\max_{\omega,\omega'\in\Omega}
\operatorname{KL}(P_{g_\omega},P_{g_{\omega'}})
+\log2
\le
\frac{J\log2}{16}
\le
\frac12\log|\Omega|.
\end{equation}
Moreover, for $\Lambda_0$ sufficiently large the second term in the
maximum exceeds $32$, so that
$J\le2(32\,c_{\mathrm{KL}}\ell^{2k+2}\Lambda_0/\log2)^{1/(2k+3)}$,
and therefore
\begin{equation}
\label{eq:lb-eta-rate}
\eta^2
=
c_H\,\ell^{2k+2}J^{-(2k+2)}
\ge
4c_0\,\Lambda_0^{-(2k+2)/(2k+3)},
\qquad
c_0
:=
\frac{c_H\,\ell^{2k+2}}{4}
\left(
\frac{\log2}{2^{2k+8}\,c_{\mathrm{KL}}\,\ell^{2k+2}}
\right)^{(2k+2)/(2k+3)}.
\end{equation}
The constant $c_0$ depends only on $k$, $C$, $m$, and $[A,B]$
(through $\gamma$, $\ell$, and the fixed function $\varphi$).

\paragraph{Fano's inequality.}
Let $\widetilde g$ be an arbitrary estimator with normalized density
$\widetilde f$, and define the test
\[
\widehat\omega
\in
\argmin_{\omega\in\Omega}H(f_\omega,\widetilde f).
\]
If $\widehat\omega\ne\omega$, then by the triangle inequality and
\cref{eq:lb-eta},
\[
\eta
\le
H(f_\omega,f_{\widehat\omega})
\le
H(f_\omega,\widetilde f)+H(\widetilde f,f_{\widehat\omega})
\le
2H(f_\omega,\widetilde f),
\]
so that, by the reduction above,
$\mathcal E(\widetilde g-g_\omega)\ge H^2(f_\omega,\widetilde f)
\ge\eta^2/4$.
Fano's inequality \citep[Section~2.7]{Tsybakov2009}, applied to the
uniform prior on $\Omega$ and combined with the bound of the mutual
information by the maximal pairwise Kullback--Leibler divergence,
gives, by \cref{eq:lb-fano-cond},
\[
\max_{\omega\in\Omega}
P_{g_\omega}(\widehat\omega\ne\omega)
\ge
1-
\frac{
\max_{\omega,\omega'\in\Omega}
\operatorname{KL}(P_{g_\omega},P_{g_{\omega'}})
+\log2
}{\log|\Omega|}
\ge
\frac12.
\]
Consequently, by \cref{eq:lb-eta-rate}, for $\Lambda_0$ sufficiently
large,
\[
\sup_{g_0\in\mathcal F_{\Lambda_0,k}(C,m)}
P_{g_0}\left(
\mathcal E(\widetilde g-g_0)
\ge
c_0\Lambda_0^{-(2k+2)/(2k+3)}
\right)
\ge
\max_{\omega\in\Omega}
P_{g_\omega}\left(
\mathcal E(\widetilde g-g_\omega)\ge\frac{\eta^2}{4}
\right)
\ge
\frac12.
\]
Since $\widetilde g$ was arbitrary, this proves the first claim.
The second follows from Markov's inequality:
$\mathbb E_{g_0}[\mathcal E(\widetilde g-g_0)]
\ge
c_0\Lambda_0^{-r_k}\,
P_{g_0}(\mathcal E(\widetilde g-g_0)\ge c_0\Lambda_0^{-r_k})$.

\begin{remark}
The exponent $(2k+2)/(2k+3)$ agrees with the entropy-based
characterization of minimax rates of \citet{YangBarron1999}, under
which a density class with $L^2$ metric entropy of order
$\epsilon^{-1/(k+1)}$, such as a Sobolev ball of smoothness $k+1$,
has minimax Kullback--Leibler risk of order
$n^{-(2k+2)/(2k+3)}$ from $n$ independent observations.
The argument above instead uses an explicit local packing, which
makes the adaptation to the Poisson-process observation model,
where $\Lambda_0$ replaces $n$, direct.
\end{remark}

\subsection{ISE cross-validation criteria}
\label{app:cv_ise}

Unlike the NLL criterion, which evaluates the fitted intensity 
on its original scale, the ISE criterion considered here is 
based on normalized intensity estimates. Specifically, each 
fitted intensity is divided by the corresponding observed event 
count. Consequently, the criterion primarily evaluates the shape 
of the estimated intensity functions rather than their overall 
firing-rate scale. For a target normalized intensity function $f$ and its estimate 
$\widetilde{\lambda}$, the ISE is defined as
\begin{align}
\operatorname{ISE}(\widetilde{\lambda},f)
&=
\int_A^B
\left\{\widetilde{\lambda}(t)-f(t)\right\}^2
\,\mathrm{d}t \nonumber\\
&=
\int_A^B \widetilde{\lambda}^2(t)\,\mathrm{d}t
-
2\int_A^B \widetilde{\lambda}(t)f(t)\,\mathrm{d}t
+
\int_A^B f^2(t)\,\mathrm{d}t.
\end{align}

Since the last term does not depend on the regularization 
parameter, it can be omitted when comparing competing estimates. 
The second term, which involves the unknown target function, 
is approximated using held-out events. For a given full-data normalized intensity estimate $\lambda$, 
a training normalized intensity estimate $\lambda_{-}$, and a finite validation set
$V$ of held-out observed event times, define the ISE-based 
cross-validation loss as
\begin{equation}
\label{eq:cv_ise_loss}
\mathcal{L}_{\mathrm{ISE}}
(\lambda,\lambda_{-};V)
=
\int_A^B \lambda^2(t)\,\mathrm{d}t
-
\frac{2}{|V|}
\sum_{t\in V}\lambda_{-}(t),
\end{equation}
where $|V|>0$ denotes the number of events in $V$.

For across-trial CV (leave-one-trial-out CV), consider $J\ge2$ independent realizations of the process
$\{N_j\}_{j=1}^J$ observed over $[A,B]$, where
$N_j=\{t_{j1},\ldots,t_{jn_j}\}$ and $n_j=|N_j|>0$.
For a given regularization parameter $\tau$, define the 
normalized trial-specific intensity estimate as
\begin{equation}
\label{eq:cv_ise_trial_normalized}
\widetilde{\lambda}^{(\tau)}(t;N_j)
=
\frac{\widehat{\lambda}^{(\tau)}(t;N_j)}{n_j},
\qquad j=1,\ldots,J.
\end{equation}

The full-data average normalized intensity estimate is defined as
\begin{equation}
\label{eq:cv_ise_trial_full}
\overline{\widetilde{\lambda}}^{(\tau)}(t)
=
\frac{1}{J}
\sum_{j=1}^{J}
\widetilde{\lambda}^{(\tau)}(t;N_j).
\end{equation}

The training normalized intensity associated with holding out 
trial $j$ under across-trial CV is defined as
\begin{equation}
\label{eq:cv_ise_trial_training}
\overline{\widetilde{\lambda}}_{-j}^{(\tau)}(t)
=
\frac{1}{J-1}
\sum_{\substack{k=1\\k\neq j}}^{J}
\widetilde{\lambda}^{(\tau)}(t;N_k).
\end{equation}

The corresponding trial-level cross-validation criterion is
\begin{align}
\label{eq:cv_ise_trial_criterion}
\operatorname{CV}_{\mathrm{trial},\mathrm{ISE}}(\tau)
&=
\frac{1}{J}
\sum_{j=1}^{J}
\mathcal{L}_{\mathrm{ISE}}
\left(
\overline{\widetilde{\lambda}}^{(\tau)},
\overline{\widetilde{\lambda}}_{-j}^{(\tau)};
N_j
\right)
\nonumber\\
&=
\int_A^B
\left\{
\overline{\widetilde{\lambda}}^{(\tau)}(t)
\right\}^{2}
\,\mathrm{d}t
-
\frac{2}{J}
\sum_{j=1}^{J}
\frac{1}{n_j}
\sum_{i=1}^{n_j}
\overline{\widetilde{\lambda}}_{-j}^{(\tau)}(t_{ji}).
\end{align}

For within-trial CV (leave-one-event-out CV), consider a realization
$N=\{t_1,\ldots,t_n\}$ with $n\geq 2$. The full-data 
normalized intensity estimate is defined as
\begin{equation}
\label{eq:cv_ise_event_full}
\widetilde{\lambda}^{(\tau)}(t)
=
\frac{\widehat{\lambda}^{(\tau)}(t;N)}{n}.
\end{equation}

The training normalized intensity associated with holding 
out event $t_i$ is defined as
\begin{equation}
\label{eq:cv_ise_event_training}
\widetilde{\lambda}_{-i}^{(\tau)}(t)
=
\frac{
\widehat{\lambda}^{(\tau)}
\bigl(t;N\setminus\{t_i\}\bigr)
}{n-1}.
\end{equation}

The corresponding event-level cross-validation criterion is
\begin{align}
\label{eq:cv_ise_event_criterion}
\operatorname{CV}_{\mathrm{event},\mathrm{ISE}}(\tau)
&=
\frac{1}{n}
\sum_{i=1}^{n}
\mathcal{L}_{\mathrm{ISE}}
\left(
\widetilde{\lambda}^{(\tau)},
\widetilde{\lambda}_{-i}^{(\tau)};
\{t_i\}
\right)
\nonumber\\
&=
\int_A^B
\left\{
\widetilde{\lambda}^{(\tau)}(t)
\right\}^{2}
\,\mathrm{d}t
-
\frac{2}{n}
\sum_{i=1}^{n}
\widetilde{\lambda}_{-i}^{(\tau)}(t_i).
\end{align}

Let $\ell\in\{\mathrm{trial},\mathrm{event}\}$ denote the level 
at which CV is performed, and let
$\mathcal{T}=\{\tau_1,\ldots,\tau_Q\}$ denote the set of 
candidate regularization parameters. The corresponding 
regularization parameter is selected according to
\begin{equation}
\label{eq:cv_ise_tau_selection}
\widehat{\tau}_{\ell,\mathrm{ISE}}
=
\underset{\tau\in\mathcal{T}}{\arg\min}
\operatorname{CV}_{\ell,\mathrm{ISE}}(\tau).
\end{equation}

The complete ISE-based CV procedures for across-trial
and within-trial LOOCV are summarized in
\cref{alg:cv_tvpp_ise_trial,alg:cv_tvpp_ise_event},
respectively.

\begin{algorithm}[tb]
\caption{Trial-level LOOCV using ISE}
\label{alg:cv_tvpp_ise_trial}
\begin{algorithmic}[1]

\Require Realizations $\{N_j\}_{j=1}^J$ on $[A,B]$,
with $J\ge2$ and $n_j=|N_j|>0$, and candidate parameters
$\mathcal T=\{\tau_1,\ldots,\tau_Q\}$.

\For{$q=1,\ldots,Q$}
    \State Fit and normalize the trial-specific estimates
    $\widetilde\lambda^{(\tau_q)}(t;N_j)$
    using \cref{eq:cv_ise_trial_normalized}
    for each trial $j=1,\ldots,J$.

    \State Construct the full-data average
    $\overline{\widetilde\lambda}^{(\tau_q)}$
    using \cref{eq:cv_ise_trial_full}.

    \For{$j=1,\ldots,J$}
        \State Construct
        $\overline{\widetilde\lambda}_{-j}^{(\tau_q)}$
        using \cref{eq:cv_ise_trial_training}.
        \State Evaluate
        $L_j^{(q)}\gets
        \mathcal L_{\mathrm{ISE}}\left(
        \overline{\widetilde\lambda}^{(\tau_q)},
        \overline{\widetilde\lambda}_{-j}^{(\tau_q)};N_j
        \right)$.
    \EndFor

    \State $\operatorname{CV}_{\mathrm{trial},\mathrm{ISE}}(\tau_q)
    \gets J^{-1}\sum_{j=1}^J L_j^{(q)}$.
\EndFor

\State \Return $\widehat\tau_{\mathrm{trial},\mathrm{ISE}}$
selected using \cref{eq:cv_ise_tau_selection}.

\end{algorithmic}
\end{algorithm}

\begin{algorithm}[tb]
\caption{Event-level LOOCV using ISE}
\label{alg:cv_tvpp_ise_event}
\begin{algorithmic}[1]

\Require A realization $N=\{t_1,\ldots,t_n\}$ on $[A,B]$,
with $n\ge2$, and candidate parameters
$\mathcal T=\{\tau_1,\ldots,\tau_Q\}$.

\For{$q=1,\ldots,Q$}
    \State Fit and normalize the full-data estimate
    $\widetilde\lambda^{(\tau_q)}$
    using \cref{eq:cv_ise_event_full}.

    \For{$i=1,\ldots,n$}
        \State Fit and normalize
        $\widetilde\lambda_{-i}^{(\tau_q)}$
        after removing $t_i$, using
        \cref{eq:cv_ise_event_training}.
        \State Evaluate
        $L_i^{(q)}\gets
        \mathcal L_{\mathrm{ISE}}\left(
        \widetilde\lambda^{(\tau_q)},
        \widetilde\lambda_{-i}^{(\tau_q)};\{t_i\}
        \right)$.
    \EndFor

    \State $\operatorname{CV}_{\mathrm{event},\mathrm{ISE}}(\tau_q)
    \gets n^{-1}\sum_{i=1}^n L_i^{(q)}$.
\EndFor

\State \Return $\widehat\tau_{\mathrm{event},\mathrm{ISE}}$
selected using \cref{eq:cv_ise_tau_selection}.

\end{algorithmic}
\end{algorithm}

Both trial-level and event-level cross-validation can be 
extended to $K$-fold cross-validation by replacing each 
held-out trial or event with a held-out fold. For event-level 
CV, the training intensity is then normalized by the number 
of events remaining in the training set. The full-data 
normalized intensity estimate is retained in the integrated 
squared term, while each held-out event is evaluated using 
the corresponding training normalized intensity estimate. 
For trial-level CV, the validation contributions are averaged 
across trials, whereas for event-level CV, they are averaged 
across events.
\FloatBarrier

\section{Additional simulation and application details}

\subsection{Simulation design and cross-validation results}
\label{app:simulation_fits}
For correctly specified models, we simulate inhomogeneous Poisson
processes on $[0,300]$ using inverse-transform sampling.
Two intensity structures are considered: a piecewise-constant
function with abrupt changes and a nonlinear function with
continuous variation.

\begin{figure}[tb]
  \centering
    \includegraphics[width=0.5\textwidth]{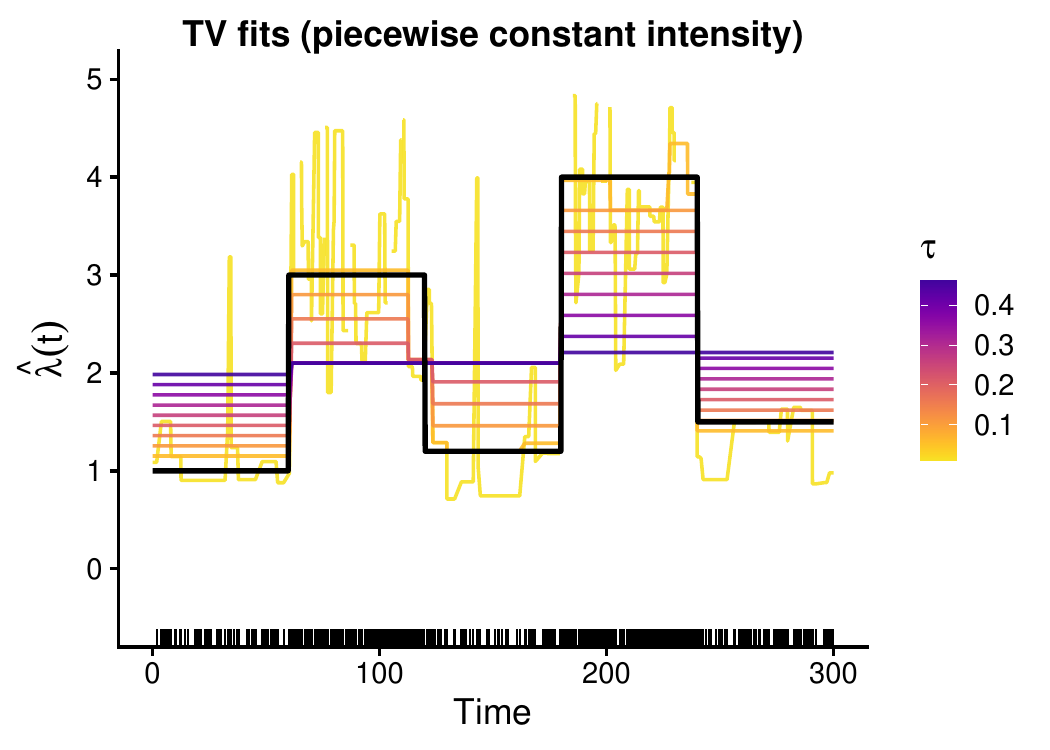}
    \includegraphics[width=0.3\textwidth]{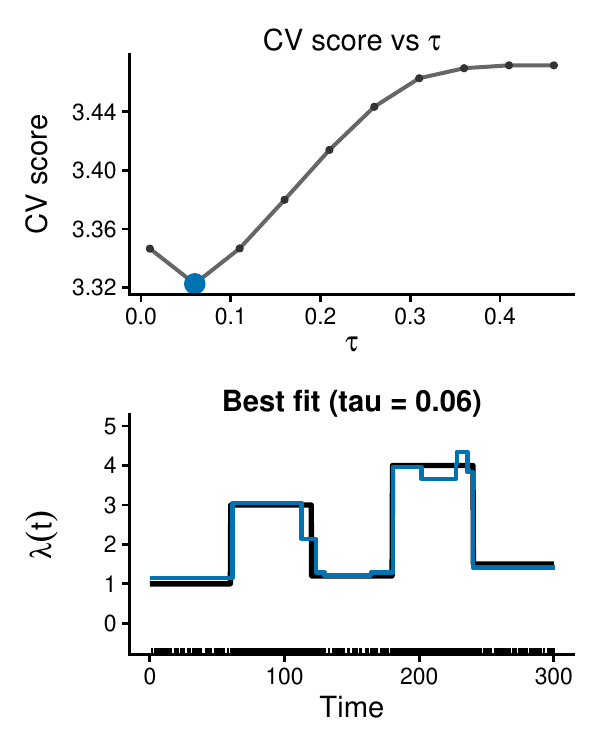}\\
    \includegraphics[width=0.5\textwidth]{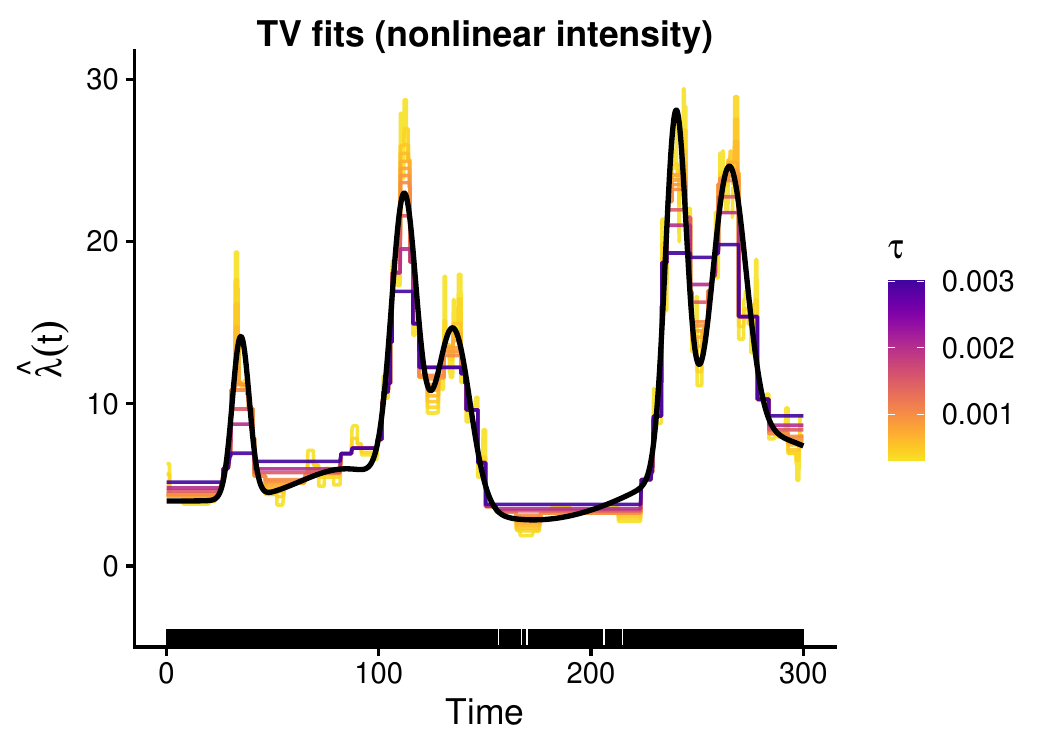}
    \includegraphics[width=0.3\textwidth]{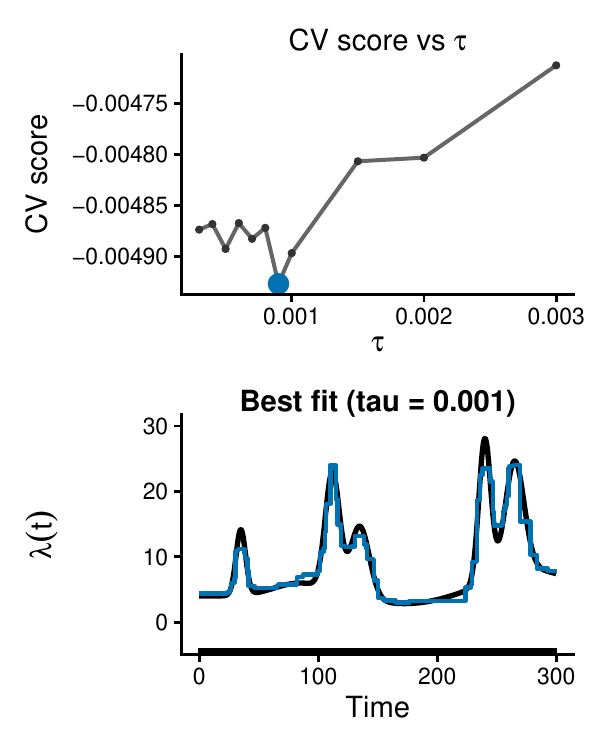}
  \caption{TV denoising results for the piecewise-constant and nonlinear intensity functions.
  The left column shows estimated intensity functions for multiple regularization parameters~$\tau$.
  In the right column, corresponding CV scores across values of~$\tau$,
  and the best-fit estimated intensity compared with the true intensity, are shown.}
  \label{fig:tv_results}
\end{figure}

Complementing \Cref{fig:teaser_fits}, \Cref{fig:tv_results}
shows additional fitted intensities for both settings across
different regularization parameters, together with the
corresponding cross-validation curves.
The TV estimate effectively balances bias and
variance as the regularization parameter~$\tau$ varies. For small~$\tau$, the
estimates follow the local fluctuations of the events closely, leading to
noisy, overfit reconstructions. As~$\tau$ increases, the estimates become
progressively smoother. The CV curve exhibits a clear minimum, identifying
a regularization level that achieves a balance between
fidelity and smoothness. 

Since each simulation is a single realization of an inhomogeneous
Poisson process, the observed event pattern is subject to substantial
sampling variability. As a result, the estimated intensity may deviate
from the true intensity even when the model is correctly specified,
especially over short intervals or near sharp peaks. TV regularization
can further smooth or attenuate these local features.

\subsection{Estimation accuracy and error analysis}
\label{app:mse_constant}

We evaluate estimation accuracy under both piecewise-constant
and nonlinear intensity settings, using 30 independent
realizations for each. Since the proposed method estimates
the log-intensity $g(t)=\log\lambda(t)$, accuracy is measured
by the mean squared error
\[
\operatorname{MSE}
=
\frac{1}{|\mathcal G|}
\sum_{t\in\mathcal G}
\left\{
\log \widehat{\lambda}(t)
-
\log \lambda_0(t)
\right\}^{2},
\]
where $\mathcal G$ is a fine evaluation grid.

\begin{figure}[tb]
  \centering
  \includegraphics[width=0.8\textwidth]{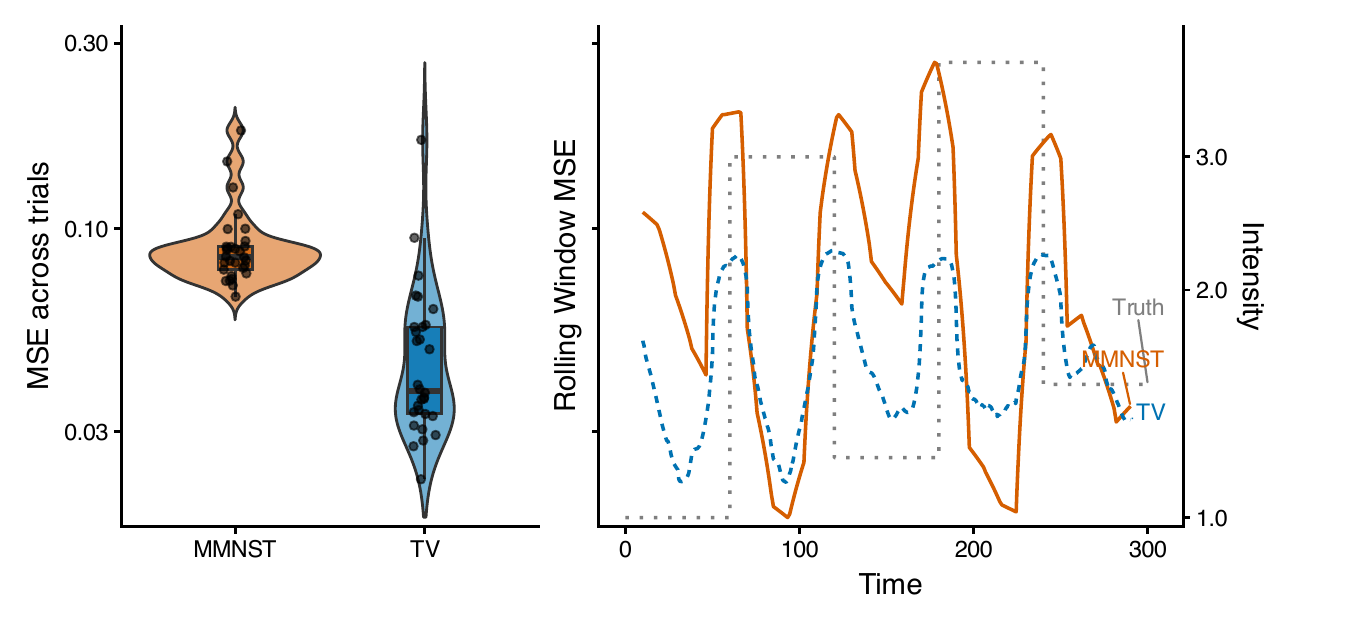}\\
  \includegraphics[width=0.8\textwidth]{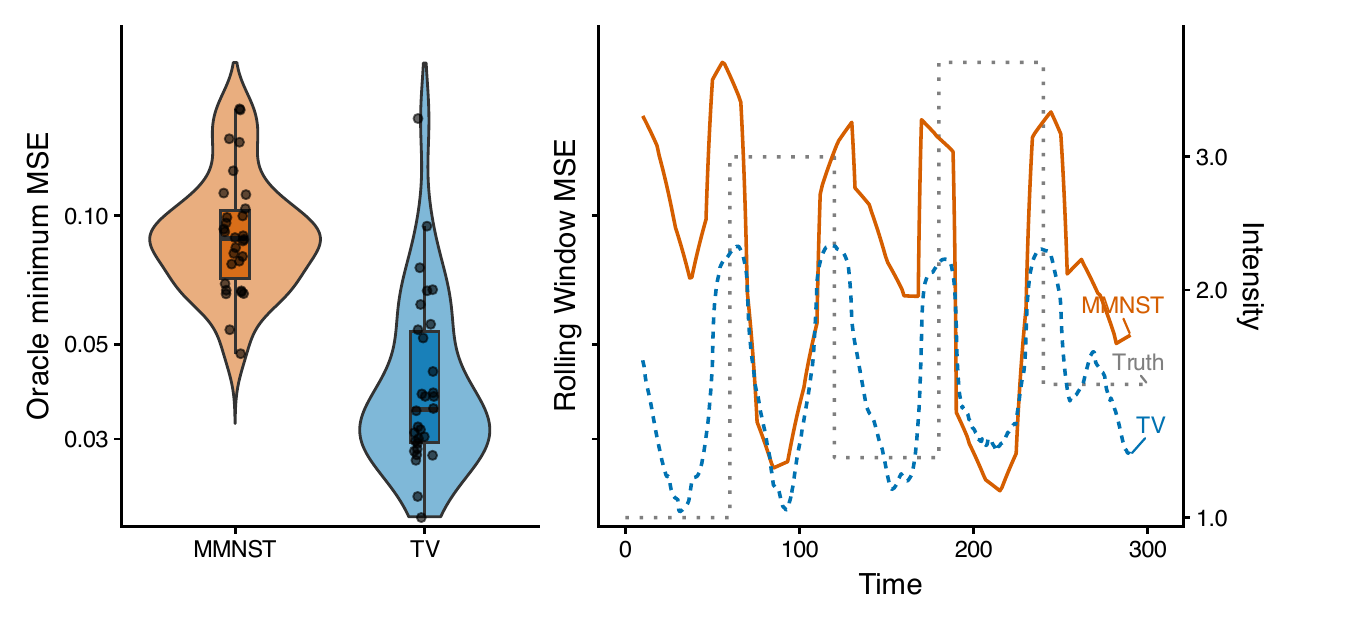}
  \caption{Mean squared log-intensity error for TV and MMNST
  under the piecewise-constant intensity setting across
  30 simulated realizations. The top panel shows
  cross-validation results, while the bottom panel
  shows oracle results. Both panels include overall
  MSE distributions and rolling-window MSE with
  window width 20.}
  \label{fig:mse_constant_appendix}
\end{figure}

We compare TV and MMNST under cross-validation (CV)
and oracle tuning.
For CV, the regularization parameter is selected
separately for each trial by leaving out spikes
and evaluating the held-out negative log-likelihood.
Alongside the overall MSE distributions, rolling-window
MSE with window width 20 shows how estimation error
varies over time.
\Cref{fig:mse_constant_appendix} presents results for
the piecewise-constant intensity, complementing the
nonlinear-intensity results in \Cref{fig:mse_nonlinear}.

\subsection{Computational comparison and MMNST resolution}
\label{app:scaled_intensities}

To compare computational efficiency, we simulate point processes
with intensities $\lambda_C(t)=C\lambda_0(t)$ on $[0,300]$,
where $\lambda_0$ is the baseline nonlinear intensity and
$C\in\{1,1.5,2,\ldots,6\}$. This scaling increases the expected
event count while preserving the relative intensity structure.

\begin{figure}[tb]
  \centering
  \includegraphics[width=0.85\textwidth]{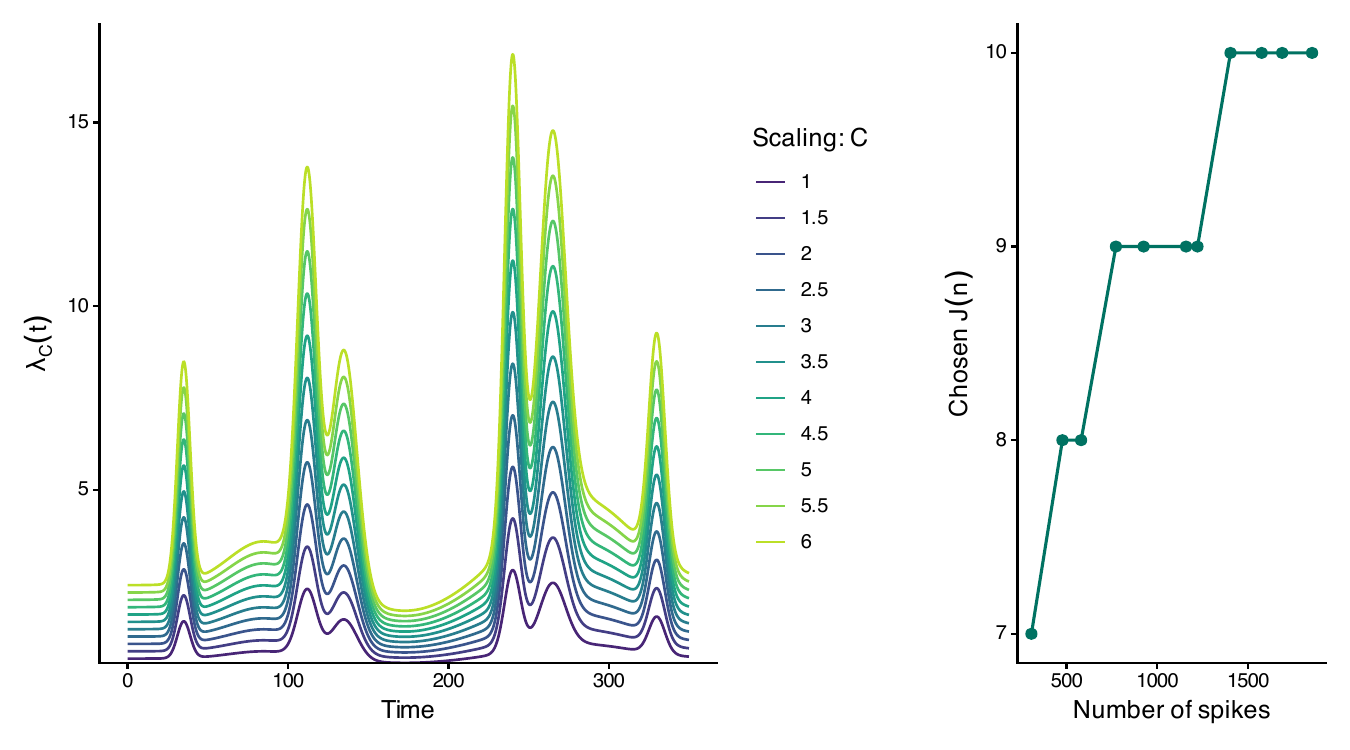}
  \caption{Left: Multiplicatively scaled intensity functions
  for different values of $C$. Right: Dyadic resolution
  $\mathcal J(n)$ selected according to the baseline scaling rule.}
  \label{fig:scaled-intensities}
\end{figure}

For MMNST, the computational cost depends on the dyadic
resolution $\mathcal J$, corresponding to $2^\mathcal J$ finest-scale bins.
Using 30 baseline realizations at $C=1$, we select the
resolution $\mathcal J_0$ and penalty parameter
$\lambda_{\mathrm{MMNST}}$ by cross-validation.
For an observed event count $n$, we then set
\[
\mathcal J(n)=\left\lceil \mathcal J_0+\log_2(n/n_0)\right\rceil,
\]
where $n_0$ is the average event count across baseline
realizations. This choice allows the number of finest-scale
bins to grow approximately proportionally to $n$.
The scaled intensity functions and the corresponding
dyadic resolutions are illustrated in
\Cref{fig:scaled-intensities}.

Both methods are evaluated on the same simulated event
sequences, with MMNST using the baseline-selected penalty
and resolution $\mathcal J(n)$.
For TV, we use a fixed penalty $\tau=1$, as preliminary
simulation studies indicated that its runtime was not
sensitive to the choice of $\tau$.

\subsection{Model misspecification}
\label{app:misspecification}

We examine the behavior of the proposed estimator under three
forms of model misspecification: inverse Gaussian (IG) renewal,
Gamma Cox, and Hawkes processes. All three simulations use
the piecewise-constant reference intensity $\lambda_0(t)$
on $[0,300]$. The estimator is fitted using the Poisson
working likelihood and TV regularization, with the
regularization parameter selected by five-fold
cross-validation using the integrated squared error (ISE)
criterion.

\paragraph{Inverse Gaussian renewal process.}
We generate an inhomogeneous renewal process by transforming
time according to the cumulative reference intensity
\[
\Lambda_0(t)=\int_0^t\lambda_0(s)\,\d s.
\]
On the transformed time scale, successive waiting times are
independently generated from an inverse Gaussian distribution
with mean $1$ and shape parameter $5$. The cumulative event
times are then mapped back to the original time scale through
the inverse of $\Lambda_0(t)$, approximated numerically.

\begin{figure}[tb]
  \centering
  \includegraphics[width=0.6\textwidth]{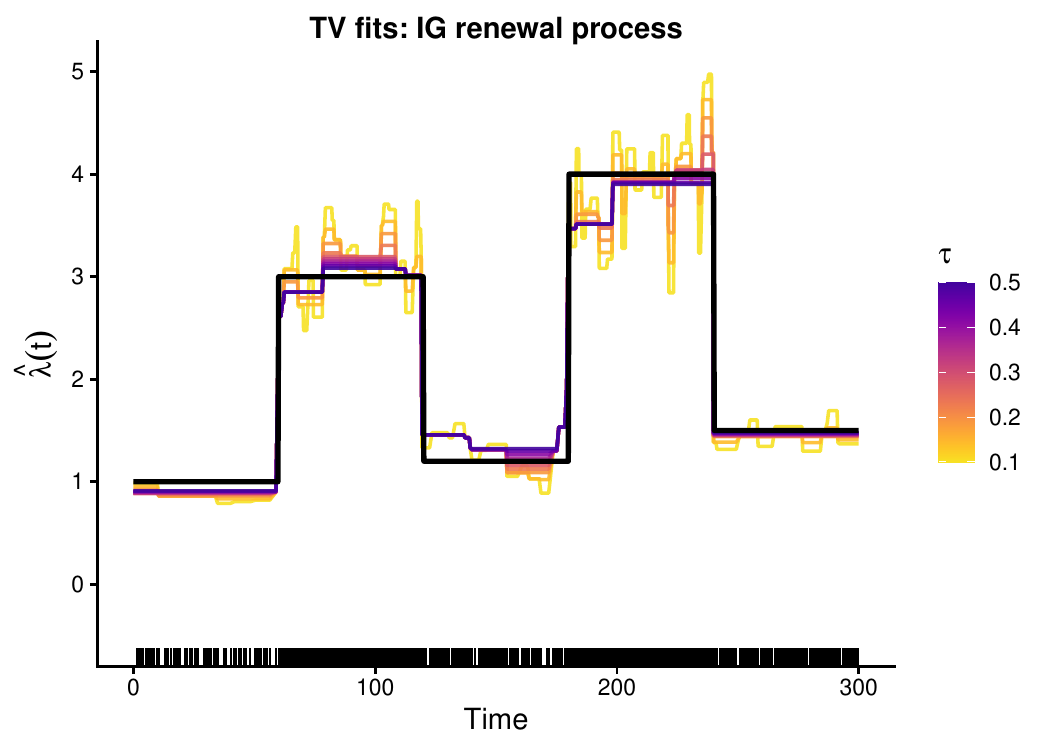}
  \includegraphics[width=0.3\textwidth]{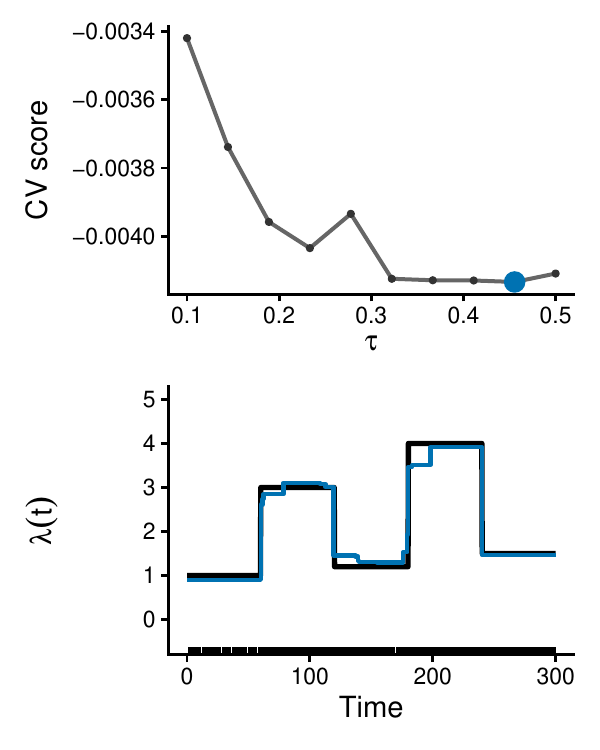}
  \caption{TV estimation under IG renewal-process
  misspecification. Left: fitted intensities across
  regularization parameters $\tau$, together with the
  reference intensity. Right: cross-validation scores
  and the CV-selected estimate.}
  \label{fig:tv_misspecification_ig}
\end{figure}

This construction uses non-exponential waiting times
on the transformed time scale.
The reference function $\lambda_0(t)$ controls the
time scaling used to generate events.
\Cref{fig:tv_misspecification_ig} shows the fitted
intensities and CV-selected estimate.

\paragraph{Gamma Cox process.}
We generate a Cox process by dividing the observation
interval into bins of width $\Delta=0.05$ and generating
independent random multipliers for each bin:
\[
Z_k\sim\operatorname{Gamma}(5,5),
\qquad
\mathbb E(Z_k)=1,\quad
\operatorname{Var}(Z_k)=1/5,
\]
where the Gamma distribution uses the shape-rate
parameterization. Conditional on $Z_k$, the event count
in bin $k$ follows
\[
N_k\mid Z_k
\sim\operatorname{Poisson}
\left\{\lambda_0(t_k^*)Z_k\Delta\right\},
\]
where $t_k^*$ is the bin midpoint. Event locations are
sampled uniformly within each bin.

\begin{figure}[tb]
  \centering
  \includegraphics[width=0.6\textwidth]{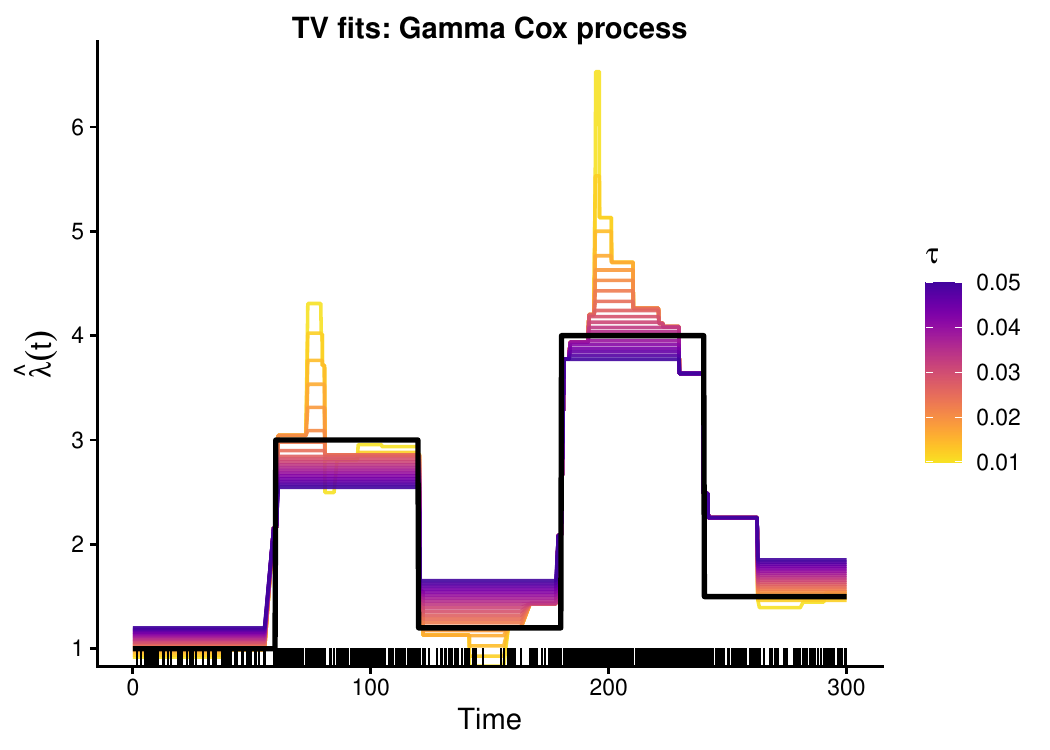}
  \includegraphics[width=0.3\textwidth]{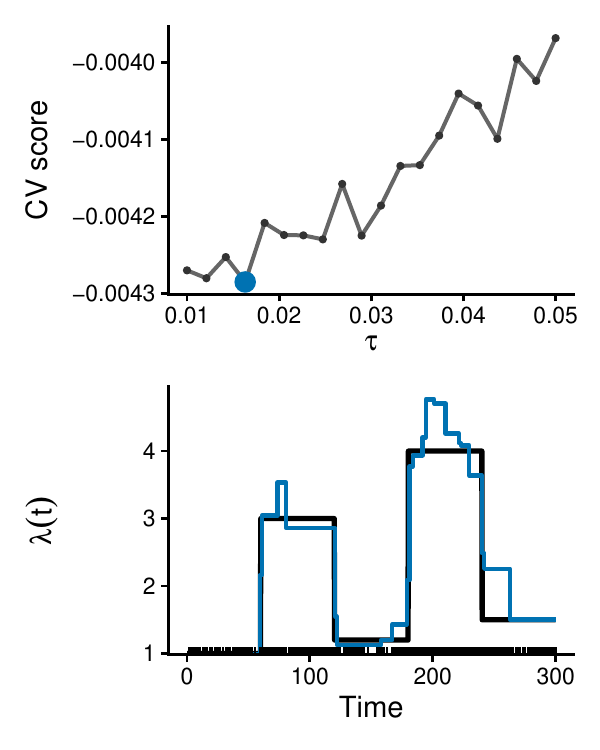}
  \caption{TV estimation under Gamma Cox-process
  misspecification. Left: fitted intensities across
  regularization parameters $\tau$, together with the
  reference intensity. Right: cross-validation scores
  and the CV-selected estimate.}
  \label{fig:tv_misspecification_cox}
\end{figure}

The random multipliers introduce extra-Poisson variability
in event counts, while the marginal mean intensity is
approximately $\lambda_0(t)$. Since multipliers are
generated independently across bins, the construction
does not introduce correlation between distinct bins.
\Cref{fig:tv_misspecification_cox} shows the fitted
intensities and CV-selected estimate. 

\paragraph{Hawkes process.}
We generate a Hawkes process with time-varying baseline
intensity $\lambda_0(t)$ and exponential excitation kernel.
Its conditional intensity is
\[
\lambda(t\mid\mathcal H_t)
=
\lambda_0(t)
+
\sum_{t_i<t}
\alpha\exp\{-\beta(t-t_i)\},
\]
where $\alpha=1$ and $\beta=8$. Event times are generated
using a thinning algorithm. Each event increases the
conditional intensity of subsequent events, with the
additional excitation decaying exponentially over time.
The branching ratio is $\alpha/\beta=0.125$.

\begin{figure}[tb]
  \centering
  \includegraphics[width=0.6\textwidth]{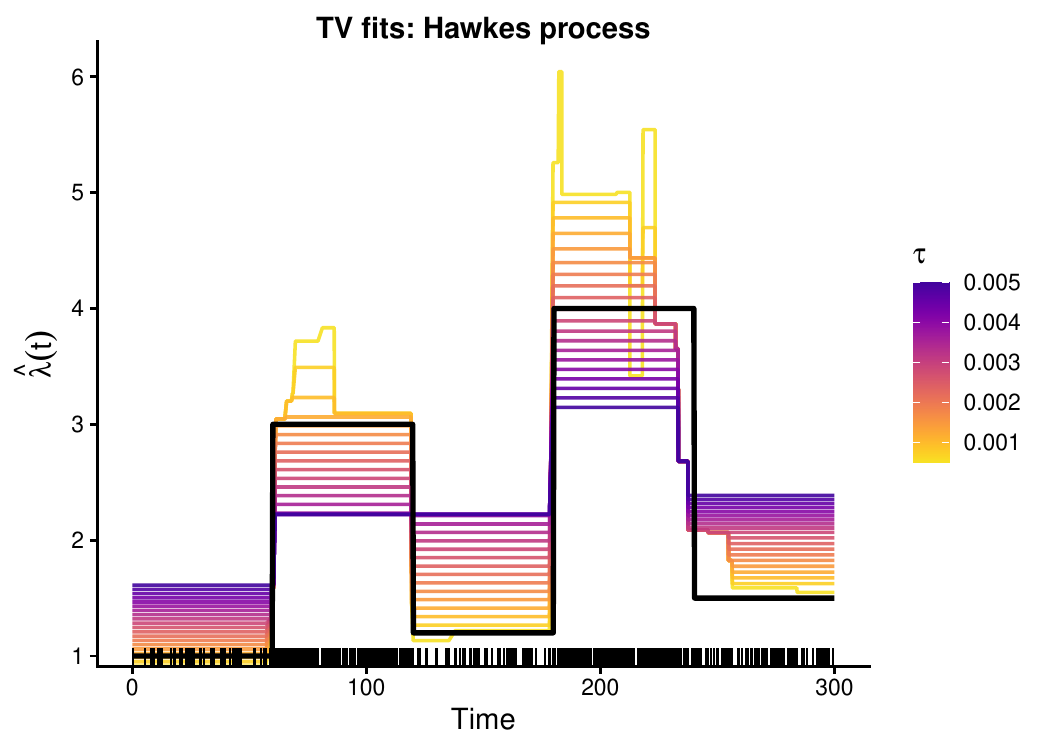}
  \includegraphics[width=0.3\textwidth]{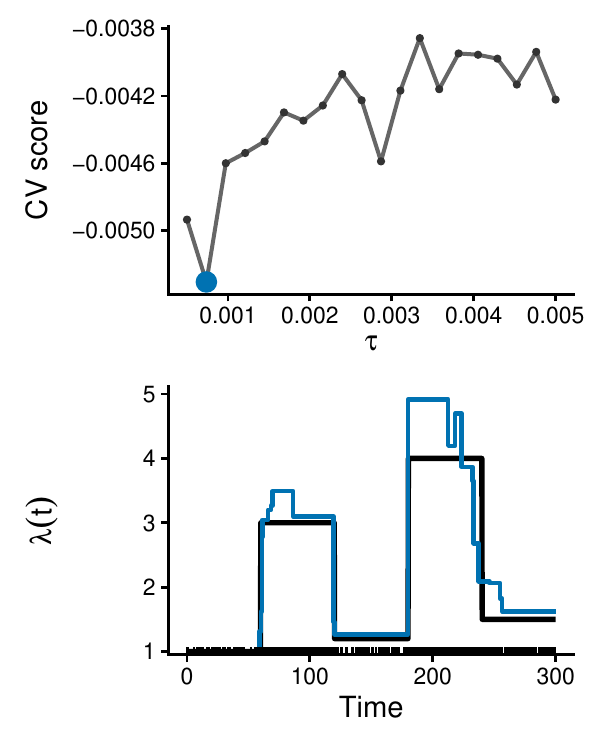}
  \caption{TV estimation under Hawkes-process
  misspecification. Left: fitted intensities across
  regularization parameters $\tau$, together with the
  baseline intensity. Right: cross-validation scores
  and the CV-selected estimate.}
  \label{fig:tv_misspecification_hawkes}

\end{figure}

Unlike the Poisson model, the conditional intensity depends
on the event history. Note that $\lambda_0(t)$ represents the baseline intensity
rather than the marginal mean intensity.
\Cref{fig:tv_misspecification_hawkes} shows the fitted
intensities and CV-selected estimate. 

\subsection{Additional results for oscillatory intensities}
\label{app:oscillatory}

We consider six canonical nonparametric test functions:
Blocks, Bumps, HeaviSine, Doppler, QuadChirp, and MishMash
\citep{DonohoJohnstone1994}. These functions represent
different structural features, ranging from abrupt jumps
and localized peaks to smooth and rapidly oscillating
patterns.

To ensure a fair comparison across the six signal types, each intensity is
defined on the interval $[0,1000]$ and normalized to have the same expected
event count: $\Lambda_0 = 1000$. Thus, differences in estimation performance are
not driven by differences in the expected number of observed events, but
primarily by the structural complexity of the underlying intensity. One
point-process realization is then generated from each normalized intensity using
an inhomogeneous Poisson process.

\begin{figure}[tb]
  \centering
    \includegraphics[width=0.83\textwidth]{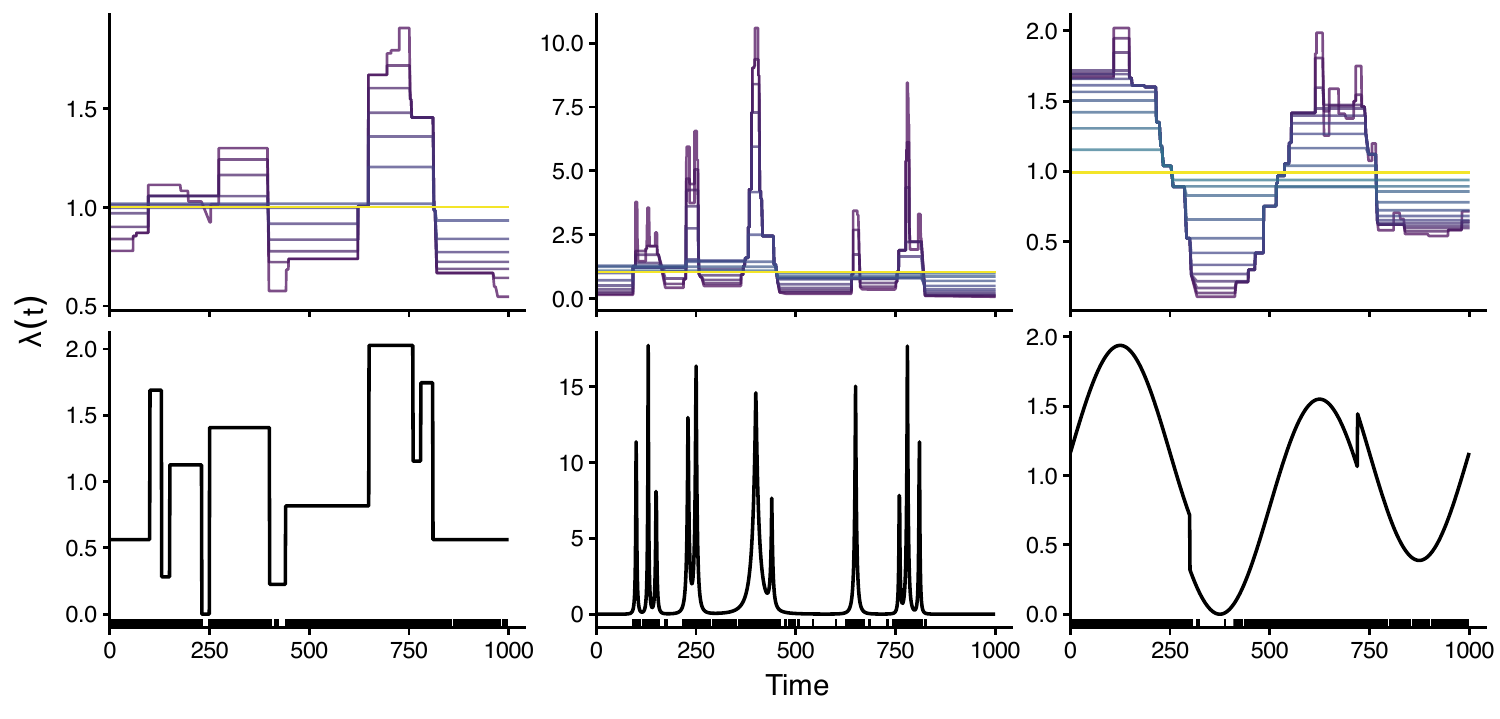}\\
    \includegraphics[width=0.85\textwidth]{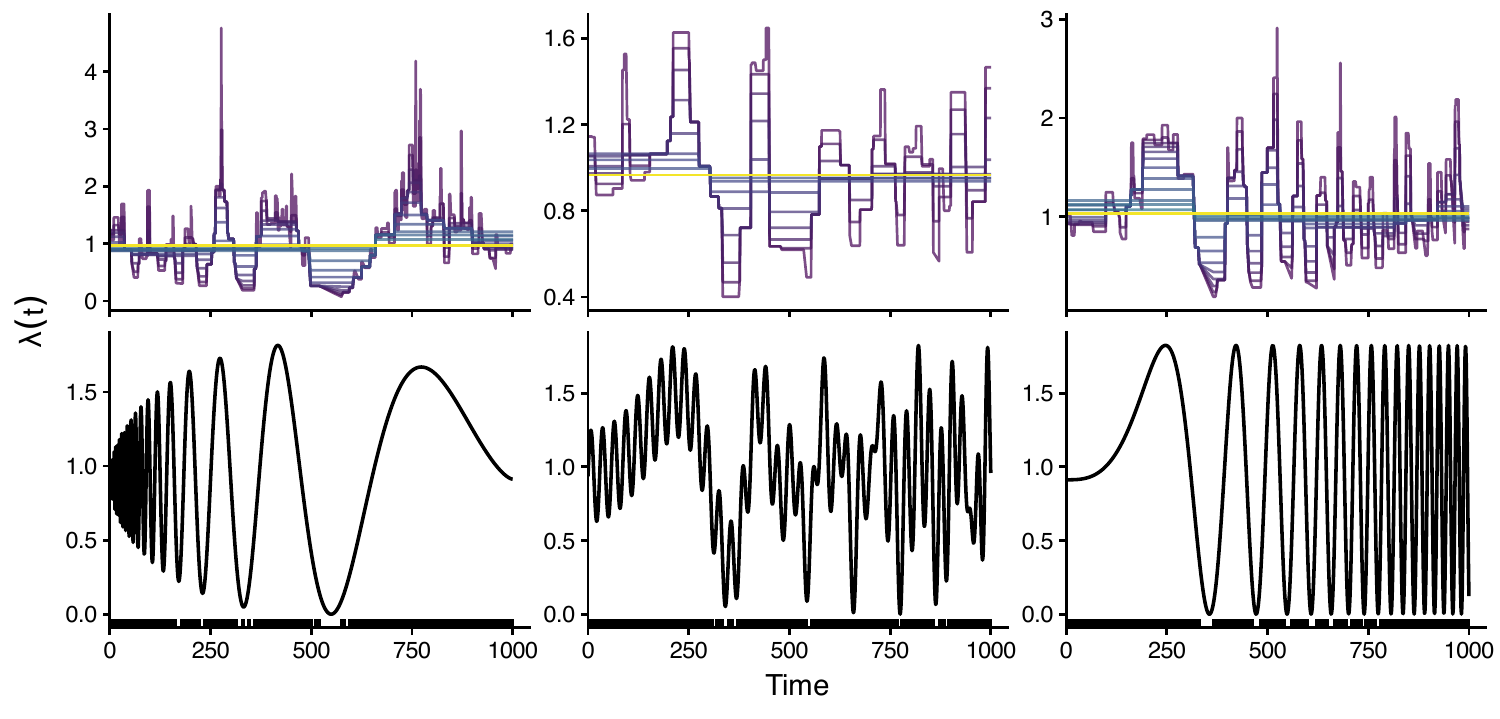}
  \caption{
  TV regularization paths for the six challenging intensity functions.
  }
  \label{fig:wavelet_fits}
\end{figure}

The black lines in \Cref{fig:wavelet_fits} show the six normalized intensity
functions together with one simulated sequence from each. The Blocks, Bumps,
and HeaviSine examples contain relatively simple structural features, whereas
Doppler, QuadChirp, and MishMash contain increasingly fine-scale oscillatory
behavior.

Unlike the previous simulation studies, this experiment is intended as a
qualitative assessment rather than a tuning-parameter comparison. We therefore
display the TV regularization path across a range of values of~$\tau$ for each
signal. As shown in \Cref{fig:wavelet_fits}, the estimator recovers the
main features of the simpler signals reasonably well, including abrupt changes,
localized peaks, and broad smooth variation. In contrast, the more complex
examples are more difficult to reconstruct accurately. As the oscillations
become increasingly fine-scale, the TV penalty tends to suppress this
local variation in favor of a simpler piecewise-constant representation.

%



These examples also illustrate that global total variation alone does not fully
characterize the difficulty of the estimation problem. For example, with
Doppler, the main
difficulty is the concentration of increasingly rapid oscillations within a
small portion of the domain. Although the oscillation amplitude decreases,
recovering this fine-scale local structure requires many closely spaced changes,
which are strongly discouraged by the TV penalty.



\FloatBarrier
\subsection{Additional details and results for the neural data}
\label{app:neural_results}

\paragraph{Experimental background.}
The neural recordings come from a retinogeniculate synapse
experiment involving anatomically connected retinal ganglion
cells (RGCs) and lateral geniculate nucleus (LGN) neurons
recorded from an anesthetized rhesus monkey. The LGN is a
thalamic relay nucleus that receives input from retinal
ganglion cells and modulates the transmission of visual
information to the primary visual cortex (V1). Only a
fraction of retinal spikes are relayed by LGN neurons,
and understanding this selective transmission has motivated
extensive investigation of retinogeniculate spike-train
dynamics \citep{Sonoda2025,Daumail2023,Sincich2007}.

The dataset contains 129 repeated trials from an
anatomically connected On-centre RGC--LGN pair.
On-centre cells respond with increased firing activity
to increases in stimulus luminance. The raster plot
in \Cref{fig:comparison_3methods} displays the first 50 trials,
with each dot representing a spike at a particular time
and trial. The grey curve indicates the scaled visual
stimulus, which is identical across trials. The similar
stimulus-locked firing patterns of the paired neurons
motivate estimation of their common time-varying
firing rates. Previous statistical analyses of these
data using point-process models are described by
\citet{Ramezan2013}.

\begin{figure}[H]
  \centering
  \includegraphics[width=0.75\textwidth]{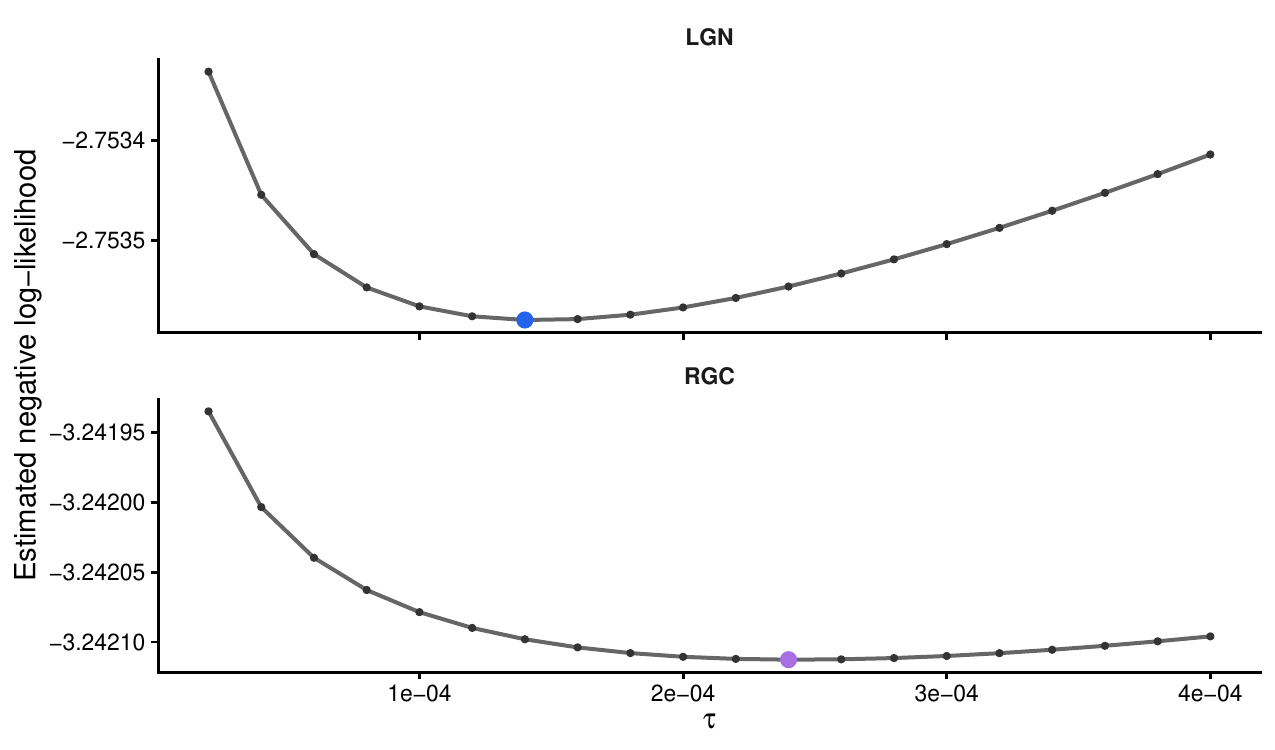}
  \caption{Cross-validation curves for selecting the TV
  regularization parameter for the LGN and RGC neurons.
  Highlighted points indicate the selected values of
  $\hat{\tau}$.}
  \label{fig:tv_cv}
\end{figure}

\paragraph{Trial-wise estimation and averaging.}
The TV estimator is first applied separately to each of
the 129 spike trains. To reduce the computational cost
of tuning, 35 trials are randomly selected for
cross-validation, and the selected regularization
parameter is subsequently used for all 129 trials.
The cross-validation curves for the LGN and RGC neurons,
together with the selected values of $\tau$, are shown
in \Cref{fig:tv_cv}.

The resulting 129 trial-specific intensity estimates
are averaged pointwise to obtain a common firing-rate
estimate for each neuron. To characterize variation
across trials, we also construct empirical pointwise
70\% intervals from the trial-specific estimates.

\begin{figure}[H]
  \centering
  \includegraphics[width=0.8\textwidth]{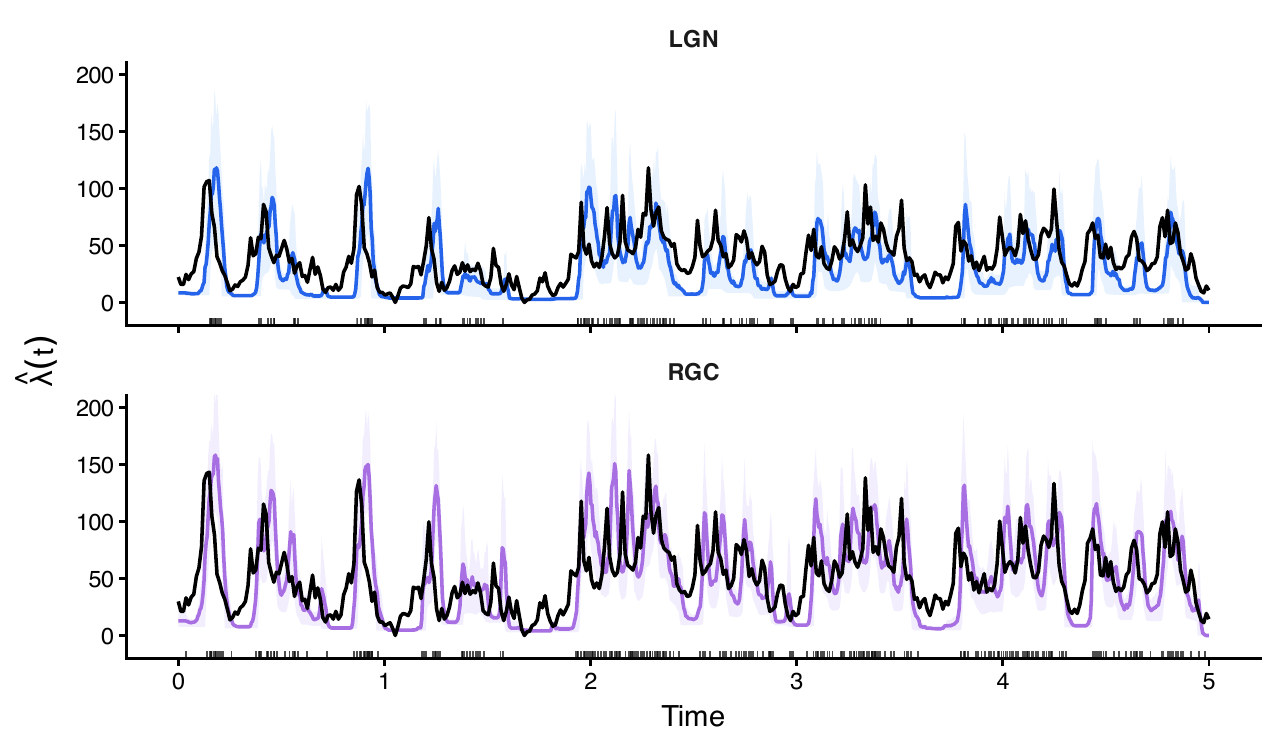}
  \includegraphics[width=0.8\textwidth]{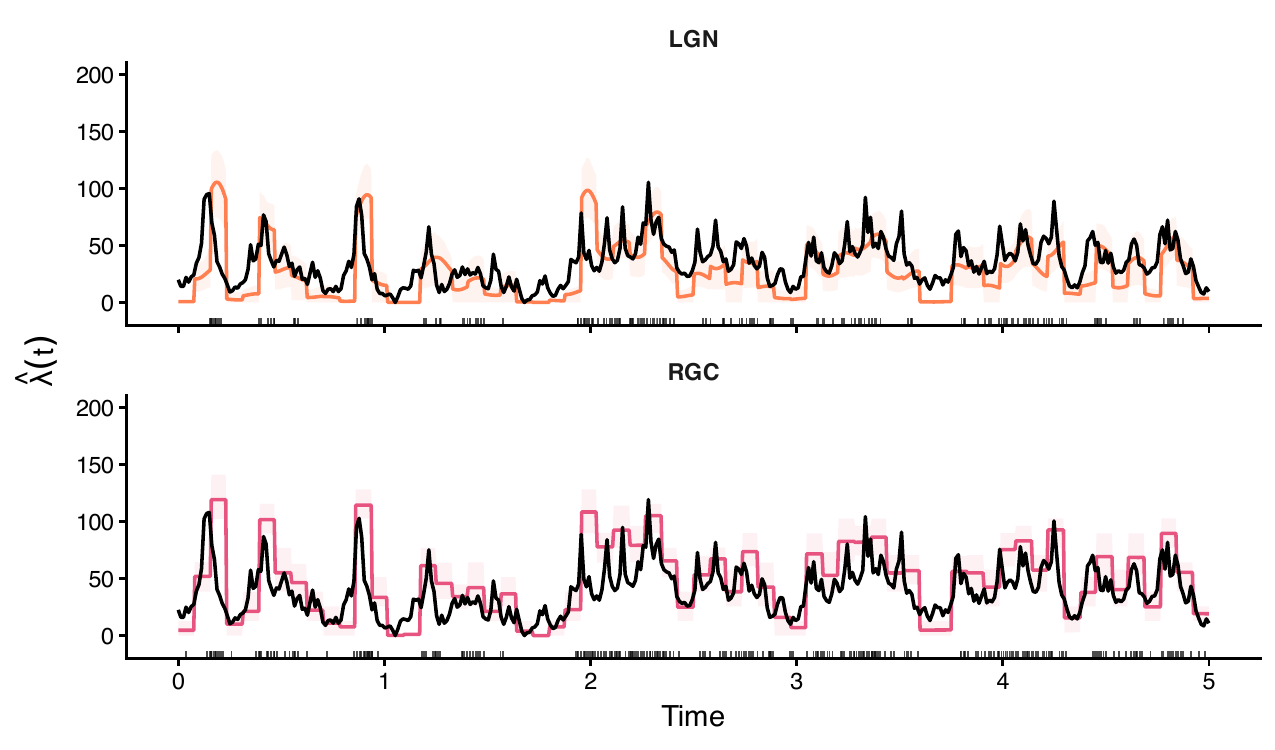}
  \caption{Pointwise averages of the 129 trial-specific
  intensity estimates and empirical 70\% pointwise
  intervals across trials for the LGN and RGC neurons.
  Top: TV estimates. Bottom: MMNST estimates.}
  \label{fig:trial_mean_ci}
\end{figure}

For comparison, MMNST is applied separately to the
same trials using the parameter settings recommended
by \citet{Ramezan2013}. Its trial-specific estimates
are summarized in the same way.
\Cref{fig:trial_mean_ci} shows the resulting averages
and pointwise intervals. Both methods recover broadly
similar temporal firing-rate patterns, although TV
retains sharper local changes in some regions.
The empirical intervals describe variation among
trial-specific fitted intensities rather than
confidence intervals for the underlying common intensity.

\paragraph{Pooled estimation.}

Alternatively, the 129 stimulus-aligned spike trains
are pooled before estimation. Under the assumption
that the trials are independent realizations with a
common intensity $\lambda_0(t)$, their superposition
has intensity $129\lambda_0(t)$. The TV estimator is
applied to the pooled event sequence, and the estimated
intensity is divided by 129 to obtain the per-trial
firing-rate estimate.

\begin{figure}[H]
  \centering
  \includegraphics[width=0.75\textwidth]{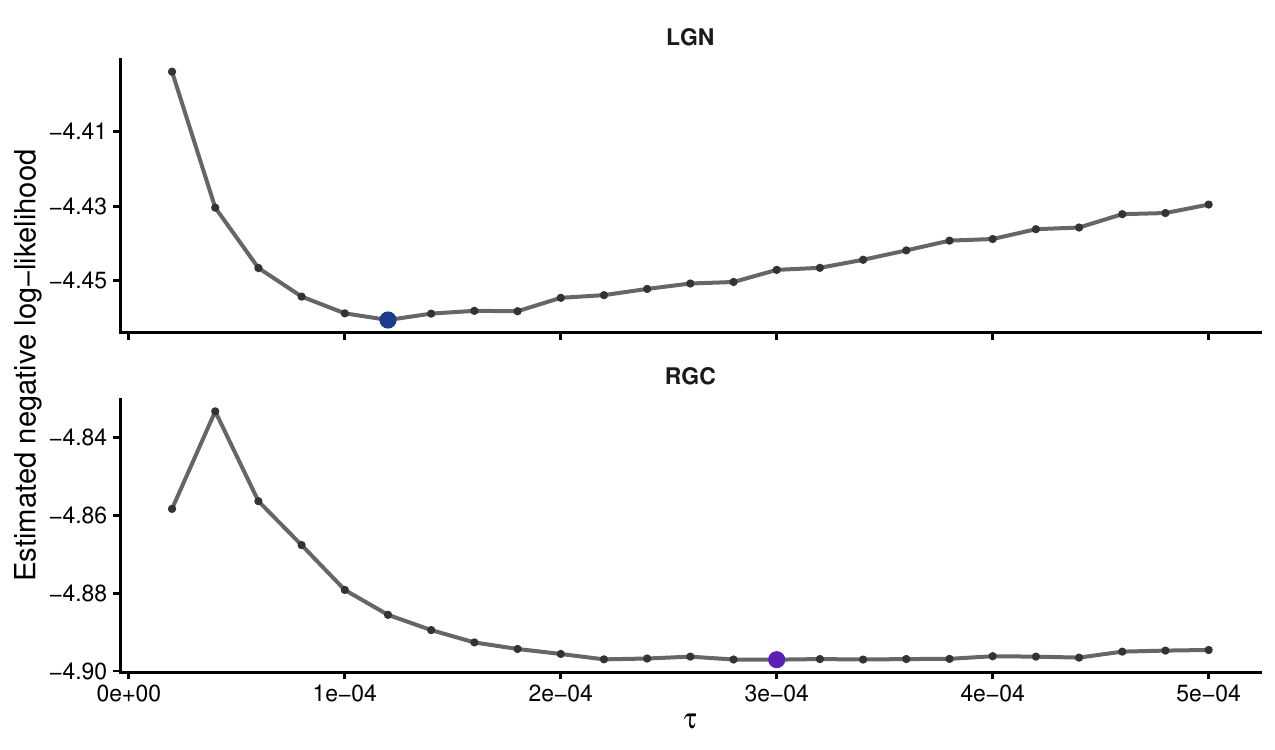}
  \includegraphics[width=0.8\textwidth]{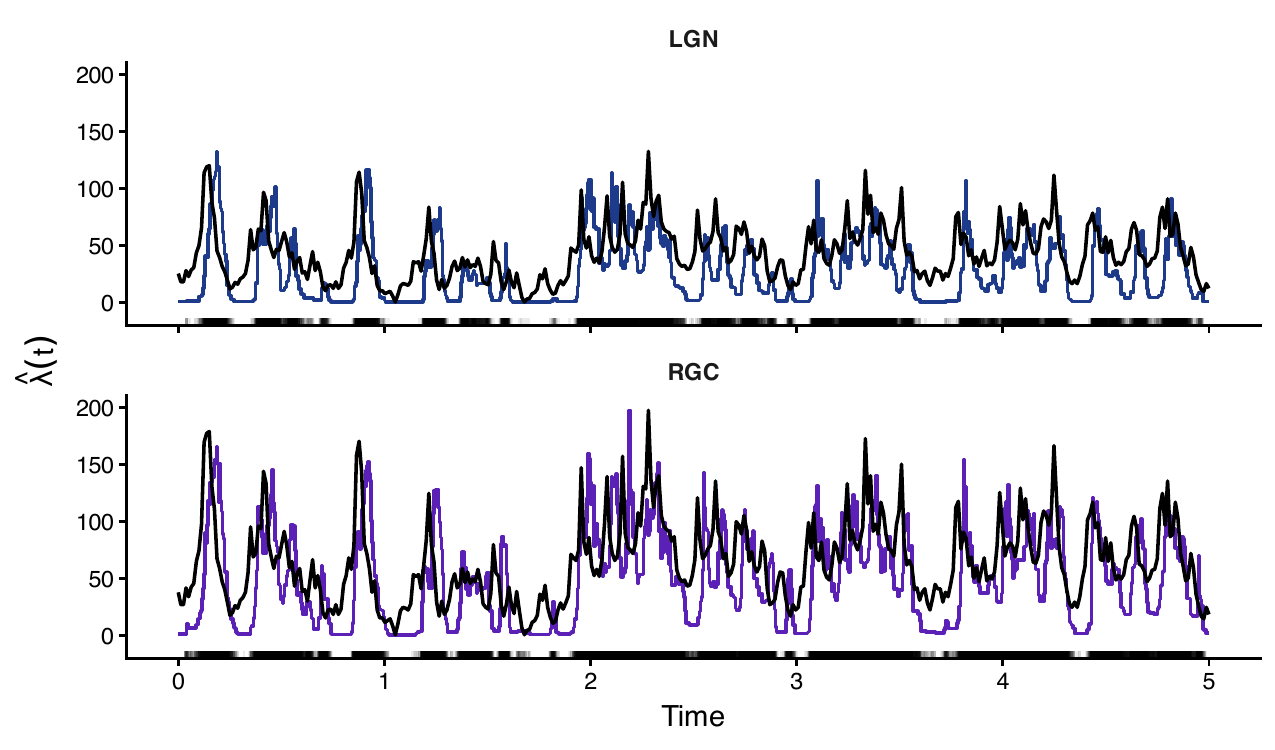}
  \caption{Pooled TV estimation for the retinogeniculate
  spike-train data. Top: cross-validation criterion
  for selecting the regularization parameter.
  Bottom: TV intensity estimate obtained from the
  superposition of all 129 spike trains, normalized
  to the per-trial firing-rate scale.}
  \label{fig:pool_results}
\end{figure}

Unlike trial-wise averaging, pooled estimation applies
regularization after combining all observed events.
This can retain finer temporal variation because the
estimator uses the combined event information rather
than averaging separately regularized trajectories.
\Cref{fig:pool_results} shows the cross-validation
results and the normalized pooled TV intensity estimate.

\FloatBarrier
\section{Higher-order extensions}
\label{app:higher_order}

We explored extensions of the proposed estimator to higher-order difference penalties of the form
\[
\tau \|D^{(k+1)}g\|_1,
\]
which allow the estimated log-intensity to vary as a piecewise polynomial rather than a piecewise-constant function. These calculations illustrate why the $k=0$ formulation studied in the main text is computationally special, and why higher-order extensions require substantially more involved optimization.
Here $D^{(k+1)}$ denotes the appropriate
grid-adjusted difference operator.

For $k=0$, the penalty is
$
\tau \|D^{(1)}g\|_1,
$
and $g$ is piecewise constant. If $z_i$ denotes the log-intensity on an interval of length $s_i$, then
\[
\int_A^B e^{g(x)}\,\d x
=
\sum_i s_i e^{z_i},
\]
giving the separable likelihood structure that leads to the weighted one-dimensional TV formulation used in this paper.
This simplification does not carry over directly to higher-order differences.
For $k\ge1$, we therefore work on the
log-intensity scale,
\[
\mathcal L(\mathbf z)
=
\int_A^B e^{g(x)}\,\d x
-
\sum_{i=1}^n z_i
+
\tau\|D^{(k+1)}\mathbf z\|_1,
\]
with the main additional difficulty arising
from the integrated intensity. 


\paragraph{Piecewise-linear representation}
For $k=1$, the log-intensity is piecewise linear. On
$
[x_{i-1},x_i],
s_i=x_i-x_{i-1},
$
write
\[
g(x)
=
z_{i-1}
+
\frac{z_i-z_{i-1}}{s_i}
(x-x_{i-1}).
\]
Define
$
d_i=z_i-z_{i-1}.
$
Then
\[
I_i
=
\int_{x_{i-1}}^{x_i} e^{g(x)}\,\d x
=
s_i e^{z_{i-1}}
\frac{e^{d_i}-1}{d_i}.
\]
Equivalently,
\[
I_i
=
s_i
\frac{e^{z_i}-e^{z_{i-1}}}{z_i-z_{i-1}},
\qquad
z_i\neq z_{i-1},
\]
with continuous limit
$
I_i=s_i e^{z_{i-1}}
$
when $z_i=z_{i-1}$.
It is convenient to define
$
\phi(d)
=
\frac{e^d-1}{d},
$
so that
$
I_i
=
s_i e^{z_{i-1}}\phi(d_i).
$
The objective becomes
\[
\min_{\mathbf z}
\left\{
\sum_{i=1}^{n+1}
s_i e^{z_{i-1}}\phi(d_i)
-
\sum_{i=1}^n z_i
+
\tau \|D^{(2)}\mathbf z\|_1
\right\}.
\]
The derivatives of $\phi$ are
$
\phi'(d)
=
\frac{e^d d-(e^d-1)}{d^2},
$
and
$
\phi''(d)
=
\frac{e^d d^2
-
2\{e^d d-(e^d-1)\}}
{d^3}.
$
For $|d|$ close to zero, direct evaluation is numerically unstable, and the Taylor expansions
can be used instead.
The segmentwise derivatives are
$
\frac{\partial I_i}{\partial z_{i-1}}
=
s_i e^{z_{i-1}}
\left\{
\phi(d_i)-\phi'(d_i)
\right\},
$
and
$
\frac{\partial I_i}{\partial z_i}
=
s_i e^{z_{i-1}}
\phi'(d_i).
$
Similarly,
$
\frac{\partial^2 I_i}{\partial z_{i-1}^2}
=
s_i e^{z_{i-1}}
\left\{
\phi(d_i)
-
2\phi'(d_i)
+
\phi''(d_i)
\right\},
$
$
\frac{\partial^2 I_i}{\partial z_i^2}
=
s_i e^{z_{i-1}}
\phi''(d_i),
$
and
$
\frac{\partial^2 I_i}
{\partial z_{i-1}\partial z_i}
=
s_i e^{z_{i-1}}
\left\{
\phi'(d_i)-\phi''(d_i)
\right\}.
$
Since each $I_i$ depends only on $(z_{i-1},z_i)$, the Hessian of the likelihood contribution is tridiagonal.

To separate the second-difference penalty, introduce
$
\boldsymbol\alpha
=
D^{(1)}\mathbf z,
$
so that
$
D^{(2)}\mathbf z
=
D^{(1)}\boldsymbol\alpha.
$
The problem becomes
\[
\min_{\mathbf z,\boldsymbol\alpha}
\;
f(\mathbf z)
+
\tau
\|D^{(1)}\boldsymbol\alpha\|_1,
\qquad
\text{subject to }
\boldsymbol\alpha
-
D^{(1)}\mathbf z
=
0,
\]
where
\[
f(\mathbf z)
=
\sum_{i=1}^{n+1}
s_i e^{z_{i-1}}\phi(d_i)
-
\sum_{i=1}^n z_i.
\]
Using a scaled dual variable $\mathbf u$, the augmented Lagrangian is
\[
\mathcal L_\rho
=
f(\mathbf z)
+
\tau
\|D^{(1)}\boldsymbol\alpha\|_1
+
\frac{\rho}{2}
\left\|
\boldsymbol\alpha
-
D^{(1)}\mathbf z
+
\mathbf u
\right\|_2^2
-
\frac{\rho}{2}\|\mathbf u\|_2^2.
\]
The ADMM updates are
\[
\mathbf z^{(t+1)}
=
\arg\min_{\mathbf z}
\left\{
f(\mathbf z)
+
\frac{\rho}{2}
\left\|
\boldsymbol\alpha^{(t)}
-
D^{(1)}\mathbf z
+
\mathbf u^{(t)}
\right\|_2^2
\right\},
\]
\[
\boldsymbol\alpha^{(t+1)}
=
\arg\min_{\boldsymbol\alpha}
\left\{
\tau
\|D^{(1)}\boldsymbol\alpha\|_1
+
\frac{\rho}{2}
\left\|
\boldsymbol\alpha
-
\left(
D^{(1)}\mathbf z^{(t+1)}
-
\mathbf u^{(t)}
\right)
\right\|_2^2
\right\},
\]
and
\[
\mathbf u^{(t+1)}
=
\mathbf u^{(t)}
+
\boldsymbol\alpha^{(t+1)}
-
D^{(1)}\mathbf z^{(t+1)}.
\]
The $\boldsymbol\alpha$-update is again a one-dimensional TV-denoising problem. The $\mathbf z$-update is smooth and can be solved by Newton or quasi-Newton methods. Its Hessian is
\[
\nabla^2 f(\mathbf z)
+
\rho
(D^{(1)})^\top D^{(1)},
\]
which remains tridiagonal. Hence, each Newton system can be solved, although the direct TV-denoising reduction available for $k=0$ is lost.

\paragraph{Higher-order representation for $k\geq2$}
For higher-order trend filtering, a natural representation is given by the falling-factorial basis. Let
$
x_1<\cdots<x_n
$
denote the event-time grid, and write
\[
g(x)
=
\sum_{j=1}^n
\beta_j h_j^{(k)}(x),
\]
where the functions $h_j^{(k)}$ form the order-$k$ falling-factorial basis.
This representation preserves the piecewise-polynomial structure associated with
$
\|D^{(k+1)}\mathbf z\|_1,
$
but does not simplify the point-process likelihood. In particular,
\[
\int_A^B
\exp\left\{
\sum_j\beta_j h_j^{(k)}(x)
\right\}
\,\d x
\]
does not inherit the linear discrete-integration structure of the basis and generally admits no closed-form expression.

\paragraph{Lagrange quadrature for $k\geq2$}
For $k=2$, $g$ is piecewise quadratic, so each local contribution takes the form
\[
\int_a^b
\exp\{a_0+a_1x+a_2x^2\}
\,\d x,
\]
for which there is no analogue of the simple $k=1$ expression above.

We therefore explored local Lagrange interpolation for
\[
f(x)=e^{g(x)}.
\]
Given nodes
$
x_1<\cdots<x_m,
$
define the Lagrange basis
\[
\ell_j(x)
=
\prod_{\substack{r=1\\r\neq j}}^m
\frac{x-x_r}{x_j-x_r}.
\]
The interpolant is
\[
p(x)
=
\sum_{j=1}^m
f(x_j)\ell_j(x),
\]
giving the quadrature rule
\[
\int_a^b f(x)\,\d x
\approx
\sum_{j=1}^m
w_j f(x_j),
\qquad
w_j
=
\int_a^b \ell_j(x)\,\d x.
\]
We considered both three-point and five-point local constructions.
For three neighboring nodes
$
x_{j-1}<x_j<x_{j+1},
$
let
$
h_{j-1}
=
x_j-x_{j-1},
h_j
=
x_{j+1}-x_j.
$
The local quadratic rule can be written as
\[
\int_{x_{j-1}}^{x_{j+1}}
f(x)\,\d x
\approx
w_{j-1}^{(j)} f_{j-1}
+
w_j^{(j)} f_j
+
w_{j+1}^{(j)} f_{j+1},
\]
where
\[
w_{j-1}^{(j)}
=
\frac{h_{j-1}}{3}
+
\frac{h_j}{6}
-
\frac{h_j^2}{6h_{j-1}},
\]
\[
w_j^{(j)}
=
\frac{h_{j-1}^2}{6h_j}
+
\frac{h_{j-1}}{2}
+
\frac{h_j}{2}
+
\frac{h_j^2}{6h_{j-1}},
\]
and
\[
w_{j+1}^{(j)}
=
-
\frac{h_{j-1}^2}{6h_j}
+
\frac{h_{j-1}}{6}
+
\frac{h_j}{3}.
\]
On an equally spaced grid,
$
h_{j-1}=h_j=h,
$
these reduce to Simpson-type weights,
\[
\frac h3,\qquad
\frac{4h}{3},\qquad
\frac h3.
\]
On an irregular grid, however, the endpoint weights need not remain positive.
A five-point local interpolant gives
\[
\int_a^b f(x)\,\d x
\approx
\sum_{r=1}^5
w_r f(x_r),
\qquad
w_r
=
\int_a^b \ell_r(x)\,\d x,
\]
with quartic Lagrange basis functions
\[
\ell_r(x)
=
\prod_{\substack{q=1\\q\neq r}}^5
\frac{x-x_q}{x_r-x_q}.
\]
Increasing the interpolation order does not remove the sign problem: on an irregular grid, the integrated basis functions $w_r$ are again not guaranteed to be nonnegative.

After combining local panels, both constructions lead to an approximation of the form
\[
\int_A^B e^{g(x)}\,\d x
\approx
\sum_j W_j e^{z_j}.
\]
The corresponding approximate objective is
\[
\widetilde{\mathcal L}(\mathbf z)
=
\sum_j W_j e^{z_j}
-
\sum_{i=1}^n z_i
+
\tau
\|D^{(k+1)}\mathbf z\|_1.
\]
If
$
W_j<0,
$
then
\[
W_j e^{z_j}
\rightarrow
-\infty
\qquad
\text{as }
z_j\rightarrow\infty.
\]
Hence the approximation may fail to preserve boundedness below and convexity of the integrated-intensity contribution.
Thus, the difficulty for $k\geq2$ is not the representation of the higher-order trend-filtering function itself, but the construction of a stable approximation to
\[
\int_A^B e^{g(x)}\,\d x
\]
on the irregular grids induced by point-process event times. The $k=1$ extension remains tractable because this integral is available exactly, whereas higher-order extensions require an integration scheme that preserves the structural properties of the likelihood.
Developing higher-order formulations that preserve the computational advantages of the proposed estimator remains a direction for future work.

\end{document}